\documentclass[11pt,letterpaper,twoside]{article}
\makeatletter
\RequirePackage[T1]{fontenc}
\RequirePackage{newtxtext}
\RequirePackage{amsmath,amsthm,mathtools}
\RequirePackage{newtxmath}
\RequirePackage{bm}
\RequirePackage{helvet}
\RequirePackage{microtype}
\RequirePackage[letterpaper,hmargin=1in,top=1.07in,bottom=.93in,
                headheight=19pt,headsep=13pt,footskip=24pt]{geometry}
\RequirePackage{fancyhdr,titlesec,caption}
\RequirePackage{setspace}
\AtBeginDocument{%
  \setlength{\abovedisplayskip}{6pt plus 3pt minus 2pt}%
  \setlength{\belowdisplayskip}{6pt plus 3pt minus 2pt}%
  \setlength{\abovedisplayshortskip}{1pt plus 2pt}%
  \setlength{\belowdisplayshortskip}{4pt plus 2pt minus 1pt}%
}
\newcommand{\PreprintHead}[2]{\def\evt@authors{#1}\def\evt@title{#2}}
\PreprintHead{}{}
\newcommand{\evt@head}[1]{%
  \begingroup\linespread{1}\fontsize{8}{9.2}\selectfont
  \shortstack[#1]{\textbf{\evt@authors}\\\itshape\evt@title}\endgroup}
\fancypagestyle{opening}{\fancyhf{}%
  \fancyfoot[C]{\footnotesize\thepage}}
\newcommand{\PreprintEmails}[1]{\def\evt@emails{#1}}
\PreprintEmails{}
\newcommand{\PreprintAffiliations}[2]{%
  \def\evt@affils{\textsuperscript{1}\,#1\par\textsuperscript{2}\,#2\par}}
\newcommand{\evt@affils}{}
\newcommand{\AuthorEmail}[1]{%
  \@ifpackageloaded{hyperref}{\href{mailto:#1}{\texttt{#1}}}{\texttt{#1}}}
\renewcommand{\maketitle}{%
  \thispagestyle{opening}%
  \par\begingroup\linespread{1}\selectfont\centering
  {\normalfont\bfseries\fontsize{17.5}{21.5}\selectfont\@title\par}
  \vspace{13pt}%
  {\normalfont\fontsize{13}{16}\selectfont\@author\par}
  \vspace{4pt}%
  {\normalfont\fontsize{10}{12.5}\selectfont\evt@affils}%
  \vspace{3pt}%
  {\normalfont\fontsize{9}{11.5}\selectfont\evt@emails\par}
  \endgroup}
\renewenvironment{abstract}
  {\par\vspace{18pt}\begingroup
   \linespread{1}\fontsize{10}{14.5}\selectfont
   \leftskip=28pt\rightskip=28pt\parindent=1em
   \noindent\textsc{\abstractname.}\enspace\ignorespaces}
  {\par\endgroup\vspace{4pt}}
\newcommand{\evt@heading}[2]{%
  \normalfont\linespread{1}\sffamily\bfseries\fontsize{#1}{#2}\selectfont
  \raggedright}
\titleformat{\section}{\evt@heading{13}{16}}{\thesection.}{.5em}{}
\titleformat{\subsection}{\evt@heading{11}{14}}{\thesubsection.}{.5em}{}
\titleformat{\subsubsection}{\evt@heading{10.5}{13}}{\thesubsubsection.}{.5em}{}
\titlespacing*{\section}{0pt}{17pt plus 3pt minus 3pt}{4pt}
\titlespacing*{\subsection}{0pt}{12pt plus 2pt minus 2pt}{3pt}
\titlespacing*{\subsubsection}{0pt}{10pt}{2pt}
\titleformat{\paragraph}[runin]{\normalfont\bfseries}{}{0pt}{}
\titlespacing{\paragraph}{0pt}{8pt}{.55em}
\newtheoremstyle{evtresult}{7pt plus 2pt}{7pt plus 2pt}{\itshape}{}%
  {\normalfont\sffamily\bfseries\small}{.}{.55em}%
  {\thmname{#1}\thmnumber{ #2}\thmnote{ \normalfont\sffamily\small(#3)}}
\newtheoremstyle{evtplain}{7pt plus 2pt}{7pt plus 2pt}{}{}%
  {\normalfont\sffamily\bfseries\small}{.}{.55em}%
  {\thmname{#1}\thmnumber{ #2}\thmnote{ \normalfont\sffamily\small(#3)}}
\makeatother

\usepackage{placeins}
\usepackage{xspace,xcolor,graphicx,pifont}
\usepackage[mathscr]{euscript}
\usepackage{booktabs,longtable,tabularx,multirow,makecell,subcaption}
\usepackage[ruled,noline]{algorithm2e}
\SetAlFnt{\small}
\SetAlCapFnt{\small}
\SetAlCapNameFnt{\small}
\usepackage[round,authoryear]{natbib}

\usepackage[hidelinks,breaklinks]{hyperref}
\hypersetup{pdfauthor={Samarth Pardhi, Anand Deo},
  pdftitle={Minimizing Portfolio Tail Risk via Extreme-Value Distributionally Robust Optimization}} 
\providecommand{\vv}{}
\newcommand{\HT}{\mathscr{HT}}
\newcommand{\RV}{\mathscr{RV}}

\newcommand{\DRM}{\rho_{1-\beta}}

\newcommand{\Solset}{\mathcal{X}_{1-\beta}}

\newcommand{\mv}[1]{\boldsymbol{#1}}

\newcommand{\xx}{\boldsymbol{x}}
\newcommand{\xxi}{\boldsymbol{\xi}}

\newcommand{\yy}{\boldsymbol{y}}
\newcommand{\hh}{\boldsymbol{h}}
\renewcommand{\vv}{\boldsymbol{v}}
\newcommand{\zz}{\boldsymbol{z}}

\newcommand{\Pphi}{\boldsymbol{\Phi}}
\newcommand{\pphi}{\boldsymbol{\phi}}

\newcommand{\Expc}{\mathbb{E}}

\newcommand{\sphere}{\mathcal{S}^{d-1}}

\theoremstyle{evtresult}
\newtheorem{theorem}{Theorem}
\newtheorem{lemma}{Lemma}
\newtheorem{proposition}{Proposition}
\newtheorem{corollary}{Corollary}
\newtheorem{illustration}{Numerical Illustration}
\newtheorem{example}{Example}
\theoremstyle{evtplain}
\newtheorem{assumption}{Assumption}
\newtheorem{definition}{Definition}

\usepackage{xcolor}
\hypersetup{
    colorlinks=true,
    urlcolor=red,
    linkcolor=red,
    citecolor=blue
}
\definecolor{colororacle}{HTML}{000000}
\definecolor{colordro}{HTML}{0072B2}
\definecolor{colormvo}{HTML}{009E73}
\definecolor{colorsaa}{HTML}{D55E00}

\PreprintHead{Pardhi and Deo}{Extreme-Value DRO for Portfolio Tail Risk}
\title{Minimizing Portfolio Tail Risk via Extreme-Value Distributionally Robust Optimization}
\author{Samarth Pardhi\textsuperscript{1}, Anand Deo\textsuperscript{2}}
\PreprintAffiliations
  {ESSEC Business School}
  {Indian Institute of Management Bangalore}
\PreprintEmails{\AuthorEmail{b00833681@essec.edu},\quad
                \AuthorEmail{anand.deo@iimb.ac.in}}
\date{}

\begin{document}
\maketitle
\begin{abstract}
We study the interplay between the nominal distribution and the Wasserstein radius in distributionally robust portfolio optimization at extreme risk levels. Assuming that asset losses have heavy tails, we characterize how optimal portfolio allocations depend on the relative rates at which the tail probability and Wasserstein radius vanish. In particular, we identify a regime in which portfolio choice becomes asymptotically independent of the nominal distribution. We further show that misspecification of extremal dependence can lead to persistently suboptimal allocations even under oracle calibration of the radius. Motivated by these findings, we use extreme value theory to extrapolate the joint tail of asset losses and construct a nominal distribution tailored to the target risk level. The resulting portfolios are asymptotically optimal in relative terms, even when the expected number of observations in the target tail tends to zero. Under a second-order tail condition, we quantify the effects of extrapolation and robustification on portfolio choice and derive a central limit theorem that provides a statistical basis for data-driven calibration of the Wasserstein radius.
\smallskip

\end{abstract}
\section{\textbf{Introduction}}\label{sec:introduction}
Assessing a portfolio's tail risk requires understanding how severe individual asset losses can be and how likely they are to occur simultaneously. Reliable estimates of this risk are central to portfolio selection and to determining capital requirements for financial institutions.\footnote{The Basel Committee on Banking Supervision prescribes the use of Expected Shortfall, also known as Conditional Value-at-Risk (CVaR), in determining market risk capital requirements under the internal models approach. See \emph{Minimum Capital Requirements for Market Risk}, \url{https://www.bis.org/bcbs/publ/d457.htm}.} A fundamental difficulty in both applications is that the more extreme the events of interest, the fewer observations are available to characterize them. Consequently, two models that fit the bulk of the data equally well may disagree substantially on the likelihood and severity of large losses. A portfolio that appears optimal under one model may therefore incur substantial tail risk under another.

Distributionally robust optimization (DRO) provides a natural
framework for addressing this model uncertainty
\citep{ben2013robust,rahimian2022frameworks}. It seeks a
decision that minimizes the worst-case risk over a prescribed
set of probability distributions, referred to as an
\emph{ambiguity set}. The premise here is that several distributions may appear
consistent with the available information and that it is
desirable to hedge against the consequences of model misspecification. Ambiguity sets
can be constructed using $\phi$-divergences
\citep{duchi2021statistics,lam2016robust}, moment constraints
\citep{zymler2013distributionally} or Wasserstein distances
\citep{blanchet2019quantifying,gao2023distributionally}. 

We study portfolio selection under Wasserstein ambiguity for
a class of spectral tail risk measures that generalize Conditional Value-at-Risk (CVaR).
The center of the Wasserstein ball, referred to as the
nominal distribution, specifies a baseline model for the
joint behavior of asset losses, while its radius controls
how far alternative distributions may depart from this
model. Although increasing the radius may offer protection
against model misspecification, excessive robustification
can inflate worst-case risk and distort portfolio choice.  A key challenge in tail risk minimization is that the effect of a fixed Wasserstein radius becomes increasingly pronounced as one moves deeper into the tail. Let $\beta$ denote the target upper-tail
probability and $\delta_\beta$ the Wasserstein radius.
We ask the following questions.

\smallskip
\noindent\textbf{Q1. Effect of the Wasserstein radius.}
For a given nominal distribution, how do the optimal value
and optimal portfolios of the Wasserstein DRO problem
depend on the relative rates at which $\delta_\beta$ and
$\beta$ vanish? 

\smallskip
\noindent\textbf{Q2. Ambiguity set design and optimality gap.}
To what extent can calibration of the Wasserstein radius
compensate for misspecification of extremal dependence
in the nominal distribution? How should the ambiguity set
be constructed to ensure that both the robust optimal value
and the population tail risk of the resulting portfolio
approximate the minimum achievable tail risk? 

\smallskip
\noindent\textbf{Q3. Data-driven portfolio selection and inference.}
With few or no observations in the target tail, can we
reliably estimate the minimum population tail risk and
identify near-optimal portfolios from data? How should
the Wasserstein radius be calibrated to obtain upper
confidence bounds on the minimum tail risk or,
simultaneously, on the risks of all feasible portfolios? 

We consider a class of heavy-tailed models for asset losses that accommodates a broad range of extremal dependence structures.\footnote{For empirical evidence of heavy tails in financial
returns, see \citet{jansen1991frequency,cont2001empirical,gabaix2009power}.}
Our contributions are as follows.

\smallskip
\noindent\textbf{i) Phase Transition in Portfolio Selection.}
We characterize the asymptotic behavior of the robust optimal
value and the set of optimal portfolios as $\beta\downarrow0$.
We identify a critical scale $\beta^{1/p-1/\gamma}$ for the
Wasserstein radius, determined by the order $p$ of the
Wasserstein distance and the tail exponent $\gamma$ of the
nominal distribution. At this scale, nominal tail risk and the Wasserstein penalty make comparable contributions to the robust objective. Below the critical scale, the robust problem reduces
asymptotically to tail-risk minimization under the nominal
distribution, whereas above it, the limiting portfolio
minimizes the Euclidean norm regardless of the nominal
distribution. Thus, even a vanishing Wasserstein radius
can eliminate the influence of extremal dependence on
portfolio choice to leading order. 

\smallskip
\noindent\textbf{ii) Limitations of Fixed Nominal Models
and Design of EVT-DRO.}
We establish a fundamental limitation of Wasserstein DRO
when the nominal distribution is held fixed as
$\beta\downarrow0$. Even with correctly specified shock
magnitudes, misspecification of extremal dependence can
preclude asymptotically exact recovery of the true optimal
value, irrespective of how the radius is calibrated.
Moreover, even when the optimal value can be recovered
exactly, the resulting portfolios may remain persistently
suboptimal. These findings motivate adapting the center
of the Wasserstein ball to the target tail probability.
Drawing on extreme value theory (EVT) \citep{deHaan},
we construct a nominal distribution $Q_\beta$ by
extrapolating loss magnitudes from an intermediate tail
level $\beta_0$ using a Pareto distribution and capturing extremal
dependence through the conditional distribution of loss
directions beyond the corresponding threshold. Centering
the Wasserstein ball at $Q_\beta$ and choosing a radius
below the critical scale in~(i) recovers the true minimum
tail risk to first order and yields asymptotically optimal
portfolios. 

\smallskip
\noindent\textbf{iii) Portfolio Sensitivity and Optimality Gap.}
Under a second-order tail condition, we derive expansions
that quantify the joint effects of extrapolation bias and
robustification on the optimal value and, under additional
regularity conditions, the portfolio weights. We show that
eliminating the leading error in the optimal value through
radius calibration need not eliminate the corresponding
first-order displacement in portfolio weights. The resulting
relative optimality gap under the true distribution,
however, is only \textit{quadratic} in the magnitude of
this displacement.

\smallskip
\noindent\textbf{iv) Portfolio Selection Beyond the
Observed Tail.}
We develop a data-driven EVT-DRO formulation that estimates
the tail exponent and extremal dependence from observations
exceeding an intermediate threshold in magnitude. We establish
almost-sure asymptotic optimality of the resulting portfolios
even when the expected number of observations in the target
tail remains bounded or tends to zero. The guarantee holds uniformly over a range of target
tail probabilities, intermediate thresholds and Wasserstein
radius schedules, allowing all three to be selected using
the same data. 

\smallskip
\noindent\textbf{v) Radius Calibration and the Cost of
Simultaneous Coverage.}
We develop a statistical framework for calibrating the
Wasserstein radius to provide confidence guarantees
for tail risk estimation and portfolio selection.
A key observation is that extrapolation beyond the
observed tail introduces a common source of statistical
uncertainty across all feasible portfolios. We formalize
this observation through a central limit
theorem and exploit the resulting dependence structure
to derive two explicit, data-driven calibrations.
The first provides an asymptotically exact upper
confidence bound on the true optimal value, while the
second provides simultaneous upper coverage over the
entire feasible set. We quantify the additional radius required for simultaneous coverage and show that the proportional increase need not vanish as the sample size grows. 

\subsection{Related Literature}
\label{subsec:a_review_of_literature}
Robust tail-risk evaluation has been studied under shape
restrictions \citep{lam2017tail,bai2023distributionally},
divergence-based ambiguity
\citep{glasserman2014robust,schneider2015robust,kruse2019joint,kruse2021toolkit}
and uncertainty about extremal dependence
\citep{engelke2017robust,yuen2020distributionally}.
Several studies combine DRO with EVT to characterize
worst-case tail behavior
\citep{blanchet2020distributionally,birghila2021distributionally}.
In particular, \citet{deo2025design} constructs ambiguity
sets that preserve the asymptotic growth rate of tail risk
for a given loss.

An additional difficulty arises when the loss itself
depends on a decision. Portfolios whose tail risks grow
at the same rate can differ substantially in their
exposure to extreme losses. Under multivariate regular
variation, \citet{Mainik} capture these differences
through an \emph{extreme risk index}, whose minimization
yields asymptotically optimal portfolios.
Subsequent work studies the estimation of this index
and its application to portfolio construction and
back-testing \citep{mainik2012estimating,mainik2015portfolio}. 
\citet{deo2020optimizing} use extrapolation to estimate
CVaR objectives and their gradients. Our work brings these two strands of literature together by studying how ambiguity sets should be constructed to
preserve the relative tail risks of competing portfolios
and how deviations from this requirement affect the
quality of the resulting decisions.

Early work on distributionally robust portfolio optimization includes
\citet{calafiore2007ambiguous}, who considers
Kullback-Leibler divergence ambiguity, and
\citet{zhu2009worst}, who study worst-case CVaR
minimization under mixture, box and ellipsoidal
uncertainty. Subsequent work considers uncertainty
in asset correlations \citep{tsang2022robust},
$\phi$-divergence constraints on kernel density
estimation weights \citep{liu2022kernel}, and
ambiguity in marginal distributions and copulas
\citep{fan2024distributionally}. Wasserstein ambiguity sets are particularly attractive
in portfolio optimization owing to their computational
tractability. For linear portfolios and suitable risk
measures, worst-case risk admits an exact representation
as nominal risk plus a norm penalty
\citep{pflug2012investment,wozabal2014robustifying,
wu2022generalization}. Related results on robust distortion risk measures appear
in \citet{bernard2024robust,pesenti2025optimizing,
liu2026distortion}. While \citet{pflug2012investment} show that large model ambiguity
can induce uniform diversification, we establish that
the same phenomenon can arise even under vanishing
Wasserstein radii as the target tail probability approaches
zero. We characterize the joint dependence of portfolio
choice on the ambiguity radius and the target risk level,
and establish a limitation of radius calibration that
persists even when the nominal model correctly captures
the tail behavior of loss magnitudes. 

Our analysis also involves a sensitivity problem with two
simultaneous perturbations, one to the radius of the ambiguity
set and one to its center. \citet{bartl2021sensitivity} study
the sensitivity of optimal values and optimizers to the
Wasserstein radius, while \citet{gotoh2021calibration} quantify
the effect of divergence-based robustification on out-of-sample
expected reward. The perturbation of the center arises here
because we extrapolate the nominal distribution from an
intermediate tail level. Accounting for both perturbations shows
that a radius that offsets the leading error in the optimal value
need not offset the corresponding error in the portfolio weights.

A growing literature studies the statistical calibration of
ambiguity sets. \citet{duchi2021statistics} use empirical
divergence balls for inference on distributional functionals,
including optimal values, and illustrate their approach with
fixed-level CVaR. \citet{lam2019recovering} constructs
simultaneous confidence bands for expected-value functions.
\citet{blanchet2023statistical} show that, under an appropriate
scaling of the ambiguity radius, the limiting distribution of the
optimal value is that of the minimum of a Gaussian process with
deterministic drift over the set of population optimizers. Limits
of this type follow from the directional differentiability of the
minimum functional \citep{shapiro1991asymptotic}. 

In our setting, the risk functional varies with sample size,
and the expected number of observations in the target tail
may vanish. We show that the leading relative error in
estimating tail risk is driven by estimation of the tail
index and is common across all feasible portfolios.
Consequently, the scaled relative error in the optimal
value has a Gaussian limit even when the limiting optimizer
is nonunique. We exploit this structure to quantify the
additional Wasserstein radius required to extend coverage
of the optimal value to simultaneous coverage over the
feasible set. 

\medskip 
\noindent \textbf{Outline of Paper:} Section~\ref{sec:model} introduces the problem formulation
and modeling assumptions. Section~\ref{sec:asym_worst_case}
characterizes the asymptotic behavior of Wasserstein DRO
and exposes the limitations  of using fixed nominal models.
Section~\ref{sec:ev_dro} develops the EVT-DRO formulation
and quantifies the effects of extrapolation and
robustification on optimal values, portfolios and suboptimality.
Section~\ref{sec:robust_inference} establishes statistical
guarantees and develops data-driven radius calibrations.
Section~\ref{sec:numerics} presents simulation experiments, and Section~\ref{conclusion} concludes. Proofs are collected in the Appendix. 
\medskip

\noindent \textbf{Notation:} We use boldface lowercase letters to denote vectors.
Let $\mathbb R^d$ denote $d$-dimensional Euclidean space
and $\|\cdot\|$ the Euclidean norm. We write
$\mathcal M_p(\mathcal E)$ for the set of Borel probability
measures on $\mathcal E$ with finite $p$-th moment.
We use $\xrightarrow{a.s.}$, $\xrightarrow{P}$
and $\xrightarrow{d}$ to denote convergence almost surely,
in probability and in distribution, respectively.
The symbols $O_P(\cdot)$ and $o_P(\cdot)$ denote the usual
stochastic orders. A measurable, eventually positive
function $f$ is said to be regularly varying at infinity
with index $\eta$, written $f\in\RV_{\eta}$, if
$\lim_{r\to\infty}f(tr)/f(r)=t^\eta$ for every $t>0$. 

\section{\textbf{{Problem Description and Modeling Assumptions}}}\label{sec:model}
Let $\xxi$ denote the vector of losses on $d$ risky assets,
with unknown law $Q\in\mathcal M_p(\mathcal E)$, where
$\mathcal E\subseteq\mathbb R^d$ is a closed cone and
$p\in[1,\infty)$. Let $\mathcal X\subseteq\mathbb R^d$ denote the set of feasible portfolios. A portfolio $\xx\in\mathcal X$
incurs loss $\ell(\xx,\xxi):=\xx^\intercal\xxi$.  For $\beta\in(0,1)$ and $P\in\mathcal M_p(\mathbb R^d)$,
let $\DRM(\xx,P)$ denote a law-invariant coherent risk
measure associated with the upper $\beta$-tail of
$\ell(\xx,\xxi)$ under $P$. 
The population optimal value and solution set are
\begin{equation}\label{eqn:true_risk}
\DRM(Q):=\min_{\xx\in\mathcal X}\DRM(\xx,Q),
\qquad
\Solset^\star(Q):=
\operatorname*{argmin}_{\xx\in\mathcal X}\DRM(\xx,Q).
\end{equation}

For $P_1,P_2\in\mathcal M_p(\mathbb R^d)$, define their
$p$-Wasserstein distance by
\[
\mathcal W_p(P_1,P_2)
:=
\inf_{\substack{\xxi_1\sim P_1\\\xxi_2\sim P_2}}
\left(\Expc\|\xxi_1-\xxi_2\|^p\right)^{1/p},
\]
where the infimum is over all couplings of $P_1$ and $P_2$
\citep[Chapter~6]{villani2008optimal}. For $P_0\in\mathcal M_p(\mathbb R^d)$ and radius $\delta\geq0$,
define the Wasserstein ambiguity set
\begin{equation*}
\mathcal P_\delta(P_0)
:=
\left\{P\in\mathcal M_p(\mathbb R^d):
\mathcal W_p(P,P_0)\leq\delta\right\}.
\end{equation*}
Writing $\DRM(\xx,\mathcal P):=
\sup_{P\in\mathcal P}\DRM(\xx,P)$, the robust optimal
value and solution set are
\begin{equation}\label{eqn:dist_risk}
\DRM\!\left(\mathcal P_\delta(P_0)\right)
:=
\min_{\xx\in\mathcal X}
\DRM\!\left(\xx,\mathcal P_\delta(P_0)\right),
\qquad
\Solset^\star\!\left(\mathcal P_\delta(P_0)\right)
:=
\operatorname*{argmin}_{\xx\in\mathcal X}
\DRM\!\left(\xx,\mathcal P_\delta(P_0)\right).
\end{equation}
Under Assumptions~\ref{assume:constraint_set}
and~\ref{assume:tail_risk_measures} below, the minima
in~\eqref{eqn:true_risk} and~\eqref{eqn:dist_risk}
are attained. 

\subsection{Model Assumptions}\label{sec:model_requirements}
We first impose a standard regularity condition on the set of feasible portfolios.

\begin{assumption}[\textbf{Feasible Portfolios}]
\label{assume:constraint_set} $\mathcal X\subset\mathbb R^d$ is nonempty,
compact and convex, with $\mv 0\notin\mathcal X$.
\end{assumption} 
This assumption accommodates standard portfolio constraints,
including minimum expected return requirements
\citep{markowitz1952portfolio}, tracking-error constraints
\citep{jorion2003tracking} and upper bounds on portfolio
variance \citep{lobo2007portfolio}. It rules out the
trivial decision of making no investment while allowing
for short positions. We take Assumption~\ref{assume:constraint_set} to hold throughout the rest of this paper. For $P\in\mathcal M_p(\mathbb R^d)$, $\xx\in\mathcal X$
and $s\in(0,1)$, define
\begin{equation}\label{eqn:VaR}
\operatorname{VaR}_{1-s}(\xx,P)
:=
\inf\{z\in\mathbb R:
P(\xx^\intercal\xxi>z)\leq s\}.
\end{equation}

\begin{assumption}[\textbf{Spectral Tail Risk}]
\label{assume:tail_risk_measures}
Let $q$ be the conjugate exponent of $p$, with $q=\infty$
when $p=1$. There exists a nonnegative, non-increasing
function $b\in L^q(0,1)$ satisfying
$\int_0^1 b(t)\,dt=1$ such that, for every
$\xx\in\mathcal X$, $P\in\mathcal M_p(\mathbb R^d)$
and $\beta\in(0,1)$,
\begin{equation}\label{eqn:drm_tails}
\DRM(\xx,P)
=
\int_0^1 b(t)\operatorname{VaR}_{1-\beta t}(\xx,P)\,dt.
\end{equation}
\end{assumption} 

The above conditions on $b$
ensure that $\DRM$ is a coherent spectral risk measure
\citep[Theorem~2.5]{acerbi2002spectral} depending only on
the upper $\beta$-tail of the portfolio loss. Further,
$b\in L^q(0,1)$ ensures finiteness of $\DRM(\xx,P)$ for
every $P\in\mathcal M_p(\mathbb R^d)$ by Hölder's
inequality. Several commonly used risk measures satisfy \eqref{eqn:drm_tails}: for instance, CVaR corresponds to $b\equiv1$. For $p>1$, the assumption
also accommodates power distortions $b(t)=\kappa t^{\kappa-1}$ with $1/p<\kappa\leq1$ and
tail-normalized Wang transforms $b(t)=\exp(-\lambda\Phi^{-1}(t)-\lambda^2/2)$ with $\lambda\geq0$, where $\Phi$ denotes the standard normal distribution function. 

\noindent{\textbf{Assumption on tail structure:}} We model the joint tail behavior of asset losses through
a form of multivariate regular variation with asymptotically
Pareto tails. Let
$\mathcal E_0:=\mathcal E\setminus\{\mv 0\}$ and denote
by $\mv M_0$ the class of nonnegative Borel measures on
$\mathcal E_0$ that are finite on sets bounded away
from the origin. 

\begin{definition}[\textbf{$\mv M_0$-convergence}]
\label{def:convergence_concept}
For $\mu_n,\mu\in\mv M_0$, we write
$\mu_n\xrightarrow{\mv M_0}\mu$ if
$\mu_n(B)\to\mu(B)$ for every Borel set
$B\subseteq\mathcal E_0$ bounded away from the origin
and satisfying $\mu(\partial B)=0$
\citep[Theorem~2.4]{hult2006regular}.
\end{definition}

\begin{assumption}[\textbf{Multivariate Pareto Tails}]
\label{assume:HT}
There exist $\gamma>p$ and a nonzero measure
$\nu^\star\in\mv M_0$ such that
\begin{equation}\label{eq:mrv_measure}
\mu_r(\cdot):=r^\gamma Q(r\,\cdot)
\xrightarrow{\mv M_0}\nu^\star
\qquad\text{as }r\to\infty,
\end{equation}
where $rB:=\{r\zz:\zz\in B\}$. Moreover,
\begin{equation}\label{eq:uniform_tail_nondegeneracy}
\inf_{\xx\in\mathcal X}\nu^\star(A_{\xx})>0,
\qquad
A_{\xx}:=\{\zz\in\mathcal E_0:
\xx^\intercal\zz>1\}.
\end{equation}
\end{assumption}

The limiting measure $\nu^\star$ is homogeneous of order
$-\gamma$ and admits the polar representation $\nu^\star(dr,d\pphi)
=
\gamma r^{-\gamma-1}\,dr\,H^\star(d\pphi),$
where $H^\star$ is a finite measure on
$S:=\sphere\cap\mathcal E$
\citep[Proposition~3.1]{segers2017polar}.
In particular, writing $c:=H^\star(S)>0$, we have
\[
Q(\|\xxi\|>r)\sim cr^{-\gamma},
\qquad
\mathcal L_Q\left(
\frac{\xxi}{\|\xxi\|}
\,\middle|\,\|\xxi\|>r
\right)
\xrightarrow{d}\frac{H^\star}{c}.
\]
Thus, shock magnitudes have asymptotically Pareto tails,
while the limiting distribution of shock directions
characterizes extremal dependence. 

Assumption~\ref{assume:HT} requires neither $Q$ nor
$H^\star$ to admit a density. It accommodates discrete,
absolutely continuous and singular angular measures,
including common-shock models and  angular
measures supported on the axes arising from independent heavy-tailed asset losses,
subject to~\eqref{eq:uniform_tail_nondegeneracy}. Assumptions~\ref{assume:tail_risk_measures} and~\ref{assume:HT} together ensure that $\DRM$ has a sufficiently regular tail asymptotic. 
For a limiting tail measure $\nu^\star$ with angular measure
$H^\star$, define the asymptotic portfolio risk factor
\begin{equation}\label{eqn:w_x}
w^\star(\xx;\nu^\star)
:=
\bigl[\nu^\star(A_{\xx})\bigr]^{1/\gamma}
=
\left[
\int_{\sphere\cap\mathcal E}
(\xx^\intercal\pphi)_+^\gamma\,H^\star(d\pphi)
\right]^{1/\gamma}.
\end{equation}
When $\nu^\star$ is the limiting tail measure of the
data-generating distribution $Q$, we simply write
$w^\star(\xx)$.

\begin{proposition}[\textbf{Tail Asymptotics of Spectral Risk}]
\label{prop:tails_of_rho}
Suppose Assumptions~\ref{assume:constraint_set},
\ref{assume:tail_risk_measures} and~\ref{assume:HT} hold.
Then
\begin{equation}\label{eqn:tails_of_rho}
\lim_{\beta\downarrow0}
\sup_{\xx\in\mathcal X}
\left|\beta^{1/\gamma}\DRM(\xx,Q)
-K_{\gamma,b}w^\star(\xx)\right|=0,
\qquad
K_{\gamma,b}:=\int_0^1t^{-1/\gamma}b(t)\,dt
\in(0,\infty).
\end{equation}
\end{proposition}

The spectral weight $b$ enters the limiting objective
only through the multiplicative constant $K_{\gamma,b}$.
Consequently, all risk measures satisfying
Assumption~\ref{assume:tail_risk_measures} yield the same
limiting portfolio selection problem under $Q$, namely
minimization of $w^\star$ over $\mathcal X$.
For nonnegative asset losses, \citet[Section~5]{Mainik}
derive this reduction for spectral risk measures from
a point-wise asymptotic approximation.
Proposition~\ref{prop:tails_of_rho} establishes the corresponding approximation
uniformly over $\mathcal X$.

\section{\textbf{Asymptotic Analysis of Wasserstein DRO}}
\label{sec:asym_worst_case}

\subsection{Phase Transition in Portfolio Selection}
We first examine how the Wasserstein radius affects portfolio
selection for a fixed nominal distribution $P_0$. The following
reformulation, obtained from
\citet[Proposition~2]{wu2022generalization}, expresses
worst-case tail risk as the sum of nominal tail risk
and a norm penalty that is independent of $P_0$.

\begin{lemma}[\textbf{Worst-Case Risk under Wasserstein Ambiguity}]
\label{lem:wc_risk_under_wass}
Suppose Assumption~\ref{assume:tail_risk_measures} holds.
Then, for every $\beta\in(0,1)$, $\delta\geq0$,
$\xx\in\mathcal X$ and $P_0\in\mathcal M_p(\mathbb R^d)$,
\begin{equation}\label{eqn:wc_risk_under_wass}
\DRM(\xx,\mathcal P_\delta(P_0))
=
\DRM(\xx,P_0)
+
\|b\|_q\frac{\delta}{\beta^{1/p}}\|\xx\|.
\end{equation}
\end{lemma}
Suppose now that $P_0$ satisfies Assumption~\ref{assume:HT},
with tail exponent $\gamma$, limiting tail measure
$\nu_0^\star$ and angular measure $H_0^\star$.
By Proposition~\ref{prop:tails_of_rho}, nominal tail risk
grows at rate $\beta^{-1/\gamma}$ as $\beta\downarrow0$.
In contrast, for any fixed positive radius, the Wasserstein
premium grows at the faster rate $\beta^{-1/p}$, since
$\gamma>p$. Allowing the radius $\delta_\beta$ to vary with the target
tail probability, the two terms are of the same order when
$\delta_\beta\asymp\beta^{1/p-1/\gamma}$. This identifies
$\beta^{1/p-1/\gamma}$ as the \emph{critical scale} for
the Wasserstein radius. Accordingly, define the normalized
radius
\begin{equation}\label{eq:normalized_radius}
s_\beta:=\delta_\beta\beta^{1/\gamma-1/p}.
\end{equation}
The following proposition characterizes the limiting
objective in terms of $s_\beta$.

\begin{proposition}[\textbf{Asymptotics of Worst-Case Risk}]
\label{prop:unif_convergence_of_wc_risk_measure}
Suppose Assumptions~\ref{assume:constraint_set}
and~\ref{assume:tail_risk_measures} hold and $P_0$
satisfies Assumption~\ref{assume:HT}. Let $\delta_\beta\geq0$ and define $s_\beta$ by
\eqref{eq:normalized_radius}.
Then the following limits hold uniformly over
$\xx\in\mathcal X$ as $\beta\downarrow0$. 
\begin{enumerate}
\item[(i)] If $s_\beta\to\infty$, then
\[
\frac{\beta^{1/p}}{\delta_\beta}
\DRM(\xx,\mathcal P_{\delta_\beta}(P_0))
\longrightarrow
\|b\|_q\|\xx\|.
\]

\item[(ii)] If $s_\beta\to\lambda\in[0,\infty)$, then
\[
\beta^{1/\gamma}
\DRM(\xx,\mathcal P_{\delta_\beta}(P_0))
\longrightarrow
K_{\gamma,b}w^\star(\xx;\nu_0^\star)
+\lambda\|b\|_q\|\xx\|.
\]
\end{enumerate}
\end{proposition} 

Proposition~\ref{prop:unif_convergence_of_wc_risk_measure}
identifies two regimes of robustification.

\begin{enumerate}
\item[(i)] \textbf{Over-robustification ($s_\beta\to\infty$).}
For radii of larger order than $\beta^{1/p-1/\gamma}$,
the Wasserstein premium dominates nominal tail risk.
Since $\gamma>p$, this can occur \emph{even when}
$\delta_\beta\to0$. Thus, an inappropriately chosen
vanishing radius can eliminate the influence of extremal
dependence on portfolio choice.

\item[(ii)] \textbf{Tail-compatible robustification
($s_\beta\to\lambda\in[0,\infty)$).}
At the critical scale ($\lambda>0$), portfolio choice
reflects a trade-off between nominal tail risk and the
Wasserstein premium. Below this scale ($\lambda=0$),
nominal tail risk alone determines the limiting objective.
\end{enumerate}

Heavier tails (smaller $\gamma$) allow for larger
Wasserstein radii before the premium dominates, since
nominal tail risk grows more rapidly as $\beta\downarrow0$.
Increasing $p$ has a similar effect, consistent with
Wasserstein balls of a given radius becoming more
restrictive as $p$ increases. While the critical scale
is independent of the spectral weight $b$, the trade-off
between nominal tail risk and robustification at this
scale depends on $b$ through the ratio
$\|b\|_q/K_{\gamma,b}$.

\subsection{Asymptotic Optimal Values and Portfolio Selection}
\label{subsec:asymptotic_behavior}

We next examine how the two regimes identified in
Proposition~\ref{prop:unif_convergence_of_wc_risk_measure}
affect the optimal value and portfolio choice.
For $\lambda\in[0,\infty)$, define
\[
w_\lambda(\xx;\nu^\star)
:=
K_{\gamma,b}w^\star(\xx;\nu^\star)
+\lambda\|b\|_q\|\xx\|,
\]
and let
\[
I_\lambda(\nu^\star)
:=
\min_{\xx\in\mathcal X}w_\lambda(\xx;\nu^\star),
\qquad
\mathcal X_\lambda^\star(\nu^\star)
:=
\arg\min_{\xx\in\mathcal X}w_\lambda(\xx;\nu^\star).
\]
Write $\mathcal X_\beta^\star
:=\Solset^\star(\mathcal P_{\delta_\beta}(P_0))$
and let $\xx_{\min}$ denote the unique minimum-norm
portfolio in $\mathcal X$.

\begin{theorem}[\textbf{Phase Transition in Robust Portfolios}]
\label{thm:asymp_wc_risk}
Suppose the conditions of
Proposition~\ref{prop:unif_convergence_of_wc_risk_measure}
hold. 
\begin{enumerate}
\item[(i)] If $s_\beta\to\infty$, then
\[
\frac{\beta^{1/p}}{\delta_\beta}
\DRM(\mathcal P_{\delta_\beta}(P_0))
\longrightarrow
\|b\|_q\|\xx_{\min}\|,
\qquad
\sup_{\xx\in\mathcal X_\beta^\star}
\|\xx-\xx_{\min}\|\longrightarrow0.
\]

\item[(ii)] If $s_\beta\to\lambda\in[0,\infty)$, then
\[
\beta^{1/\gamma}
\DRM(\mathcal P_{\delta_\beta}(P_0))
\longrightarrow
I_\lambda(\nu_0^\star),
\qquad
\sup_{\xx\in\mathcal X_\beta^\star}
\operatorname{dist}
\bigl(\xx,\mathcal X_\lambda^\star(\nu_0^\star)\bigr)
\longrightarrow0.
\]
\end{enumerate}
\end{theorem} 

Theorem~\ref{thm:asymp_wc_risk}(i) shows that excessive
robustification can render portfolio choice asymptotically
independent of the nominal law. On the long-only simplex
$\mathcal X=\{\xx\in\mathbb R_+^d:\sum_{i=1}^d x_i=1\}$,
this results in uniform diversification.
\citet[Proposition~3]{pflug2012investment} establish
the same limiting allocation for a fixed risk functional
as the ambiguity radius tends to infinity. Our result
shows that, as we move deeper into the tail, even a
vanishing radius suffices, provided it decays more
slowly than $\beta^{1/p-1/\gamma}$. At the critical scale ($s_\beta\to\lambda>0$),
robustification increases the optimal value to leading
order, whereas below this scale ($s_\beta\to0$),
the nominal optimal value is preserved to first order.
The following corollary shows that, under uniqueness
of the limiting nominal optimizer, subcritical
robustification also preserves portfolio choice
asymptotically. 

\begin{corollary}[\textbf{Portfolio Stability under Subcritical Robustification}]
\label{prop:subcritical_portfolio_agreement}
Suppose the conditions of Theorem~\ref{thm:asymp_wc_risk}
hold, $s_\beta\to0$, and
$\mathcal X_0^\star(\nu_0^\star)$ is a singleton.
Then, for any
\[
\xx_{\beta,\mathrm{DRO}}
\in\Solset^\star(\mathcal P_{\delta_\beta}(P_0)),
\qquad
\xx_\beta
\in\Solset^\star(P_0),
\]
we have
$\|\xx_{\beta,\mathrm{DRO}}-\xx_\beta\|\to0$
as $\beta\downarrow0$.
\end{corollary}

The following lemma provides a sufficient condition
for uniqueness of the limiting nominal optimizer.

\begin{lemma}[\textbf{Uniqueness of the Limiting Nominal Portfolio}]
\label{lem:unique_limiting_nominal}
Suppose Assumption~\ref{assume:constraint_set} holds
and $P_0$ satisfies Assumption~\ref{assume:HT}.
Suppose further that, for some $r_0>0$, the restriction
of $P_0$ to $\{\zz:\|\zz\|>r_0\}$ admits a Lebesgue
density $f_{P_0}$ satisfying
\begin{equation}\label{eqn:density_bdd}
f_{P_0}(\zz)\leq C\|\zz\|^{-d-\gamma}
\end{equation}
for some $C>0$ and Lebesgue-a.e. $\zz$ with
$\|\zz\|>r_0$.
Then $w^\star(\cdot;\nu_0^\star)$ has a unique
minimizer over $\mathcal X$.
\end{lemma}

\begin{illustration}\label{num:wc_risk}\em
We illustrate Theorem~\ref{thm:asymp_wc_risk} using
a two-asset portfolio with a centered bivariate Student-$t$
loss distribution having three degrees of freedom,
correlation $0.5$ and marginal scales $1$ and $1.5$.
Thus, although both assets share the same tail exponent
$\gamma=3$, Asset~2 exhibits more severe extreme losses.
We minimize CVaR over the unit simplex under $\mathcal W_1$
ambiguity with a Euclidean ground norm. The nominal
optimal portfolio is $(6/7,1/7)$ at every tail level. Since $p=1$ and $\gamma=3$, the critical radius scale
is $\beta^{2/3}$. Figure~\ref{fig:illustration_thm31}
compares three radius schedules, all of which vanish
as $\beta\downarrow0$.

For $\delta_\beta=0.5\beta$, the robust portfolio
approaches the nominal optimizer, and both
$\beta^{1/3}$-scaled optimal values converge to
$I_0(\nu_0^\star)\approx1.52$. At the critical scale,
$\delta_\beta=0.5\beta^{2/3}$, robustification nearly
doubles the limiting allocation to Asset~2, from
$14\%$ to $26\%$, while raising the limiting scaled
optimal value to $I_{0.5}(\nu_0^\star)\approx1.93$.
Finally, for $\delta_\beta=0.5\beta^{1/3}$, the robust
portfolio approaches equal weighting despite the
difference in marginal tail scales, and the scaled
optimal value diverges.

\begin{figure}[htbp]
    \centering
    \includegraphics[width=\linewidth]
    {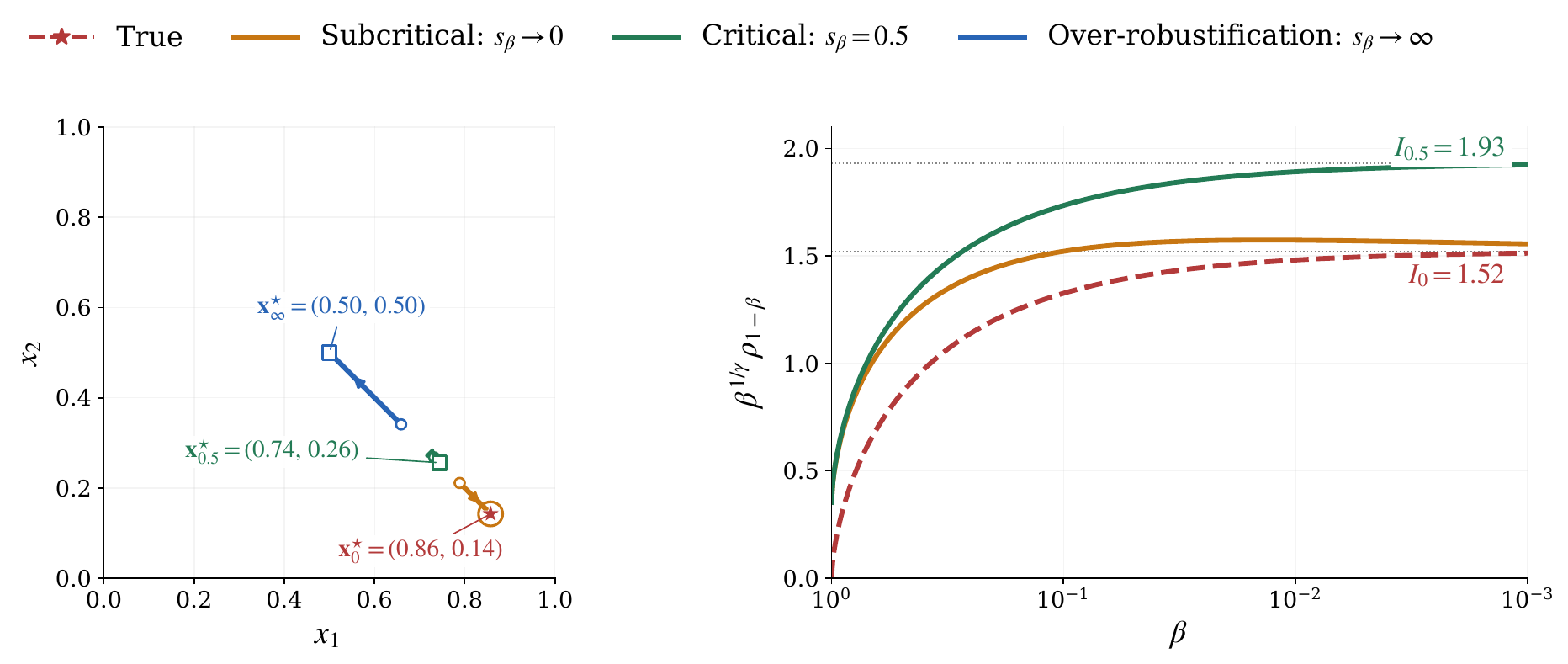}
    \caption{Portfolio selection under three vanishing
    Wasserstein radius schedules.
    \textbf{Left:} Optimal portfolio weights, with arrows
    indicating decreasing $\beta$ and the red star marking
    the nominal optimizer.
    \textbf{Right:} Nominal and robust optimal values scaled by $\beta^{1/3}$. Here the nominal law is taken to be the true law. The over-robustified value
    is omitted as it diverges on this scale.}
    \label{fig:illustration_thm31}
\end{figure}
\end{illustration}

\subsection{Limitations of Radius Calibration under a Fixed Nominal Law} We next investigate the limits of radius calibration when the nominal distribution correctly captures the tail behavior of loss magnitudes but misrepresents extremal dependence. To isolate these limits, we allow the radius to be chosen with full knowledge of the true distribution.  Fix $\gamma>p$ and $c>0$, and let $\HT(\gamma,c)$ denote
the class of laws $Q$ satisfying Assumption~\ref{assume:HT}
with tail exponent $\gamma$ and
$H_Q^\star(\sphere\cap\mathcal E)=c$. All laws in this
class satisfy $Q(\|\xxi\|>r)\sim cr^{-\gamma}$ as
$r\to\infty$, but may differ in their extremal dependence.
For $\Delta>0$, let
\[
\mathfrak D_\gamma(\Delta)
:=
\left\{
\{\delta_\beta\}_{0<\beta<1}:
\delta_\beta\geq0,\quad
\limsup_{\beta\downarrow0}s_\beta\leq\Delta
\right\}.
\]

\begin{proposition}[\textbf{Impossibility of Uniform Radius Calibration}]
\label{prop:no_fixed_nominal}
Suppose Assumption~\ref{assume:tail_risk_measures} holds
and fix $P_0\in\HT(\gamma,c)$.
\begin{enumerate}
\item[(i)] \textbf{Overestimation.}
If, for some $\xx_0^\star\in\mathcal X_0^\star(\nu_0^\star)$, $\operatorname{Var}\!\left(
\bigl((\xx_0^\star)^\intercal\Pphi\bigr)_+^\gamma
\right)>0,$ where $ \Pphi\sim H_0^\star/c$, then there exists $Q_-\in\HT(\gamma,c)$ with the same
radial distribution as $P_0$ such that, for every
nonnegative radius schedule,
\[
\liminf_{\beta\downarrow0}
\frac{\DRM(\mathcal P_{\delta_\beta}(P_0))}{\DRM(Q_-)}
\geq
\frac{I_0(\nu_0^\star)}{I_0(\nu_{Q_-}^\star)}>1.
\]

\item[(ii)] \textbf{Underestimation.}
If $I_\Delta(\nu_0^\star)
<\sup_{Q\in\HT(\gamma,c)}I_0(\nu_Q^\star)$
for some $\Delta>0$, then there exists $Q_+\in\HT(\gamma,c)$ with the same
radial distribution as $P_0$ such that, 
for every radius schedule in $\mathfrak D_\gamma(\Delta)$,
\[
\limsup_{\beta\downarrow0}
\frac{\DRM(\mathcal P_{\delta_\beta}(P_0))}{\DRM(Q_+)}
\leq
\frac{I_\Delta(\nu_0^\star)}{I_0(\nu_{Q_+}^\star)}<1.
\]
\end{enumerate}
\end{proposition}

Since every Wasserstein ball contains its center,
overestimation of the minimum tail risk under the nominal
distribution persists regardless of the radius. Thus, no radius
schedule recovers the true optimal value for every law in
$\HT(\gamma,c)$. Underestimation,
on the other hand, can be corrected by allowing a
sufficiently large radius. The following example shows
that even exact recovery of the optimal value in such a case can leave
substantial portfolio suboptimality.

\begin{example}[\textbf{Exact Recovery of the Optimal Value
and Persistent Optimality Gap}]
\label{ex:exact_value_regret}\em
Consider two assets with
$\mathcal X=\{\xx=(x,1-x):0\leq x\leq1\}$ and $1\leq p<2$.
Let $\xxi=R\Pphi$, where $R$ and $\Pphi$ are independent
and $\mathbb P(R>r)=r^{-2}$ for $r\geq1$. Under $P_0$,
$\Pphi$ takes values $\mathbf e_1$ and $\mathbf e_2$ with
probabilities $9/10$ and $1/10$, respectively. Under $Q$,
$\Pphi=(3,1)^\intercal/\sqrt{10}$ almost surely. Both laws belong to $\HT(2,1)$ and have identical radial
distributions and marginal upper tails. Indeed, for $u\geq1$,
\[
P_0(\xi_1>u)=Q(\xi_1>u)=\frac{9}{10u^2},
\qquad
P_0(\xi_2>u)=Q(\xi_2>u)=\frac{1}{10u^2}.
\]
Under $P_0$, the two assets never incur positive losses
simultaneously, whereas under $Q$, both losses are driven
by a common shock. For $u\geq1$, the portfolio loss satisfies
\[
P_0(\xx^\intercal\xxi>u)
=\frac{9x^2+(1-x)^2}{10u^2},
\qquad
Q(\xx^\intercal\xxi>u)
=\frac{(1+2x)^2}{10u^2}.
\]
Inverting these expressions and applying~\eqref{eqn:drm_tails}
gives, for $\beta<9/100$ and every $\xx\in\mathcal X$,
\[
\begin{aligned}
\frac{\beta^{1/2}}{K_{2,b}}\DRM(\xx,P_0)
=\sqrt{(x-1/10)^2+9/100},\quad \text{and}\quad \frac{\beta^{1/2}}{K_{2,b}}\DRM(\xx,Q)
=\frac{1+2x}{\sqrt{10}}.
\end{aligned}
\]
The nominal optimizer allocates $10\%$ to the first asset,
whereas the population optimizer invests entirely in the
second. By Lemma~\ref{lem:wc_risk_under_wass}, with
$t=s_\beta\|b\|_q/K_{2,b}$,
\[
\frac{\beta^{1/2}}{K_{2,b}}
\DRM(\xx,\mathcal P_{\delta_\beta}(P_0))
=\sqrt{(x-1/10)^2+9/100}+t\|(x,1-x)\|.
\]
Since both the nominal risk and the portfolio norm are
strictly decreasing on $[0,1/10]$, every robust optimizer
$\xx_\beta=(x_\beta,1-x_\beta)$ satisfies $x_\beta\geq1/10$.
Thus, for every radius,
\[
\frac{\DRM(\xx_\beta,Q)}{\DRM(Q)}-1
=2x_\beta\geq 0.2.
\]

Nevertheless, the radius can be chosen to recover the
population optimal value exactly. Since
$1/\sqrt{2}\leq\|(x,1-x)\|\leq1$, the normalized robust
minimum is continuous and strictly increasing in $t$,
rising from $3/10$ to infinity. It therefore equals the
normalized population minimum $1/\sqrt{10}$ at a unique
$t^\star>0$. Hence, for every $\beta<9/100$,
\[
\delta_\beta^\star
=\frac{K_{2,b}t^\star}{\|b\|_q}\beta^{1/p-1/2}
\quad\Longrightarrow\quad
\DRM(\mathcal P_{\delta_\beta^\star}(P_0))=\DRM(Q).
\]
Numerically, $t^\star\approx0.01796$ and the corresponding
optimizer has $x_\beta\approx0.10473$, yielding a relative
optimality gap of approximately $20.95\%$.
\end{example} 

Under the nominal law, investing in both assets reduces
tail risk because only one asset incurs a loss at a time.
Under the common shock, any exposure to the first asset
increases tail risk. The Wasserstein penalty favors a more
even allocation and thus reinforces the nominal incentive
to diversify. Even with correctly specified marginal tails,
no choice of radius can overcome this error in modeling
extremal dependence. 

\section{\textbf{Design and Analysis of Extreme Value DRO}}
\label{sec:ev_dro}

The preceding section shows that radius calibration alone
cannot, in general, compensate for misspecification of
extremal dependence. We therefore draw on extreme value
theory (EVT) to construct a nominal law $Q_\beta$ that
adapts to the target tail probability $\beta$. We
extrapolate loss magnitudes from an intermediate tail
level using a Pareto law and capture extremal dependence
through the directions of intermediate exceedances.

\subsection{Choice of Nominal Distribution}
\label{subsec:choice_of_nominal}
For a target tail probability $\beta$, choose an
intermediate tail probability
\begin{equation}\label{eq:intermediate_tail_level}
\beta_0=\beta^\tau,\qquad \tau\in(0,1).
\end{equation}
Thus, $\beta_0\to0$ and $\beta/\beta_0\to0$ as
$\beta\downarrow0$. The intermediate level moves
sufficiently far into the tail to capture extremal
dependence while retaining a much larger exceedance
probability than the target level. Let $R:=\|\xxi\|$ and define the intermediate radial threshold $u_0:=\inf\{u\geq0:Q(R>u)\leq\beta_0\}.$ For sufficiently small $\beta$, $u_0>0$. Define the
conditional angular distribution
\[
Q_{\Pphi,\beta_0}
:=
\operatorname{Law}\!\left(
\frac{\xxi}{\|\xxi\|}\,\middle|\,R>u_0
\right).
\]
We construct $Q_\beta$ by replacing the radial tail
above $u_0$ with a Pareto distribution. Specifically,
for every Borel set $B\subseteq\mathcal E$, define 
\begin{equation}\label{eqn:nominal_mv_corrected}
\begin{aligned}
Q_\beta(B)
=Q\bigl(B\cap\{\zz:\|\zz\|\leq u_0\}\bigr) +
Q(R>u_0)
\int_{\sphere\cap\mathcal E}\int_{u_0}^\infty
\mv{1}_B(\rho\pphi)
\gamma u_0^\gamma\rho^{-\gamma-1}\,d\rho\,
Q_{\Pphi,\beta_0}(d\pphi).
\end{aligned}
\end{equation}
Thus, $Q_\beta$ agrees with $Q$ on the region
$\{\zz:\|\zz\|\leq u_0\}$ and preserves both the
probability of exceeding $u_0$ and the conditional
distribution of exceedance directions. Above $u_0$,
the radial component follows a Pareto law and is
independent of the direction, consistent with the
limiting polar representation of $\nu_Q^\star$.
Since $\gamma>p$, $Q_\beta\in\mathcal M_p(\mathcal E)$.

\begin{theorem}[\textbf{First-Order Guarantees for EVT-DRO}]
\label{thm:HT_vanishing_error}
Suppose Assumption~\ref{assume:tail_risk_measures} holds
and $Q\in\HT(\gamma,c)$. Let $Q_\beta$ be defined by
\eqref{eqn:nominal_mv_corrected}, with $\beta_0$ as in
\eqref{eq:intermediate_tail_level}. For any positive
sequence $r_\beta\to0$, set
$\bar\delta_\beta:=r_\beta\beta^{1/p-1/\gamma}$.
Then, 
\begin{align}
\sup_{0\leq\delta\leq\bar\delta_\beta}
\left|
\frac{\DRM(\mathcal P_\delta(Q_\beta))}
     {\DRM(Q)}-1
\right|
&\longrightarrow0,
\label{eqn:vanishing_error}\\
\sup_{0\leq\delta\leq\bar\delta_\beta}
\sup_{\xx\in\Solset^\star(Q)
\,\cup\,\Solset^\star(\mathcal P_\delta(Q_\beta))}
\operatorname{dist}
\bigl(\xx,\mathcal X_0^\star(\nu_Q^\star)\bigr)
&\longrightarrow0,
\label{eqn:uniform_radius}\\
\sup_{0\leq\delta\leq\bar\delta_\beta}
\sup_{\xx\in\Solset^\star(\mathcal P_\delta(Q_\beta))}
\left(
\frac{\DRM(\xx,Q)}{\DRM(Q)}-1
\right)
&\longrightarrow0.
\label{eqn:vanishing_population_regret}
\end{align}
If $\mathcal X_0^\star(\nu_Q^\star)$ is a singleton, then
$\sup_{0\leq\delta\leq\bar\delta_\beta}
\sup_{\xx\in\Solset^\star(Q),\,
      \zz\in\Solset^\star(\mathcal P_\delta(Q_\beta))}
\|\xx-\zz\|\to0$. 
\end{theorem} 
Theorem~\ref{thm:HT_vanishing_error} establishes that
both the EVT-DRO optimal value and the tail risk of
the resulting portfolios under $Q$ are asymptotically
equivalent to the population optimal value, even when
the limiting optimizer is nonunique. Under uniqueness,
the EVT-DRO and population portfolios selected at the
same risk level also approach each other. Uniformity
over the prescribed range of radii ensures that errors
in radius calibration do not compromise the vanishing optimality gap, provided the radius remains subcritical.

Since the same first-order guarantees hold for every
subcritical radius, they leave open whether, and to what
extent, robustification can improve the approximation
of the population optimal value. In particular, can the
Wasserstein radius be calibrated to offset the bias
introduced by extrapolation from the intermediate
threshold? If so, how does such a calibration affect
portfolio weights and the relative optimality gap? 

\subsection{Sensitivity of Optimal Values and Portfolios}
We address these questions through a second-order
analysis, focusing on the regime in which the extrapolation
bias and the Wasserstein premium are of comparable
magnitude in the normalized objective. While
Assumption~\ref{assume:HT} ensures that the former
vanishes as $\beta\downarrow0$, it provides no information
about its rate of decay or sign. To characterize both,
we strengthen Assumption~\ref{assume:HT}. For a signed Radon measure $\mu$ on $\mathcal E_0$,
let $\mu=\mu^+-\mu^-$ denote its Jordan decomposition
\citep[Section~17.2]{royden2010real}, and let
$|\mu|:=\mu^++\mu^-$ denote its total variation measure.
\begin{assumption}[\textbf{Second-Order Multivariate Pareto Tails}]
\label{assume:HT2}
Suppose Assumption~\ref{assume:HT} holds. There exist $\rho<0$,
an eventually positive function $a_2\in\RV_\rho$ and
a nonzero signed Radon measure $\chi^\star$ on
$\mathcal E_0$, with finite total variation on sets
bounded away from the origin, such that
\begin{equation}\label{eq:second_order_mrv}
\frac{(\mu_r-\nu^\star)^\pm}{a_2(r)}
\xrightarrow{\mv M_0}
(\chi^\star)^\pm
\qquad\text{as }r\to\infty,
\end{equation}
where $\mu_r(\cdot):=r^\gamma Q(r\,\cdot)$ and convergence
holds separately for the positive and negative parts. 
\end{assumption} 
Assumption~\ref{assume:HT2} specifies both the rate
$a_2(r)$ at which the rescaled tail measure approaches
its limit and the signed measure $\chi^\star$ governing
the leading deviation. In particular, applying the
Portmanteau theorem separately to the two Jordan
components yields, for every Borel set $B$ bounded
away from the origin with $|\chi^\star|(\partial B)=0$,
\[
\mu_r(B)=\nu^\star(B)+a_2(r)\chi^\star(B)
+o(a_2(r)).
\]
Convergence against continuous test functions alone need
not imply this expansion, as positive and negative
deviations may cancel. Following
\citet[Section~4.2]{resnick2002hidden}, we require separate
convergence of the Jordan components to control the
approximation error uniformly over portfolios. See also
\citet{das2020risk} for a similar approach to risk
aggregation.

\smallskip
\noindent\textbf{Extrapolation bias and Wasserstein premium.}
Write $u_\beta:=u_0$ for the intermediate radial threshold
in Section~\ref{subsec:choice_of_nominal} and let
$t_\beta:=a_2(u_\beta)$. Since
$u_\beta\sim(c/\beta_0)^{1/\gamma}$ and $\beta/\beta_0\to0$,
regular variation of $a_2$ with index $\rho<0$ implies
$a_2(\beta^{-1/\gamma})=o(t_\beta)$. Thus, the second-order
correction at the target level is negligible relative to
that inherited from the intermediate threshold. To characterize the resulting extrapolation bias, let
$S:=\sphere\cap\mathcal E$ and define the signed angular
measure $H_2(D):=\chi^\star(\{\zz:\|\zz\|>1,\,
\zz/\|\zz\|\in D\})$ for Borel sets $D\subseteq S$.
The leading bias in normalized portfolio risk is
determined by
\begin{equation}\label{eq:angular_risk_direction}
B(\xx):=
\frac{K_{\gamma,b}}{\gamma}
[w^\star(\xx)]^{1-\gamma}
\int_S(\xx^\intercal\pphi)_+^\gamma\,H_2(d\pphi).
\end{equation}
Unlike the Wasserstein premium, this bias can have
either sign. When $s_\beta/t_\beta\to\lambda\in[0,\infty)$,
their combined effect at scale $t_\beta$ is captured by
\begin{equation}\label{eq:combined_risk_direction}
G_\lambda(\xx):=B(\xx)+\lambda\|b\|_q\|\xx\|.
\end{equation}

\smallskip
\noindent\textbf{Portfolio displacement.}
While the leading error in the optimal value depends on
the values of $G_\lambda$ at the limiting optimizers,
changes in portfolio weights depend on how this function
varies in their vicinity. To characterize the latter,
write $w_0:=K_{\gamma,b}w^\star$ and suppose
$\mathcal X^\star:=\mathcal X_0^\star(\nu_Q^\star)
=\{\xx^\star\}$. Of interest in the following sensitivity analysis are feasible directions
along which the limiting tail risk remains unchanged
to first order. These constitute the critical cone
$C^\star:=\{\hh\in T_{\mathcal X}(\xx^\star):
\nabla w_0(\xx^\star)^\intercal\hh=0\}$, where $T_{\mathcal X}(\xx^\star)$ denotes the tangent
cone to $\mathcal X$ at $\xx^\star$
\citep[Definition~6.1]{RockafellarWets1998}. Along these directions,
portfolio displacement is governed by the interplay
between the curvature of $w_0$ and the directional
derivatives of $G_\lambda$. Accordingly, under the
regularity conditions in part~(ii) of the next theorem,
define
\begin{equation}\label{eq:portfolio_direction}
\vv_\lambda:=
\operatorname*{argmin}_{\hh\in C^\star}
\left\{
\frac12\hh^\intercal\nabla^2w_0(\xx^\star)\hh
+\nabla G_\lambda(\xx^\star)^\intercal\hh
\right\}.
\end{equation}
The positive definiteness condition in part~(ii) ensures
that the quadratic objective is strictly convex and
coercive on $C^\star$, and hence admits a unique minimizer.
In what follows, write
$\mathcal Q_\beta:=\mathcal P_{\delta_\beta}(Q_\beta)$. 
\begin{theorem}[\textbf{Second-Order Sensitivity of Optimal
Values and Portfolios}]
\label{thm:second_order_evt_dro}
Suppose Assumptions~\ref{assume:tail_risk_measures}
and~\ref{assume:HT2} hold and
$s_\beta/t_\beta\to\lambda\in[0,\infty)$.
Then, as $\beta\downarrow0$,
\begin{enumerate}
\item[(i)] \textbf{Optimal values.}
\begin{equation}\label{eq:second_order_optimal_value}
\beta^{1/\gamma}
\left[\DRM(\mathcal Q_\beta)-\DRM(Q)\right]
=
t_\beta\min_{\xx\in\mathcal X^\star}G_\lambda(\xx)
+o(t_\beta).
\end{equation}

\item[(ii)] \textbf{Optimal portfolios.}
Suppose further that $\mathcal X$ is polyhedral,
$\mathcal X^\star=\{\xx^\star\}$ and $w_0$ is twice
continuously differentiable near $\xx^\star$, with
$\nabla^2w_0(\xx^\star)$ positive definite on
$\operatorname{span}(\mathcal X-\mathcal X)$.
Then, for any $\xx_\beta^\star\in\Solset^\star(Q)$
and $\xx_{\beta,\mathrm{DRO}}^\star
\in\Solset^\star(\mathcal Q_\beta)$,
\begin{equation}\label{eq:second_order_optimal_portfolio}
\xx_{\beta,\mathrm{DRO}}^\star-\xx_\beta^\star
=t_\beta\vv_\lambda+o(t_\beta).
\end{equation}
\end{enumerate}
\end{theorem} 
An important consequence of Theorem~\ref{thm:second_order_evt_dro}
is that eliminating the leading error in the optimal
value need not eliminate the corresponding displacement
in portfolio weights. Indeed, under the conditions of
part~(ii), if $B(\xx^\star)<0$, choosing
$\lambda=-B(\xx^\star)/(\|b\|_q\|\xx^\star\|)$
offsets the extrapolation bias, yielding
$G_\lambda(\xx^\star)=0$. By \eqref{eq:portfolio_direction},
the optimal weights nevertheless differ at order
$t_\beta$ if and only if
$\nabla G_\lambda(\xx^\star)^\intercal\hh<0$
for some $\hh\in C^\star$. The following corollary
quantifies the resulting optimality gap. 

\begin{corollary}[\textbf{Relative Optimality Gap of the EVT-DRO Portfolio}]
\label{cor:true_risk_evt_dro_portfolio}
Under the conditions of
Theorem~\ref{thm:second_order_evt_dro}(ii), every selection
$\xx_{\beta,\mathrm{DRO}}^\star
\in\Solset^\star(\mathcal Q_\beta)$ satisfies
\begin{equation}\label{eq:evt_dro_portfolio_regret}
\frac{\DRM(\xx_{\beta,\mathrm{DRO}}^\star,Q)-\DRM(Q)}
     {\DRM(Q)}
=
\frac{t_\beta^2}{2w_0(\xx^\star)}
\vv_\lambda^\intercal\nabla^2w_0(\xx^\star)\vv_\lambda
+o(t_\beta^2).
\end{equation}
\end{corollary}

Corollary~\ref{cor:true_risk_evt_dro_portfolio} shows that
the relative optimality gap is quadratic in the leading
portfolio displacement, with a coefficient determined by
the curvature of the limiting tail risk. A similar
quadratic dependence arises in divergence-robust
expected-reward maximization \citep{gotoh2021calibration}. To isolate the cost of robustification, suppose
$B\equiv0$ and $s_\beta/t_\beta\to\lambda\in(0,\infty)$.
Since $C^\star$ is a cone, substituting $\hh=\lambda\zz$
in~\eqref{eq:portfolio_direction} gives
$\vv_\lambda=\lambda\vv_1$. The relative optimality gap
then reduces to
\[
\frac{s_\beta^2}{2w^\star(\xx^\star)}
\vv_1^\intercal\nabla^2w^\star(\xx^\star)\vv_1
+o(s_\beta^2).
\]
The tail exponent $\gamma$ and angular measure $H^\star$
determine the curvature of $w^\star$, while the spectral
weight $b$ enters $\vv_1$ through the ratio
$\|b\|_q/K_{\gamma,b}$.

In the presence of extrapolation bias, radius calibration
may be unable to eliminate the leading displacement in
portfolio weights. This occurs, for instance, when the
bias favors a critical direction along which the
Wasserstein premium is unchanged to first order.
Indeed, if some $\hh\in C^\star$ satisfies
$(\xx^\star)^\intercal\hh=0$ and
$\nabla B(\xx^\star)^\intercal\hh<0$, then
$\nabla G_\lambda(\xx^\star)^\intercal\hh<0$
for every $\lambda\geq0$. Hence, $\vv_\lambda\ne\mv 0$,
and the relative optimality gap is $\Theta(t_\beta^2)$
for every fixed $\lambda\geq0$.

We conclude this section by giving a sufficient condition
for the first and second-order tail-measure convergences
in terms of the density of asset losses. Let $\sigma$
denote surface measure restricted to
$S:=\sphere\cap\mathcal E$.

\begin{lemma}[\textbf{A Sufficient Density Condition
for Second-Order Tails}]
\label{lem:density_implies_HT2}
Suppose $Q$ admits a Lebesgue density $f$.
Let $\gamma>0$, $\rho<0$, and let
$a_2\in\mathrm{RV}_\rho$ be eventually positive.
Suppose there exist nonzero functions
$h,h_2\in L^1(\sigma)$, with $h\geq0$, such that
\begin{equation}\label{eq:second_order_density}
\frac{t^{d+\gamma}f(t\,\cdot)-\gamma h}{a_2(t)}
\longrightarrow h_2
\qquad\text{in }L^1(\sigma)
\quad\text{as }t\to\infty.
\end{equation}
Then the convergences in~\eqref{eq:mrv_measure}
and~\eqref{eq:second_order_mrv} hold with
\[
H^\star(d\pphi)=h(\pphi)\,\sigma(d\pphi),
\qquad
\chi^\star(ds,d\pphi)
=s^{-\gamma-1+\rho}h_2(\pphi)\,ds\,\sigma(d\pphi).
\]
In particular, the second-order angular measure is
$H_2(d\pphi)=h_2(\pphi)\,\sigma(d\pphi)/(\gamma-\rho)$.
\end{lemma} 
Uniform convergence over the unit sphere is commonly
imposed in the literature on multivariate regular
variation discussed following Assumption~\ref{assume:HT2}.
Lemma~\ref{lem:density_implies_HT2} shows that the weaker
requirement of convergence in $L^1$ with respect to
surface measure suffices for our purposes. 
\begin{illustration}[\textbf{Radius Calibration and Portfolio Optimality Gap}]
\label{ill:cost_of_robustification}\em
We illustrate how the choice of Wasserstein radius affects
the accuracy of the reported minimum CVaR and the suboptimality
of the resulting portfolio. Consider portfolios
$\xx=(x,1-x)$, $0\leq x\leq1$, and asset losses
$\xxi=R\Pphi$, where $\Pphi\in\{\mathbf e_1,\mathbf e_2\}$,
$\mathbb P(R>r)=r^{-2}$ and
$\mathbb P(\Pphi=\mathbf e_1\mid R=r)=1/4-3/(16r)$
for $r\geq1$. Although the radial tail is exactly Pareto,
the conditional angular distribution satisfies
$\mathbb P(\Pphi=\mathbf e_1\mid R>u)=1/4-1/(8u)$
for $u\geq1$. Thus, extrapolation from an intermediate
threshold understates the relative frequency of extreme
losses on Asset~1, leading to an overallocation to this
asset. Wasserstein robustification counteracts this bias
by favoring allocations closer to equal weighting.

We minimize CVaR under $\mathcal W_1$ ambiguity with
$\beta_0=\sqrt{\beta}$. Assumption~\ref{assume:HT2}
holds with $\gamma=2$, $\rho=-1$ and $a_2(r)=1/r$,
so $t_\beta=\beta^{1/4}$. For $s_\beta=\lambda t_\beta$
and sufficiently small $\beta$, the normalized robust
objective is
\[
\beta^{1/2}\DRM(\xx,\mathcal Q_\beta)
=2\sqrt{(x-3/4)^2+3/16+t_\beta(1-2x)/8}
+\lambda t_\beta\|\xx\|.
\]
The limiting optimal portfolio is $(3/4,1/4)$.
Let $\Delta x_\beta$ denote the difference between the
EVT-DRO and population-optimal weights on Asset~1.
Applying Theorem~\ref{thm:second_order_evt_dro} and
Corollary~\ref{cor:true_risk_evt_dro_portfolio} gives
\[
\begin{aligned}
\frac{\DRM(\mathcal Q_\beta)-\DRM(Q)}{t_\beta\DRM(Q)}
&\longrightarrow\frac{\sqrt{30}\lambda-1}{6},
\qquad
\frac{\Delta x_\beta}{t_\beta}
\longrightarrow\frac{5-\sqrt{30}\lambda}{40},\\
\frac{\DRM(\xx_{\beta,\mathrm{DRO}}^\star,Q)-\DRM(Q)}
     {\DRM(Q)}
&=\frac83(\Delta x_\beta)^2+o(t_\beta^2).
\end{aligned}
\]

Figure~\ref{fig:value_and_regret}(a)-(b) shows that
choosing $\lambda=1/\sqrt{30}$ eliminates the leading
error in minimum CVaR, but the allocation to Asset~1
exceeds its population-optimal level by
$t_\beta/10+o(t_\beta)$. Eliminating the leading
allocation error requires a radius five times as large,
resulting in a relative overestimation of minimum CVaR
by $2t_\beta/3+o(t_\beta)$. For each $\beta\in\{10^{-2},10^{-3},10^{-4}\}$ and
$\lambda\in\{0,0.25,\ldots,1.5\}$, we solve the population
and EVT-DRO problems and plot the relative optimality gap
divided by $t_\beta^2$ against $u=\Delta x_\beta/t_\beta$
in panel~(c). The quadratic approximation $8u^2/3$ from
Corollary~\ref{cor:true_risk_evt_dro_portfolio} is
accurate even at $\beta=10^{-2}$.

\begin{figure}[htbp]
    \centering
    \includegraphics[width=\linewidth]{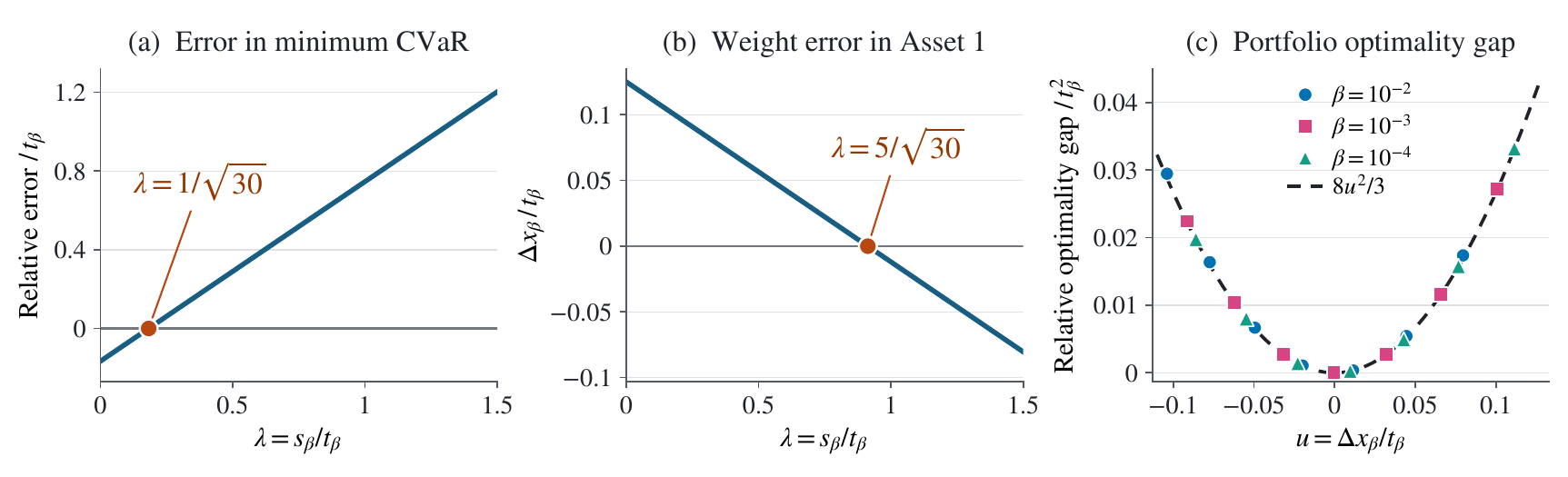}
    \caption{Effect of radius calibration on minimum CVaR
    and portfolio selection.
    \textbf{(a)} Limiting scaled relative error in minimum CVaR.
    \textbf{(b)} Limiting scaled displacement in the weight
    on Asset~1.
    \textbf{(c)} Scaled relative optimality gap against scaled
    portfolio displacement. Markers represent numerical
    solutions and the dashed curve the quadratic approximation
    from Corollary~\ref{cor:true_risk_evt_dro_portfolio}.}
    \label{fig:value_and_regret}
\end{figure}
\end{illustration} 

\section{\textbf{Data-Driven Portfolio Selection and
Tail-Risk Inference}}
\label{sec:robust_inference}

Let $\xxi_1,\ldots,\xxi_n$ be i.i.d. observations from
$Q$. To implement the EVT-DRO formulation of
Section~\ref{sec:ev_dro}, we estimate the tail exponent
and extremal dependence from the $k:=\lfloor n\beta_0\rfloor$
largest observations in norm, where $\beta_0=\beta_0(n)$
is an intermediate tail probability and $1\leq k<n$.
Order the observations so that $R_{(1)}\geq\cdots\geq R_{(n)}$,
where $R_{(i)}:=\|\xxi_{(i)}\|$, breaking ties arbitrarily.
Writing $\hat u_n:=R_{(k+1)}$ and
$\Pphi_{(i)}:=\xxi_{(i)}/R_{(i)}$, the Hill estimator
of the tail exponent and the empirical angular
distribution are given by
\begin{equation}\label{eqn:hat_gamma}
\hat\gamma_n
:=
\left(
\frac1k\sum_{i=1}^k\log\frac{R_{(i)}}{\hat u_n}
\right)^{-1},
\qquad
\hat Q_{\Pphi,\beta_0}^{(n)}
:=
\frac1k\sum_{i=1}^k\delta_{\Pphi_{(i)}}.
\end{equation}

Following~\eqref{eqn:nominal_mv_corrected}, we retain
the empirical distribution below the threshold and
extrapolate beyond it using a Pareto law, yielding
the nominal distribution
\begin{equation}\label{eqn:Q_hat}
\begin{aligned}
\hat Q_\beta^{(n)}
&:=\frac1n\sum_{i=k+1}^n\delta_{\xxi_{(i)}}
+\hat P_\beta^{(n)},\\
\hat P_\beta^{(n)}(dr,d\pphi)
&:=\frac{k}{n}\,
\hat\gamma_n\hat u_n^{\hat\gamma_n}
r^{-\hat\gamma_n-1}\mv 1_{\{r>\hat u_n\}}\,
dr\,\hat Q_{\Pphi,\beta_0}^{(n)}(d\pphi).
\end{aligned}
\end{equation}
To ensure that the fitted nominal distribution has
a finite $p$th moment, we replace $\hat\gamma_n$
throughout by $\widetilde\gamma_n:=\max\{p+\varepsilon_n,\hat\gamma_n\}$,
where $\varepsilon_n>0$ and $\varepsilon_n\to0$.
Whenever $\hat u_n=0$ or the Hill estimate is
undefined or infinite, we revert to the empirical
distribution and use $p+1$ solely for computing the
Wasserstein radii and associated normalization factors.
Since $\gamma>p$ and $\hat\gamma_n\xrightarrow{P}\gamma$,
the probability of either adjustment vanishes.

\subsection{Consistency of Data-Driven Portfolio Decisions}
\label{subsec:consistency_of_risk_estimates}

We consider target tail probabilities for which the
expected number of observations in the tail
remains bounded or tends to zero.

\begin{assumption}[\textbf{Asymptotic Regime}]
\label{assume:asymp_regime}
The target tail probability satisfies
$\beta_n=c_0n^{-r}$ for some $c_0>0$ and $r\geq1$.
\end{assumption}

We establish consistency uniformly over choices of the
target tail probability, intermediate threshold and
Wasserstein radius. Fix $M>1$ and $\delta_0\in(0,1/2)$,
and let
$\Theta_{\delta_0,M}:=[1,M)\times
[\delta_0,1-\delta_0]\times(0,\delta_0]$.
For $(r,s,\alpha)\in\Theta_{\delta_0,M}$, set
\begin{equation}\label{eq:consistency_parameters}
\begin{gathered}
\beta_n(r):=c_0n^{-r},\qquad
\beta_{0,n}(s):=n^{-s},\qquad
\delta_n(r,s,\alpha):=\beta_n(r)^{1/p-\alpha/\hat\gamma_n(s)},\\
k_n(s):=\lfloor n^{1-s}\rfloor,\qquad
\hat u_n(s):=R_{(k_n(s)+1)},
\end{gathered}
\end{equation}
where $\hat\gamma_n(s)$ and $\hat Q_n(s)$ denote the
Hill estimator and empirical nominal law in
\eqref{eqn:hat_gamma}-\eqref{eqn:Q_hat}, respectively,
constructed using the $k_n(s)$ largest radial observations
and the threshold $\hat u_n(s)$. Define the corresponding
EVT-DRO solution set by
\[
\hat{\mathcal X}_n(r,s,\alpha)
:=
\operatorname*{argmin}_{\xx\in\mathcal X}
\rho_{1-\beta_n(r)}
\bigl(\xx,\mathcal P_{\delta_n(r,s,\alpha)}
(\hat Q_n(s))\bigr).
\]

\begin{theorem}[\textbf{Uniform Almost-Sure Consistency
of EVT-DRO Portfolios}]
\label{prop:as_consistency}
Suppose Assumptions~\ref{assume:tail_risk_measures},
\ref{assume:HT} and~\ref{assume:asymp_regime} hold.
Then, almost surely,
\begin{align}
\sup_{(r,s,\alpha)\in\Theta_{\delta_0,M}}
\sup_{\xx\in\hat{\mathcal X}_n(r,s,\alpha)}
\operatorname{dist}
\bigl(\xx,\mathcal X_0^\star(\nu_Q^\star)\bigr)
&\longrightarrow0,
\label{eqn:uniform_consistency_of_solutions}\\
\sup_{(r,s,\alpha)\in\Theta_{\delta_0,M}}
\sup_{\xx\in\hat{\mathcal X}_n(r,s,\alpha)}
\left(
\frac{\rho_{1-\beta_n(r)}(\xx,Q)}
     {\rho_{1-\beta_n(r)}(Q)}-1
\right)
&\longrightarrow0.
\label{eq:uniform_consistency_of_regret}
\end{align}
\end{theorem}

Theorem~\ref{prop:as_consistency} establishes a vanishing 
relative optimality gap even when $n\beta_n\to0$. Since both
conclusions hold uniformly over $\Theta_{\delta_0,M}$,
they remain valid for any data-dependent choice of
$(r,s,\alpha)$ in this set. In particular, the
intermediate threshold and Wasserstein radius can be
chosen using the same observations employed for
portfolio selection. 

\subsection{A Central Limit Theorem for EVT-DRO}\label{subsec:clt}
We now characterize the joint sampling fluctuations
of estimated tail risk across feasible portfolios.
Write $k=\lfloor n\beta_0(n)\rfloor$ and
$L_n=\log(k/(n\beta_n))$ for the logarithm of the
extrapolation factor. Throughout this subsection,
assume $k\to\infty$, $k/n\to0$, $L_n\to\infty$ and
$L_n/\sqrt{k}\to0$. We further impose the condition
\begin{equation}\label{eq:undersmoothing}
\sqrt{k}\left|a_2\!\left(\beta_0(n)^{-1/\gamma}\right)\right|
\longrightarrow0,
\end{equation}
which makes the Pareto approximation bias negligible
at the sampling scale of the Hill estimator.%
\footnote{For $\beta_n=c_0n^{-r}$ with $r\geq1$,
choosing $\beta_0(n)=(\log n)^3/n$ satisfies all
these conditions, since $L_n=O(\log n)$ and
$|a_2(\beta_0(n)^{-1/\gamma})|
=n^{\rho/\gamma+o(1)}$ with $\rho<0$.
This choice avoids estimating second-order parameters
at the expense of sampling precision
\citep{danielsson2001using,sasaki2024uniform}. A data driven alternative is furnished in Appendix~\ref{sec:second_order_dd_choice}.}
Let $Q_{\beta_n}$ denote the nominal law
in~\eqref{eqn:nominal_mv_corrected} constructed at
intermediate level $\beta_0(n)$. 

\begin{proposition}[\textbf{Functional CLT for Nominal Risk}]
\label{lem:nominal_risk_process_clt}
Suppose Assumptions~\ref{assume:tail_risk_measures}
and~\ref{assume:HT2} hold, together with
\eqref{eq:undersmoothing}. Set $r_n:=\gamma\sqrt{k}/L_n$
and define
$\psi_n(\xx):=\beta_n^{1/\gamma}
\rho_{1-\beta_n}(\xx,\hat Q_{\beta_n}^{(n)})$,
$f_n(\xx):=\beta_n^{1/\gamma}
\rho_{1-\beta_n}(\xx,Q_{\beta_n})$ and
$f(\xx):=K_{\gamma,b}w^\star(\xx)$.
Then, in $C(\mathcal X)$ equipped with the supremum norm,
\begin{equation}\label{eq:nominal_process_fixed_center}
r_n(\psi_n-f_n)\xrightarrow{d}\zeta,
\qquad
\zeta(\xx)=Zf(\xx),\quad Z\sim\mathcal N(0,1).
\end{equation}
Moreover, $r_n\|f_n-f\|_\infty\to0$ and
$r_n\|\beta_n^{1/\gamma}\rho_{1-\beta_n}(\cdot,Q)
-f\|_\infty\to0$. Hence, the same limit holds with
$f_n$ replaced by either $f$ or the normalized
population risk.
\end{proposition}

Since $f$ is bounded away from zero,
Proposition~\ref{lem:nominal_risk_process_clt} implies
\[
r_n\left(
\frac{\rho_{1-\beta_n}(\cdot,\hat Q_{\beta_n}^{(n)})}
     {\rho_{1-\beta_n}(\cdot,Q)}-1
\right)
\xrightarrow{d}Z\mathbf 1
\qquad\text{in }C(\mathcal X).
\]
A crucial feature of this limit is that, to leading order, sampling uncertainty affects the scale of the tail risk objective while preserving its shape. Indeed, extrapolation amplifies the sampling error in estimating the common tail index $1/\gamma$ by a factor of $L_n$, rendering errors in estimating the intermediate threshold and extremal dependence negligible at this scale. Consequently, a single Gaussian fluctuation drives the relative estimation errors across all feasible portfolios. We next examine the implications of this observation for the EVT-DRO optimal value.

\begin{theorem}[\textbf{Asymptotic Distribution of the
EVT-DRO Optimal Value}]
\label{thm:clt}
Suppose the conditions of
Proposition~\ref{lem:nominal_risk_process_clt} hold.
Write $f_\star:=\min_{\xx\in\mathcal X}f(\xx)$ and
$\mathcal X^\star:=\arg\min_{\xx\in\mathcal X}f(\xx)$.
If the possibly data-dependent radius satisfies
$r_n\delta_{\beta_n}\beta_n^{1/\gamma-1/p}
\xrightarrow{P}\varrho$
for some $\varrho\in[0,\infty)$, then
\begin{equation}\label{eqn:CLT_for_DRO}
r_n\left[
\frac{\rho_{1-\beta_n}\!\left(
\mathcal P_{\delta_{\beta_n}}(\hat Q_{\beta_n}^{(n)})
\right)}
{\rho_{1-\beta_n}(Q)}-1
\right]
\xrightarrow{d}
\mathcal N\left(
\frac{\varrho\|b\|_q}{f_\star}
\min_{\xx\in\mathcal X^\star}\|\xx\|,\,1
\right).
\end{equation}
\end{theorem}

Although minimizing a Gaussian process over a nonunique solution set can yield a non-Gaussian limit, here $\zeta(\xx)=Zf_\star$ throughout $\mathcal X^\star$. Thus, minimization affects only the Wasserstein premium, preserving Gaussianity. By Theorem~\ref{thm:clt}, the limiting upper coverage probability for the population minimum is $\Phi\bigl(\varrho\|b\|_q\min_{\xx\in\mathcal X^\star}\|\xx\|/f_\star\bigr)$, where $\Phi$ is the standard normal distribution function. The common fluctuation also permits simultaneous coverage over $\mathcal X$ using a single Gaussian quantile, without estimating a covariance function or simulating a Gaussian process. 

\subsection{Calibration of the Wasserstein Radius}
\label{subsec:radius_calibration}
We first calibrate the Wasserstein radius so that the EVT-DRO
optimal value provides an asymptotically exact upper confidence
bound on the minimum tail risk. Such a guarantee, however,
does not extend automatically to all feasible portfolios.
Motivated by the simultaneous guarantees developed by
\citet{lam2019recovering} for expected-value constraints,
we derive a second calibration that provides simultaneous
upper coverage over $\mathcal X$, allowing portfolio selection
and risk assessment using the same observations.
Throughout this subsection, assume $k>n\beta_n$, so that
$L_n>0$. Write $\widehat r_n:=\hat\gamma_n\sqrt{k}/L_n$
and let $z_{1-\alpha}$ denote the $(1-\alpha)$-quantile
of the standard normal distribution. 

\begin{proposition}[\textbf{Gaussian Calibration of the
Wasserstein Radius}]
\label{prop:explicit_radius_calibration}
Suppose the conditions of
Proposition~\ref{lem:nominal_risk_process_clt} hold.
Fix $\alpha\in(0,1/2)$ and let $\widehat{\xx}_n^0$
denote the minimum-norm approximately optimal portfolio
\begin{equation}\label{eq:approximate_nominal_optimizer}
\widehat{\xx}_n^0
:=
\operatorname*{argmin}_{\xx\in\mathcal X}
\left\{
\|\xx\|:
\rho_{1-\beta_n}(\xx,\hat Q_{\beta_n}^{(n)})
\leq
\rho_{1-\beta_n}(\hat Q_{\beta_n}^{(n)})
+\frac{[\rho_{1-\beta_n}(\hat Q_{\beta_n}^{(n)})]_+}
{\widehat r_n}
\right\}.
\end{equation}
Define the Wasserstein radii
\begin{align}
\widehat\delta_{\beta_n}^{\,\mathrm{val}}
&:=
\frac{z_{1-\alpha}\beta_n^{1/p}}
{\widehat r_n\|b\|_q}
\frac{[\rho_{1-\beta_n}(\hat Q_{\beta_n}^{(n)})]_+}
{\|\widehat{\xx}_n^0\|},
\label{eq:optimal_value_radius}\\
\widehat\delta_{\beta_n}^{\,\mathrm{sim}}
&:=
\frac{z_{1-\alpha}\beta_n^{1/p}}
{\widehat r_n\|b\|_q}
\left[
\sup_{\xx\in\mathcal X}
\frac{\rho_{1-\beta_n}(\xx,\hat Q_{\beta_n}^{(n)})}{\|\xx\|}
\right]_+.
\label{eq:simultaneous_gaussian_radius}
\end{align}
Then, as $n\to\infty$,
\begin{enumerate}
\item[(i)] \textbf{Optimal-value coverage.} $\mathbb P\left\{
\rho_{1-\beta_n}(Q)\leq
\rho_{1-\beta_n}\!\left(
\mathcal P_{\widehat\delta_{\beta_n}^{\,\mathrm{val}}}
(\hat Q_{\beta_n}^{(n)})
\right) \right\}\longrightarrow1-\alpha.$

\item[(ii)] \textbf{Simultaneous coverage.}
\begin{equation}\label{eq:simultaneous_gaussian_coverage}
\mathbb P\left\{
\rho_{1-\beta_n}(\xx,Q)\leq
\rho_{1-\beta_n}\!\left(\xx,
\mathcal P_{\widehat\delta_{\beta_n}^{\,\mathrm{sim}}}
(\hat Q_{\beta_n}^{(n)})
\right)
\text{ for all }\xx\in\mathcal X
\right\}
\longrightarrow1-\alpha.
\end{equation}
\end{enumerate}
\end{proposition} 
By Lemma~\ref{lem:wc_risk_under_wass} and Proposition~\ref{lem:nominal_risk_process_clt}, the Wasserstein premium scales with portfolio norm, whereas the leading sampling error scales with tail risk. The optimal-value calibration divides the estimated minimum risk by the minimum norm among approximately optimal portfolios, requiring one additional convex program. If $\mathcal X^\star$ is a singleton, any measurable nominal optimizer may replace $\widehat{\xx}_n^0$ in~\eqref{eq:optimal_value_radius}, avoiding this additional computation without affecting limiting coverage. The simultaneous calibration requires a generally nonconvex maximization of estimated risk per unit norm over $\mathcal X$ and ensures asymptotic upper coverage of at least $1-\alpha$ 
for any measurable data-dependent portfolio, including the EVT-DRO optimizer.
We next quantify the additional radius required for simultaneous coverage and the coverage attained by each calibration under the alternative criterion. Write $A:=\sup_{\xx\in\mathcal X^\star}f(\xx)/\|\xx\|$ and $B:=\sup_{\xx\in\mathcal X}f(\xx)/\|\xx\|$.

\begin{corollary}[\textbf{The Cost of Simultaneous Coverage}]
\label{cor:cost_simultaneous_coverage}
Under the conditions of Proposition~\ref{prop:explicit_radius_calibration}(i),
\[
\frac{\widehat\delta_{\beta_n}^{\,\mathrm{sim}}}
     {\widehat\delta_{\beta_n}^{\,\mathrm{val}}}
\xrightarrow{P}\frac BA\geq1.
\]
Moreover, the optimal-value radius yields limiting simultaneous coverage $\Phi(z_{1-\alpha}A/B)$, while the simultaneous radius yields limiting optimal-value coverage $\Phi(z_{1-\alpha}B/A)$.
\end{corollary}

The relative cost of simultaneous coverage, $B/A$, depends only
on the feasible set and the limiting tail measure, independently
of the confidence level, Wasserstein order and spectral weight.
Since
\[
    \frac{B}{A}
    \geq
    \frac{\min_{\boldsymbol{x}\in\mathcal{X}^\star}
    \|\boldsymbol{x}\|}
    {\|\boldsymbol{x}_{\min}\|},
\]
the two calibrations necessarily differ asymptotically whenever
$\boldsymbol{x}_{\min}\notin\mathcal{X}^\star$.
Thus, on the long-only simplex, whenever equal weighting is
asymptotically suboptimal, optimal-value calibration entails a
persistent shortfall in simultaneous coverage. 

\noindent\textbf{A Finite-Sample Correction.}
The margin $m_n:=z_{1-\alpha}/\widehat r_n$
used in both radius calibrations of
Proposition~\ref{prop:explicit_radius_calibration}
accounts only for the estimation error in the tail
exponent amplified by extrapolation. For moderate
values of $L_n$, however, variability in the fitted
threshold and the spectral factor $K_{\hat\gamma_n,b}$
may also be appreciable. We propose a finite-sample
adjustment to account for these contributions.

To motivate the adjustment, suppose that the Pareto
approximation underlying our nominal model is exact
above some fixed radial threshold $r_0$. Write $h := 1/\gamma$, $\hat h_n := 1/\hat\gamma_n$, $u_n := (cn/k)^h$
and $\kappa_b(h) := K_{1/h,b}$. Holding the angular factor
fixed, the fitted risk of a given portfolio is
proportional to
$R_{(k+1)}\exp(L_n\hat h_n)\kappa_b(\hat h_n)$.
Since the relative estimation error in tail risk
vanishes in probability by Proposition~\ref{lem:nominal_risk_process_clt},
we may equivalently study its first-order behavior
on the logarithmic scale: 
\[
\begin{aligned}
&\log\frac{R_{(k+1)}\exp(L_n\hat h_n)\kappa_b(\hat h_n)}
{u_n\exp(L_nh)\kappa_b(h)} =\log\frac{R_{(k+1)}}{u_n}
+\left(L_n+\frac{\kappa_b'(h)}{\kappa_b(h)}\right)
(\hat h_n-h)+O_P(k^{-1}).
\end{aligned}
\]
Since $\log(R/r_0)$ conditional on $R>r_0$ is
exponentially distributed with mean $h$, R\'enyi's
representation \citep[Section~2.1 and Lemma~3.2.3]{deHaan}
implies that, conditional on $R_{(k+1)}>r_0$,
$\log R_{(k+1)}$ and $\hat h_n$ are independent,
each with variance asymptotic to $h^2/k$.
Consequently, the variance of the linearized
logarithmic error is asymptotic to
$(h^2/k)[1+(L_n+\kappa_b'(h)/\kappa_b(h))^2]$.
Replacing $h$ by $\hat h_n$ therefore suggests
replacing the original estimated standard error
$\hat h_n L_n/\sqrt{k}$ by
\[
\frac{\hat h_n}{\sqrt{k}}
\sqrt{\left(L_n+
\frac{\kappa_b'(\hat h_n)}{\kappa_b(\hat h_n)}
\right)^2+1}.
\] 

We make a further adjustment to account for uncertainty
in the estimated standard error. Since overestimating
$\gamma$ can lead to simultaneous underestimation of
risk and its standard error, we replace the multiplicative
factor $\hat h_n$ by its approximate upper confidence
limit $\hat h_n/(1-z_{1-\alpha}/\sqrt{k})$, obtained
by inverting the limit theorem for the Hill estimator.
Returning to the original risk scale yields the
adjusted relative margin
\begin{equation}\label{eq:adjusted_premium}
m_n^{\mathrm{adj}}
:=
\exp\left\{
\frac{z_{1-\alpha}}
{\hat\gamma_n(\sqrt{k}-z_{1-\alpha})}
\sqrt{\left(L_n+
\frac{\kappa_b'(\hat h_n)}{\kappa_b(\hat h_n)}
\right)^2+1}
\right\}-1.
\end{equation}
In our experiments, we replace $m_n$ in
\eqref{eq:optimal_value_radius} and
\eqref{eq:simultaneous_gaussian_radius} by
$m_n^{\mathrm{adj}}$, retaining the original margin
when $\sqrt{k}\leq z_{1-\alpha}$.
Although this adjustment neglects angular estimation
error and departures from the Pareto approximation,
$L_n\to\infty$, $L_n/\sqrt{k}\to0$ and
$\hat\gamma_n\xrightarrow{P}\gamma$ imply
$m_n^{\mathrm{adj}}/m_n\xrightarrow{P}1$.
The coverage guarantees of
Proposition~\ref{prop:explicit_radius_calibration}
therefore continue to hold by Slutsky's theorem.

\subsection{Analytic Computation for Worst-Case CVaR} For CVaR ($b\equiv1$), the variational representation of
\citet{rockafellar2002conditional} reduces risk evaluation to a scalar
minimization. 
Define the function
\[
\psi_\eta(a,u)=
\begin{cases}
\dfrac{\eta a}{\eta-1}-u,
    & a\ge0,\ u\le a,\\[2mm]
\dfrac{a^\eta u^{1-\eta}}{\eta-1},
    & a\ge0,\ u>a,\\[2mm]
\dfrac{\eta a}{\eta-1}-u+
\dfrac{(-a)^\eta(-u)^{1-\eta}}{\eta-1},
    & a<0,\ u<a,\\[2mm]
0,
    & a<0,\ u\ge a.
\end{cases}
\]
\begin{lemma}[\textbf{Semi-Analytic Evaluation of CVaR}]
\label{lem:cvar_closed_form}    
Let $\hat Q_\beta^{(n)}$ be as defined in \eqref{eqn:Q_hat}. Suppose that $\hat u_n>0$ and $\hat\gamma_n\in(p,\infty)$, and write $\eta=\hat\gamma_n$. For
$\beta\in(0,1)$, 
\[
\mathrm{CVaR}_{1-\beta}(\xx,\hat Q_\beta^{(n)})
=
\min_{u\in\mathbb R}
\left\{
u+\frac{1}{\beta}
\Expc_{\hat Q_\beta^{(n)}}[(\xx^\intercal\xxi-u)_+]
\right\}.
\]
For $a_j:=\hat u_n\xx^\intercal\Pphi_{(j)}$,
$j=1,\ldots,k$, and any $u\in\mathbb R$, the expected
excess loss is 
\begin{equation}\label{eqn:cvar_expansion}
\Expc_{\hat Q_\beta^{(n)}}[(\xx^\intercal\xxi-u)_+]
=
\frac1n\sum_{j=k+1}^n(\xx^\intercal\xxi_{(j)}-u)_+
+
\frac1n\sum_{j=1}^k\psi_\eta(a_j,u).
\end{equation}
\end{lemma}
Under the empirical EVT splice, the expected excess loss
at each candidate threshold has a closed form. 
Whenever the fallback convention following
\eqref{eqn:Q_hat} applies, the expected excess loss
reduces to the empirical average $\frac{1}{n}\sum_{j=1}^{n}(\xx^\intercal\xxi_j-u)_+$. Algorithm~\ref{alg:robust_cvar_optimisation} summarizes the procedure.

\begin{algorithm}[h!]
\caption{Data-Driven EVT-DRO Tail-Risk Optimization}
\label{alg:robust_cvar_optimisation}
\KwIn{Intermediate level $\beta_0$, target level $\beta$, data
$\xxi_1,\ldots,\xxi_n$, radius $\delta_\beta$}

\noindent\textbf{1. Fit the nominal law.}
Set $k=\lfloor n\beta_0\rfloor$ and compute the radial threshold
$R_{(k+1)}$, the Hill estimate $\hat\gamma_n$, and the empirical angular
law $\hat Q_{\Pphi,\beta_0}^{(n)}$. Form $\hat Q_\beta^{(n)}$ using
\eqref{eqn:Q_hat}.

\medskip

\noindent\textbf{2. Evaluate nominal risk.}
For CVaR, minimize the scalar objective in
Lemma~\ref{lem:cvar_closed_form} using
\eqref{eqn:cvar_expansion} when the Pareto splice
is applicable and the empirical expected excess loss
otherwise. For other spectral risk measures, integrate
\eqref{eqn:drm_tails} numerically.

\medskip

\noindent\textbf{3. Optimize the portfolio.}
Solve
\[
\min_{\xx\in\mathcal X}
\left\{
\DRM(\xx,\hat Q_\beta^{(n)}) +\|b\|_q\frac{\delta_\beta}{\beta^{1/p}}\|\xx\|
\right\}.
\]
\end{algorithm}

The choice of radius $\delta_\beta$ depends on the desired
coverage guarantee. For instance, $\delta_\beta$ may be
chosen according to \eqref{eq:simultaneous_gaussian_radius}
for simultaneous coverage over all feasible portfolios or
\eqref{eq:optimal_value_radius} for coverage of the minimum
tail risk. For CVaR, $\|b\|_q=1$, and Steps~2 and~3 can be
combined into a single minimization over $(\xx,u)$. The
resulting objective can be evaluated directly from the
fitted law without simulating losses. 

\section{\textbf{Simulation Experiments}}\label{sec:numerics}
We study how learning the joint tail affects portfolio choice and how calibrating the Wasserstein radius affects the reliability of CVaR bounds. Throughout, $\beta=\beta_n=5/n$, giving five expected target exceedances per fixed portfolio.

\subsection{Experiment 1: The Value of Learning Joint Tail Risk}
\label{sec:numerical_extremal_dependence}

\smallskip
\noindent\textbf{Experimental setup.} We minimize CVaR over the simplex $\mathcal X=\{\xx\in\mathbb R_+^{10}:\mathbf1^\intercal\xx=1\}$. Writing $t_\nu(0,S)$ for the centered multivariate
Student-$t$ distribution with $\nu$ degrees of freedom
and scale matrix $S$, define
\begin{equation}\label{eq:mixture_loss_model}
\begin{aligned}
Q_\eta&=(1-\eta)Q_A+\eta Q_B,\qquad \eta\in[0,1],\\
Q_j&=(1-\pi)t_6(0,G_j)+\pi t_3(0,S_j),
\qquad G_j=\frac{\Sigma-3\pi S_j}{(3/2)(1-\pi)},
\quad j\in\{A,B\}.
\end{aligned}
\end{equation}
Let $C_m(r):=(1-r)I_m+r\mathbf1\mathbf1^\intercal$
and $D:=\operatorname{diag}(\sigma_1,\ldots,\sigma_{10})$,
where $\sigma_i^2=0.6+0.8(i-1)/9$. We set $\pi=0.05$,
$S_A=\Sigma=DC_{10}(0.2)D$ and
$S_B=D\operatorname{diag}(1.75C_8(0.8),0.1I_2)D$.

All $Q_\eta$ have mean zero, covariance matrix $\Sigma$
and tail exponent $\gamma=3$. Since only the $t_3$
components contribute to the first-order tail asymptotics,
\[
w^\star(\xx;\nu_{Q_\eta}^\star)
\propto
\left[(1-\eta)(\xx^\intercal\Sigma\xx)^{3/2}
+\eta(\xx^\intercal S_B\xx)^{3/2}\right]^{1/3}.
\]
At $\eta=0$, the minimum-variance portfolio also minimizes CVaR. We choose the scale matrices so that increasing
$\eta$ makes extreme losses more likely for the eight
lowest-variance assets and less likely for the remaining
two, while strengthening extremal dependence among
the former. 
The minimum-variance portfolio remains unchanged, yet at
$\beta=0.0025$, the CVaR-optimal allocation to the two
highest-variance assets rises from $6.8\%$ to $45.4\%$
as $\eta$ increases from zero to one. 

For each $\eta\in\{0,0.1,\ldots,1\}$ and
$n\in\{500,1000,2000\}$, we fit \eqref{eqn:Q_hat}
using the $k=50$ largest radii, so that
$\beta_0/\beta_n=10$. For the sample sizes considered, we set
$\varepsilon_n=0.05$, yielding the guarded tail
exponent $\widetilde\gamma_n=\max\{2.05,\hat\gamma_n\}$,
which we use both in fitting the nominal law and
in specifying the Wasserstein radius. Motivated by the critical
scale in Proposition~\ref{prop:unif_convergence_of_wc_risk_measure}(ii), we set $p=2$ and
$\delta_{\beta_n}=0.5\beta_n^{1/2-1/\widetilde\gamma_n}$.
We observe that the guard was inactive in all 16,500 fits.
We compare EVT-DRO, the EVT plug-in ($\delta_{\beta_n}=0$), sample minimum variance (Sample Markowitz) and equal weighting in $500$ independent replications per setting, using the same training sample across methods in each replication. For each selected portfolio $\widehat{\xx}$, we evaluate the relative optimality gap
\begin{equation}\label{eq:numerical_regret}
\frac{\rho_{1-\beta_n}(\widehat{\xx},Q_\eta)}{\rho_{1-\beta_n}(Q_\eta)}-1.
\end{equation}
We compute population CVaR from the induced univariate Student-$t$ mixture and minimize it numerically over $\mathcal X$.

\begin{figure}[htbp]
    \centering
    \includegraphics[width=\textwidth]{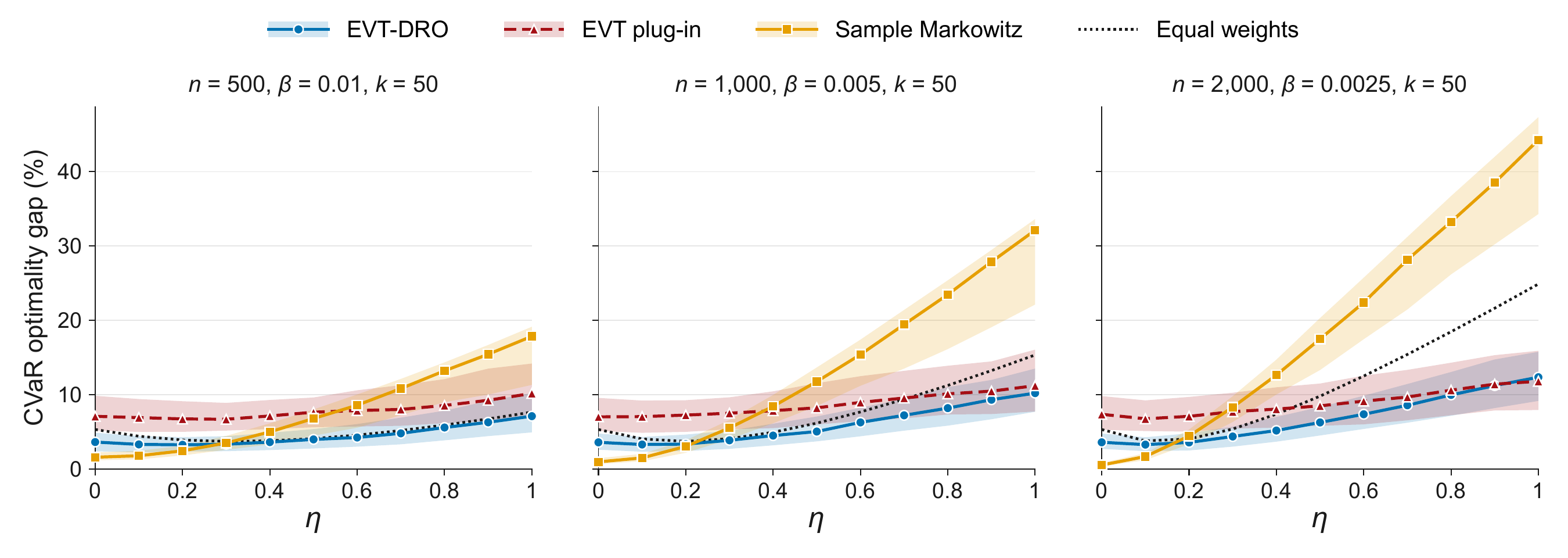}
    \caption{Relative optimality gap (\%) as a function of
    $\eta$. Lines and shaded bands for the data-driven
    methods show medians and interquartile ranges over
    $500$ replications. The dotted line gives the optimality gap
    of equal weighting. In all panels, $n\beta=5$
    and $k=50$.}
    \label{fig:extremal_dependence_regret}
\end{figure}

\smallskip
\noindent\textbf{Results.}
At $\eta=0$, Sample Markowitz achieves the smallest
median optimality gap in all three panels of
Figure~\ref{fig:extremal_dependence_regret}.
As $\eta$ increases, however, its performance
deteriorates, with the median gap reaching $44.3\%$
at $\eta=1$ and $\beta=0.0025$.  For $n=500$, robustification reduces the median gap
relative to the EVT plug-in by $3$--$3.7$ percentage
points. At $n=2{,}000$ and $\eta=0.5$, the gap falls
from $8.5\%$ to $6.3\%$, although the plug-in performs
slightly better at $\eta=1$ ($11.8\%$ versus $12.4\%$). 

\subsection{Experiment 2: Portfolio Selection with Limited Tail Observations}
\label{sec:limited_tail_observations}

We illustrate Theorem~\ref{prop:as_consistency} by tracking
portfolio weights and the optimality gap as $n$ increases and examine sensitivity to the
choice of threshold and the Wasserstein radius.

\smallskip
\noindent\textbf{Data-generating model.}
Consider ten assets divided equally between sectors $A$
and $B$. A common factor drives ordinary fluctuations
in sector~$A$, while extreme losses are concentrated
in sector~$B$. Writing
$\mathbf e_A=(\mathbf 1_5,\mathbf 0_5)$ and
$\mathbf e_B=(\mathbf 0_5,\mathbf 1_5)$, asset losses
(in percentage points) follow
\begin{equation}\label{eq:experiment2_loss_model}
\xxi\overset{d}{=}
\begin{cases}
-\boldsymbol\mu/(1-\pi)+0.35Z+1.2F\mathbf e_A,
&\text{with probability }1-\pi,\\
Y\Pphi,
&\text{with probability }\pi,
\end{cases}
\end{equation}
where $\pi=0.3$, $Z\sim\mathcal N(0,I_{10})$ and $F$
takes values $\pm1$ with equal probability. The radial
survival function and angular density relative to the
uniform probability measure on the unit sphere are
\[
\begin{aligned}
\mathbb P(Y>y)
&=0.9(4/y)^3+0.1(4/y)^5,\qquad y\geq4,\\
h_{\Pphi}(\pphi)
&=0.15+8.5(\mathbf v^\intercal\pphi)^2,
\qquad \mathbf v=\mathbf e_B/\sqrt5.
\end{aligned}
\]
All driving variables and the mixture indicator are
independent. The resulting law $Q$ satisfies
Assumption~\ref{assume:HT2} with $\gamma=3$ and $\rho=-2$. We assume that the expected returns $\boldsymbol\mu=-\mathbb E_Q[\xxi]$
are known, with $\mu_i=0.04$ for $i\in\{1,2,6,7\}$
and $0.02$ otherwise. All experiments below use
\begin{equation}\label{eqn:sim_constraints}
\mathcal X=\{\xx\geq0:
\mathbf1^\intercal\xx=1,\;
\boldsymbol\mu^\intercal\xx\geq0.031\}.
\end{equation}

\smallskip
\noindent\textbf{Experimental design.}
For $n\in\{500,1{,}000,2{,}000,2{,}500\}$, we set $p=2$, $\beta_0=k_n(c)/n$ and
\[
k_n(c)=\lfloor c\sqrt{n/500}\rfloor,\quad c\in\{50,75,100\},
\qquad
\delta_n=\beta_n^{1/2-\alpha/\widetilde\gamma_n},\quad
\alpha\in\{0.1,0.2,0.3\}.
\]
We compare EVT-DRO and the EVT plug-in with empirical DRO, Sample Markowitz, the minimum-norm feasible portfolio and sample average approximation (SAA) at the target and intermediate levels, $1-\beta_n$ and $1-\beta_0$. Both DRO methods use the same radius. Across $1{,}000$ independent replications per sample size, we use common training samples and evaluate all portfolios under $Q$ at level $1-\beta_n$. We report results at $(c,\alpha)=(75,0.2)$ and, within each replication, the maximum EVT-DRO optimality gap over the nine tuning choices.

\begin{figure}[htbp]
    \centering
    \includegraphics[width=\textwidth]
    {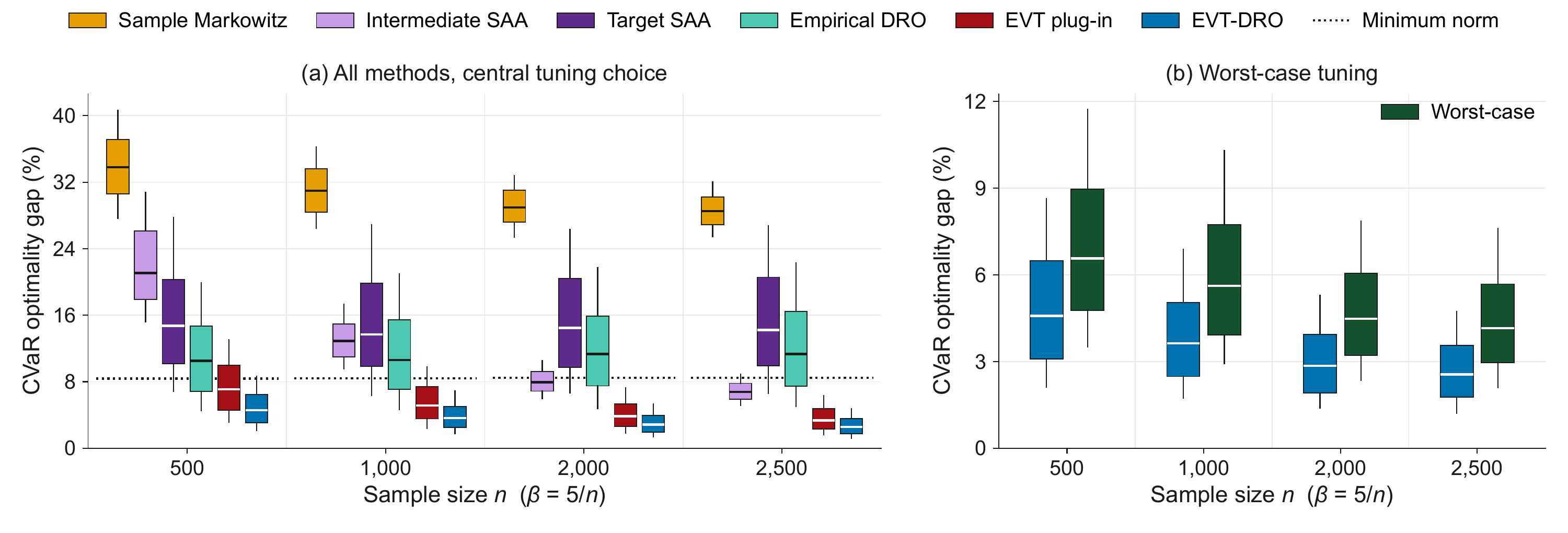}
    \caption{Relative CVaR optimality gap (\%) across $1{,}000$
    replications with $n\beta_n=5$.
    \textbf{(a)} All methods at $(c,\alpha)=(75,0.2)$.
    \textbf{(b)} EVT-DRO at the central tuning choice
    (blue) and its maximum optimality gap over the nine tuning
    choices within each replication (green). 
    The vertical scales differ across panels.}
    \label{fig:limited-tail-main}
\end{figure}

\smallskip
\noindent\textbf{Results.}
Figure~\ref{fig:limited-tail-main}(a) shows a substantial
optimality gap for Sample Markowitz and little improvement
with sample size for target SAA and empirical DRO, both of
which estimate CVaR using only the five largest losses.
Intermediate SAA improves as $k$ grows, although both EVT
methods achieve smaller median gaps at every sample size.
At $n=2{,}500$, replacing the empirical distribution with
the EVT nominal law while holding the radius fixed reduces the median gap from approximately $11\%$ to $2.6\%$. EVT-DRO also outperforms the EVT plug-in in at least $95\%$ of replications at each sample size. Even under the least favorable of the nine tuning choices within
each replication, the median gap ranges from $4.2\%$
to $6.6\%$ across sample sizes
(Figure~\ref{fig:limited-tail-main}(b)). At $n=2{,}500$, even the $95$th percentile of this
maximum falls below the minimum-norm portfolio's
optimality gap of $8.5\%$.

To assess how closely the selected portfolio weights
approximate their population counterparts at
the same risk level, we compute the root mean squared
Euclidean distance between the two.
Table~\ref{tab:allocation_error} shows that EVT-DRO
achieves the smallest distance at every sample size.
Despite using identical Wasserstein radii, the two DRO
formulations exhibit contrasting trends as the sample
size increases: from $n=500$ to $n=2{,}500$, this
distance falls from $12.2$ to $9.0$ percentage points
for EVT-DRO and rises from $18.6$ to $19.7$ percentage
points for empirical DRO.  

\begin{table}[htbp]
    \centering
    \small
    \caption{Root mean squared Euclidean distance to the
    population-optimal portfolio (percentage points) over
    $1{,}000$ replications at $(c,\alpha)=(75,0.2)$ and
    $n\beta_n=5$. Bold entries indicate the method that gives the smallest errors.}
    \label{tab:allocation_error}
    \begin{tabular}{rrrrrrr}
        \toprule
        & Sample & Target & Intermediate & Empirical & EVT & \\
        $n$ & Markowitz & SAA & SAA & DRO & plug-in & EVT-DRO \\
        \midrule
        $500$     & 29.5 & 22.5 & 23.8 & 18.6 & 15.3 & \textbf{12.2} \\
        $1{,}000$ & 27.9 & 22.1 & 17.9 & 19.0 & 13.2 & \textbf{10.9} \\
        $2{,}000$ & 26.6 & 22.2 & 13.8 & 19.5 & 11.3 & \textbf{9.5}  \\
        $2{,}500$ & 26.3 & 22.3 & 12.7 & 19.7 & 10.6 & \textbf{9.0}  \\
        \bottomrule
    \end{tabular}
\end{table} 

\subsection{Experiment 3: Calibration of the Wasserstein Radius}
\label{sec:experiment_calibration}
We compare the Gaussian radii in Proposition~\ref{prop:explicit_radius_calibration} with their finite-sample refinements in~\eqref{eq:adjusted_premium}. We then assess the cost of simultaneous coverage predicted by Corollary~\ref{cor:cost_simultaneous_coverage}.

\smallskip
\noindent\textbf{Experimental setup.}
We retain the model, sample sizes and guarded Hill estimator of Experiment~2, with $p=2$ and $k=\lfloor75\sqrt{n/500}\rfloor$. Since $\gamma=3$ and $\rho=-2$, this choice satisfies~\eqref{eq:undersmoothing}. The logarithmic extrapolation factor $L_n$ ranges from $2.7$ to $3.5$. Since $h_{\Pphi}>0$, the argument of Lemma~\ref{lem:unique_limiting_nominal} gives a unique limiting optimizer. We therefore use the exact fitted nominal optimizer in~\eqref{eq:optimal_value_radius}. We approximate the supremum in~\eqref{eq:simultaneous_gaussian_radius} by multistart projected gradient ascent using only the fitted law.

We assess coverage of the minimum population CVaR and joint coverage of $130$ prespecified portfolios, including the vertices of $\mathcal X$, randomly generated feasible portfolios and population benchmarks. The collection includes a maximizer of $f(\xx)/\|\xx\|$, so the theoretical limiting joint coverage is the same as over $\mathcal X$. We use $1{,}000$ independent replications per sample size, common training samples across calibrations and a nominal confidence level of $95\%$.

\smallskip
\noindent\textbf{Results.}
At $n=500$, the adjustment raises optimal-value coverage from $59.6\%$ to $89.5\%$ and joint coverage from $54.7\%$ to $95.8\%$ (Table~\ref{tab:gaussian_coverage}). Across sample sizes, adjusted joint coverage ranges from $92.4\%$ to $95.8\%$. Adjusted optimal-value coverage remains below the nominal level at $89.5\%$--$91.1\%$.

\begin{table}[htbp]
\centering
\small
\setlength{\tabcolsep}{6pt}
\renewcommand{\arraystretch}{0.95}
\caption{Empirical coverage (\%) at the $95\%$ nominal
level over $1{,}000$ independent replications. Each calibration is evaluated against its own coverage criterion.
Parentheses report mean relative excess (\%) of the
robust optimal value over the minimum population CVaR.
Joint coverage is assessed over $130$ prespecified
portfolios. Monte Carlo standard errors of the mean
relative excess are at most $0.9$ percentage points.}
\label{tab:gaussian_coverage}
\begin{tabular}{@{}rcccc@{}}
\toprule
& \multicolumn{2}{c}{Optimal-value coverage}
& \multicolumn{2}{c}{Joint coverage} \\
\cmidrule(lr){2-3}\cmidrule(lr){4-5}
$n$ & Gaussian & Adjusted & Gaussian & Adjusted \\
\midrule
500   & 59.6 (6.0) & 89.5 (25.8) & 54.7 (15.8) & 95.8 (48.2) \\
1,000 & 66.8 (7.4) & 90.7 (23.3) & 58.8 (15.9) & 94.2 (40.8) \\
2,000 & 70.3 (8.3) & 91.1 (21.1) & 65.8 (15.5) & 93.1 (34.8) \\
2,500 & 73.4 (8.6) & 90.7 (20.7) & 67.6 (15.5) & 92.4 (33.4) \\
\bottomrule
\end{tabular}
\end{table}

At $n=2{,}500$, the adjustment raises mean relative excess from $8.6\%$ to $20.7\%$ under optimal-value calibration and from $15.5\%$ to $33.4\%$ under simultaneous calibration. We use the adjusted radii hereafter.
\subsubsection{The Cost of Simultaneous Coverage}

We add $n\in\{5{,}000,10{,}000,20{,}000,50{,}000\}$ and evaluate both coverage criteria under each calibration. For the model in~\eqref{eq:experiment2_loss_model}, $B/A\approx1.355$. Corollary~\ref{cor:cost_simultaneous_coverage} thus predicts a $35.5\%$ larger radius for simultaneous coverage in the limit. At the $95\%$ nominal level, the limiting optimal-value coverage under simultaneous calibration is $98.71\%$, whereas the limiting joint coverage under optimal-value calibration is $88.76\%$.
\begin{figure}[htbp]
    \centering
    \includegraphics[width=\textwidth]
    {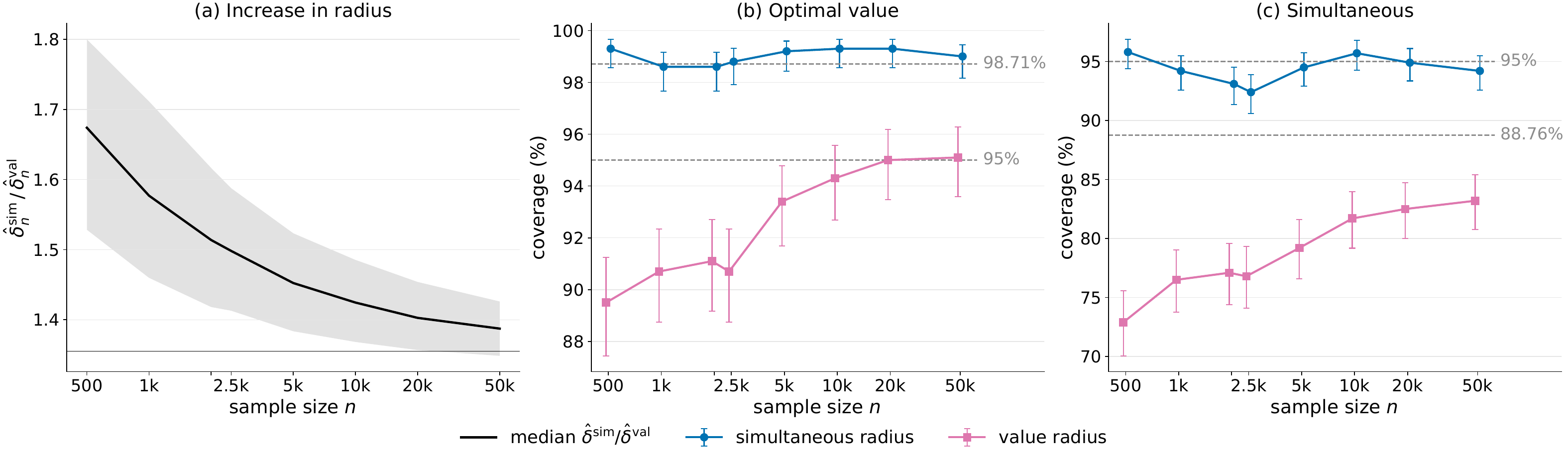}
    \caption{The cost of simultaneous coverage at the
    $95\%$ nominal level over $1{,}000$ replications.
    \textbf{(a)} Median ratio of the simultaneous to
    the optimal-value radius, with shading indicating
    the interquartile range.
    \textbf{(b)} Coverage of the minimum population CVaR.
    \textbf{(c)} Joint coverage over $130$ prespecified
    portfolios. In (b) and (c), circles denote simultaneous calibration and squares denote optimal-value calibration. Horizontal lines indicate the asymptotic coverage
probabilities derived in Corollary~\ref{cor:cost_simultaneous_coverage}.
Error bars represent pointwise $95\%$ Wilson confidence
intervals.}
    \label{fig:cost_simultaneous}
\end{figure}
The median ratio $\hat\delta_n^{\rm sim}/\hat\delta_n^{\rm val}$
falls from $1.67$ at $n=500$ to $1.50$ at $n=2{,}500$
and $1.39$ at $n=50{,}000$
(Figure~\ref{fig:cost_simultaneous}(a)). The corresponding
increase in the optimal value of the robust problem,
re-solved at each radius, is considerably smaller, with
median increases of $17.4\%$ at $n=500$ and $10.3\%$
at $n=2{,}500$. 

Figure~\ref{fig:cost_simultaneous}(b)-(c) shows that simultaneous calibration covers the population minimum in $98.6\%$--$99.3\%$ of replications and all $130$ portfolios in $92.4\%$--$95.8\%$. At $n=50{,}000$, optimal-value calibration achieves approximately $95\%$ coverage of the population minimum but only $83.2\%$ joint coverage. Even the limiting joint coverage of $88.76\%$ falls $6.24$ percentage points short of the nominal level.

\subsection{Experiment 4: Tail-Risk Bounds Along the Efficient Frontier}
\label{sec:frontier_experiment}

Experiment~3 assesses coverage over a fixed collection of portfolios. We now ask whether an investor can choose a return target after comparing portfolios fitted to the same data and still rely on the reported CVaR bound.

\smallskip
\noindent\textbf{Experimental setup.}
Under the model of Experiment~2, we fix $n=1{,}000$, $\beta=0.005$ and $k=106$. We vary the return requirement in~\eqref{eqn:sim_constraints} from $3$ to $4$ basis points in increments of $0.1$. Any portfolio satisfying a higher return target also
satisfies the minimum return requirement of $3$ basis points. We therefore calibrate the simultaneous radius once per dataset using the EVT nominal law at the lowest target and reuse it along the frontier. Empirical DRO uses the same radius for comparison. We calibrate the EVT-DRO optimal-value radius separately at each target, using the exact fitted nominal optimizer in~\eqref{eq:optimal_value_radius} as in Experiment~3.

Over $1{,}000$ independent replications, we assess whether the reported bound covers the population CVaR of the portfolio selected at each target. Joint coverage requires all eleven bounds to hold in the same replication. The nominal confidence level is $95\%$.

\begin{figure}[htbp]
    \centering
    \includegraphics[width=\textwidth]
    {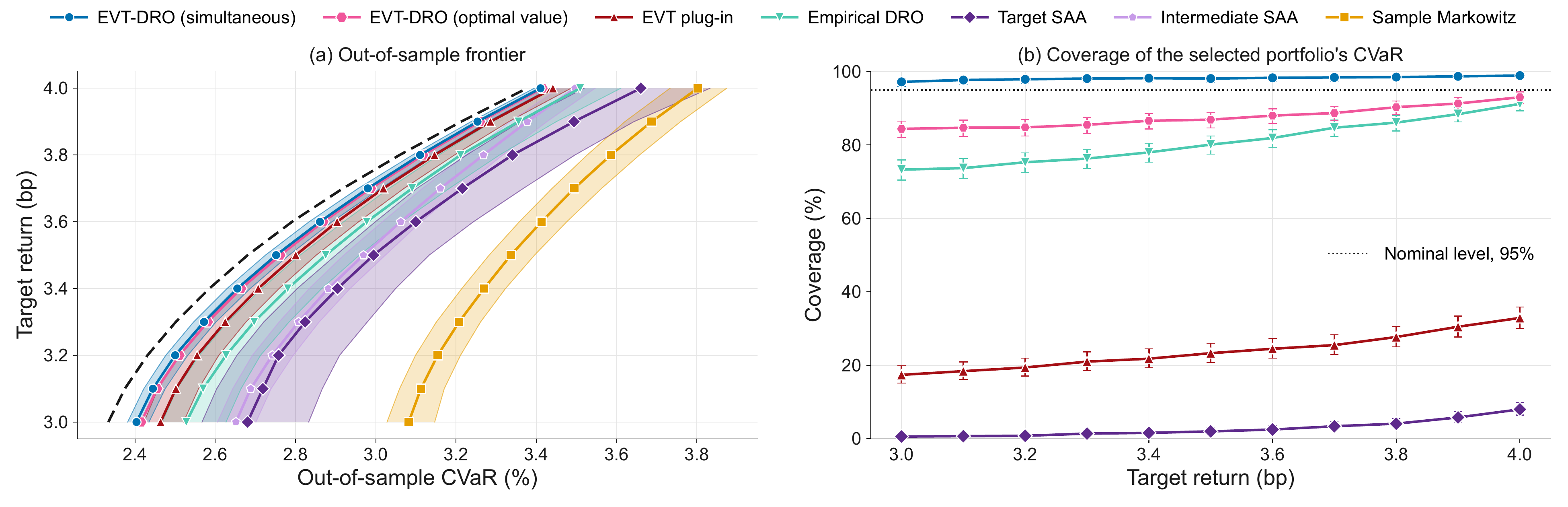}
    \caption{Portfolio selection and risk estimation
    along the efficient frontier over $1{,}000$
    replications.
    \textbf{(a)} Median population CVaR with
    interquartile bands. The dashed black line denotes
    the population efficient frontier. The nearly
    overlapping band for EVT-DRO with optimal-value
    calibration is omitted.
    \textbf{(b)} Coverage of the selected portfolio's
    population CVaR at each return target, with pointwise $95\%$
    confidence intervals. The dotted line denotes the
    nominal coverage level.}
    \label{fig:frontier}
\end{figure}

\noindent\textbf{Results.}
Both EVT-DRO calibrations closely track the population frontier and yield nearly identical median CVaR at each target (Figure~\ref{fig:frontier}(a)). Under simultaneous calibration, the  median relative optimality gap ranges from $1.0\%$ to $3.0\%$, compared with $1.9\%$--$5.6\%$ for the EVT plug-in and $3.9\%$--$8.3\%$ for empirical DRO. The gains over target SAA and Sample Markowitz are largest at lower return targets.

Coverage differs substantially across methods
(Figure~\ref{fig:frontier}(b)). For individual return
targets, optimal-value calibration covers the selected
portfolio's population CVaR in $84\%$--$93\%$ of
replications, compared with $97\%$--$99\%$ under
simultaneous calibration and less than $34\%$ for
both the EVT plug-in and target SAA. Moreover, in
$97\%$ of replications, simultaneous calibration
covers all eleven selected portfolios, irrespective
of which target the investor ultimately chooses.
This additional protection comes at the cost of
greater conservatism. On average, the resulting upper
bound exceeds the selected portfolio's population
CVaR by $38\%$--$45\%$, compared with $20\%$--$29\%$
under optimal-value calibration.

\section{\textbf{Conclusion}}\label{conclusion}
We develop a Wasserstein DRO scheme grounded in extreme
value theory for minimizing portfolio tail risk. We show
that even a vanishing ambiguity radius can render portfolio
choice asymptotically independent of the nominal distribution
if it decays too slowly relative to the target tail
probability. Moreover, misspecification of extremal dependence
can lead to persistent portfolio suboptimality even with correctly
specified marginal tails and exact recovery of the optimal
value. To address these limitations, we extrapolate the joint
tail of asset losses from an intermediate threshold, yielding
asymptotically optimal portfolios even when the expected
number of observations in the target tail vanishes. Our results also reveal two limitations of calibrating
the Wasserstein radius solely on the basis of the optimal
value. Correcting its leading extrapolation bias need not
eliminate the corresponding displacement in portfolio
weights, and achieving asymptotically exact coverage of
the minimum tail risk can leave a persistent shortfall
in simultaneous coverage across feasible portfolios.
We quantify both effects and derive data-driven radius
calibrations for the two coverage criteria. 

\paragraph{AI Disclosure.} AI tools were used to make the writing more concise, to check proofs, and to
assist with coding, including the code used to compute the numerical illustrations. The original ideas are the authors' own, and the authors take full responsibility for the contents of this paper.
\bibliography{ref}
\bibliographystyle{plainnat}

\newpage
\appendix
\section{\textbf{Proofs of Main Results}}\label{sec:proofs_of_main_resul}
\subsection{Proofs from Section~\ref{sec:model}}
We first establish two uniform convergence results
used throughout this section. Intermediate technical lemmas stated in this appendix are proved in Appendix~\ref{sec:technical_lemmas}.
\begin{lemma}[\textbf{Uniform Convergence of Portfolio Tails}]
\label{lem:uniform_measure_portfolio_sets}
Suppose Assumptions~\ref{assume:constraint_set}
and~\ref{assume:HT} hold. Then, as $r\to\infty$,
\[
\sup_{\xx\in\mathcal X}
\left|\mu_r(A_{\xx})-\nu^\star(A_{\xx})\right|
\to0.
\]
\end{lemma}

\begin{lemma}[\textbf{Uniform VaR Asymptotics}]
\label{lem:VaR_asymptotic}
Suppose Assumptions~\ref{assume:constraint_set}
and~\ref{assume:HT} hold. Then, as $s\downarrow0$,
\[
\sup_{\xx\in\mathcal X}
\left|
s^{1/\gamma}\operatorname{VaR}_{1-s}(\xx,Q)
-w^\star(\xx)
\right|\to0.
\]
\end{lemma}

\noindent\textbf{Proof of Proposition~\ref{prop:tails_of_rho}.}
Since $b\in L^q(0,1)$ and $\gamma>p$, Hölder's
inequality gives $K_{\gamma,b}
\leq
\|b\|_q
\left(\int_0^1 t^{-p/\gamma}\,dt\right)^{1/p}
<\infty$. By Lemma~\ref{lem:VaR_asymptotic},
\[
\varepsilon_\beta:=
\sup_{0<s\leq\beta}\sup_{\xx\in\mathcal X}
\left|
s^{1/\gamma}\operatorname{VaR}_{1-s}(\xx,Q)
-w^\star(\xx)
\right|
\to0
\qquad\text{as }\beta\downarrow0.
\]
Consequently, by~\eqref{eqn:drm_tails} and the
nonnegativity of $b$,
\begin{align*}
\sup_{\xx\in\mathcal X}
\left|
\beta^{1/\gamma}\DRM(\xx,Q)
-K_{\gamma,b}w^\star(\xx)
\right| &\leq
\sup_{\xx\in\mathcal X}
\int_0^1 t^{-1/\gamma}b(t)
\left|
(\beta t)^{1/\gamma}
\operatorname{VaR}_{1-\beta t}(\xx,Q)
-w^\star(\xx)
\right|\,dt \\
&\leq K_{\gamma,b}\varepsilon_\beta
\to0.
\end{align*}
\qed 

\subsection{Proofs from Section~\ref{sec:asym_worst_case}}
The following lemma is required for the proofs in this section
\begin{lemma}[\textbf{Angular Replacement}]
\label{lem:angular_replacement}
Let $P_0\in\HT(\gamma,c)$, $\xxi_0\sim P_0$, and
$R_0:=\|\xxi_0\|$. Let $H$ be a finite measure on
$S:=\sphere\cap\mathcal E$ satisfying
\[
H(S)=c,
\qquad
\inf_{\xx\in\mathcal X}
\int_S(\xx^\intercal\pphi)_+^\gamma H(d\pphi)>0.
\]
Let $\Pphi_H\sim H/c$ be independent of $R_0$, and set
$Q_H:=\operatorname{Law}(R_0\Pphi_H)$.
Then $Q_H\in\HT(\gamma,c)$, with limiting angular measure
$H$ and the same radial distribution as $P_0$.
\end{lemma} 

\noindent{\textbf{Proof of Lemma~\ref{lem:wc_risk_under_wass}: }}
Fix $\xx\in\mathcal X$ and $\beta\in(0,1)$. Define
\[
g_\beta(s):=
\begin{cases}
0, & 0<s\leq 1-\beta,\\[1mm]
\beta^{-1}b\bigl((1-s)/\beta\bigr), & 1-\beta<s<1,
\end{cases}
\qquad
h_\beta(s):=\int_0^s g_\beta(u)\,du.
\]
Since $b$ is nonincreasing and $(1-s)/\beta$ decreases with $s$,
$g_\beta$ is nondecreasing on $(1-\beta,1)$. It is nonnegative there
and vanishes on $(0,1-\beta]$, so it is nondecreasing on $(0,1)$.
Thus $h_\beta$ is convex and absolutely continuous, with
$h_{\beta,-}'=g_\beta$ almost everywhere. Moreover,
$\int_0^1 g_\beta(s)\,ds=\int_0^1 b(t)\,dt=1$, so $h_\beta$ is a
distortion with $h_\beta(0)=0$ and $h_\beta(1)=1$.

For $1<p<\infty$, substituting $t=(1-s)/\beta$ gives
\[
\|g_\beta\|_q^q
=
\int_{1-\beta}^1 \beta^{-q}b\bigl((1-s)/\beta\bigr)^q\,ds
=
\beta^{1-q}\|b\|_q^q.
\]
Since $1/q-1=-1/p$, we have $\|g_\beta\|_q=\beta^{-1/p}\|b\|_q$.
This also holds for $p=1$, since
$\|g_\beta\|_\infty=\beta^{-1}\|b\|_\infty$.

For $P\in\mathcal M_p(\mathbb R^d)$, the loss
$\xx^\intercal\xxi$ has finite $p$th moment, so
$\operatorname{VaR}_{\cdot}(\xx,P)\in L^p(0,1)$.
The following integrals are therefore finite by
Hölder's inequality, and the same substitution gives
\begin{align*}
\int_0^1\operatorname{VaR}_s(\xx,P)\,dh_\beta(s)
&=
\int_{1-\beta}^1
\operatorname{VaR}_s(\xx,P)
\beta^{-1}b\bigl((1-s)/\beta\bigr)\,ds=
\int_0^1 b(t)
\operatorname{VaR}_{1-\beta t}(\xx,P)\,dt
=\DRM(\xx,P).
\end{align*}

Applying \citet[Proposition~2]{wu2022generalization}
to the $\mathcal W_p$-ball in
$\mathcal M_p(\mathbb R^d)$ with distortion $h_\beta$
and decision set $\{\xx\}$, and noting that the dual of the Euclidean norm is itself gives
\begin{align*}
\DRM(\xx,\mathcal P_\delta(P_0))
&=\DRM(\xx,P_0)
+\delta\|h_{\beta,-}'\|_q\|\xx\| =\DRM(\xx,P_0)
+\frac{\delta}{\beta^{1/p}}\|b\|_q\|\xx\|,
\end{align*}
which proves \eqref{eqn:wc_risk_under_wass}. \qed 

\noindent\textbf{Proof of
Proposition~\ref{prop:unif_convergence_of_wc_risk_measure}.}
Combining \eqref{eqn:wc_risk_under_wass} and
Proposition~\ref{prop:tails_of_rho} gives
\begin{equation}\label{eq:uniform_wc_expansion}
\beta^{1/\gamma}
\DRM(\xx,\mathcal P_{\delta_\beta}(P_0))
=
K_{\gamma,b}w^\star(\xx;\nu_0^\star)
+s_\beta\|b\|_q\|\xx\|+o(1),
\end{equation}
uniformly over $\xx\in\mathcal X$. Since the Wasserstein
premium is exact, the remainder is independent of the
radius schedule.

\smallskip
\noindent\textbf{(i)}
If $s_\beta\to\infty$, dividing
\eqref{eq:uniform_wc_expansion} by $s_\beta$ gives
\[
\frac{\beta^{1/p}}{\delta_\beta}
\DRM(\xx,\mathcal P_{\delta_\beta}(P_0))
=
\|b\|_q\|\xx\|
+\frac{K_{\gamma,b}w^\star(\xx;\nu_0^\star)+o(1)}
       {s_\beta}.
\]
The second term vanishes uniformly by continuity of
$w^\star(\cdot;\nu_0^\star)$ and compactness of $\mathcal X$.

\smallskip
\noindent\textbf{(ii)}
If $s_\beta\to\lambda\in[0,\infty)$, compactness of
$\mathcal X$ gives
\[
|s_\beta-\lambda|\|b\|_q
\sup_{\xx\in\mathcal X}\|\xx\|\longrightarrow0.
\]
The assertion follows from \eqref{eq:uniform_wc_expansion}
and the triangle inequality.
\qed

\noindent\textbf{Proof of Theorem~\ref{thm:asymp_wc_risk}.}
Fix an arbitrary sequence $\beta_n\downarrow0$. In
case~(i), since $s_{\beta_n}\to\infty$, we may assume
without loss of generality that $\delta_{\beta_n}>0$
for every $n$. Define
\[
(a_n,f(\xx))
=
\begin{cases}
\displaystyle
\left(\frac{\beta_n^{1/p}}{\delta_{\beta_n}},
      \|b\|_q\|\xx\|\right),
& s_{\beta_n}\to\infty,\\[3mm]
\displaystyle
\left(\beta_n^{1/\gamma},
      w_\lambda(\xx;\nu_0^\star)\right),
& s_{\beta_n}\to\lambda\in[0,\infty).
\end{cases}
\]
Let $f_n(\xx):=
a_n\rho_{1-\beta_n}
\left(\xx,\mathcal P_{\delta_{\beta_n}}(P_0)\right)$. In either regime,
Proposition~\ref{prop:unif_convergence_of_wc_risk_measure}
gives $f_n\to f$ uniformly on $\mathcal X$. For every $\beta\in(0,1)$, Hölder's inequality gives
\[
|\DRM(\xx,P_0)|
\leq \beta^{-1/p}\|b\|_q
\left(\mathbb E_{P_0}|\xx^\intercal\xxi|^p\right)^{1/p}
<\infty.
\]
Since the risk measure is coherent and the loss is linear
in $\xx$, the nominal risk is finite and convex on
$\mathbb R^d$, hence continuous. By
Lemma~\ref{lem:wc_risk_under_wass}, each $f_n$ is therefore
continuous on $\mathcal X$. Uniform convergence now implies
epi-convergence relative to $\mathcal X$ by
\citet[Proposition~7.15(a)]{RockafellarWets1998}.

Extending $f_n$ and $f$ by $+\infty$ outside the closed
set $\mathcal X$ preserves epi-convergence. The extended
functions are proper and lower semicontinuous, and the
sequence is eventually level-bounded since all finite
sublevel sets lie in the compact set $\mathcal X$.
Thus, \citet[Theorem~7.33]{RockafellarWets1998} gives
\begin{equation}\label{eqn:set_inclusion}
    \min_{\xx\in\mathcal X}f_n(\xx)
\longrightarrow
\min_{\xx\in\mathcal X}f(\xx),
\qquad
\limsup_{n\to\infty}\arg\min_{\xx\in\mathcal X}f_n(\xx)
\subseteq
\arg\min_{\xx\in\mathcal X}f(\xx).
\end{equation}
Since $a_n>0$, the first assertion establishes both
optimal-value limits. To establish the optimizer
convergence, suppose, to the contrary, that there exist
$\varepsilon>0$, a subsequence $\{n_j\}$ and
$\xx_{n_j}\in\arg\min_{\mathcal X} f_{n_j}$ such that
\[
    \operatorname{dist}\left(
    \xx_{n_j},\arg\min_{\mathcal X}f
    \right)\geq\varepsilon.
\]
By compactness, a further subsequence converges to some
$\bar{\xx}\in\mathcal X$. The inclusion in (44) implies
that $\bar{\xx}\in\arg\min_{\mathcal X}f$, leading to
a contradiction. 

In case~(i), the limiting objective admits a unique
minimizer $\xx_{\min}$ by strict convexity of the
squared Euclidean norm. Hence, the distance convergence
above reduces to
\[
\sup_{\xx\in\mathcal X_{\beta_n}^\star}
\|\xx-\xx_{\min}\|\longrightarrow0.
\]
Since $\beta_n\downarrow0$ was arbitrary, both
assertions follow. \qed 

\noindent\textbf{Proof of
Corollary~\ref{prop:subcritical_portfolio_agreement}.}
Write $\mathcal X_0^\star(\nu_0^\star)=\{\xx^\star\}$.
Applying Theorem~\ref{thm:asymp_wc_risk}(ii) to the
given radius schedule and to the identically zero
radius schedule, respectively, gives
\[
\xx_{\beta,\mathrm{DRO}}\to\xx^\star,
\qquad
\xx_\beta\to\xx^\star.
\]
The assertion follows from the triangle inequality.
\qed

\noindent\textbf{Proof of Lemma~\ref{lem:unique_limiting_nominal}.}
Let $S:=\sphere\cap\mathcal E$ and let $\sigma$ denote
surface measure restricted to $S$. For any relatively
open set $G\subseteq S$, define
\[
B_G:=\{\zz\in\mathcal E_0:\|\zz\|>1,\,
\zz/\|\zz\|\in G\}.
\]
Since $B_G$ is relatively open and bounded away from
the origin, the Portmanteau inequality, the polar
representation of $\nu_0^\star$ and
\eqref{eqn:density_bdd} give
\[
\begin{aligned}
H_0^\star(G)
&=\nu_0^\star(B_G)\leq\liminf_{r\to\infty}r^\gamma P_0(rB_G)=\liminf_{r\to\infty}
r^\gamma\int_G\int_r^\infty
f_{P_0}(u\pphi)u^{d-1}\,du\,\sigma(d\pphi)\leq\frac{C}{\gamma}\sigma(G).
\end{aligned}
\] 
For any $\vv\ne\mv 0$ and $\varepsilon>0$, apply the
above bound to the relatively open set
$G_\varepsilon=\{\pphi\in S:|\vv^\intercal\pphi|<\varepsilon\}$.
Since the intersection of the unit sphere with a hyperplane
has zero surface measure, letting $\varepsilon\downarrow0$
gives
\begin{equation}\label{eq:angular_hyperplane_null}
H_0^\star\{\pphi:\vv^\intercal\pphi=0\}=0.
\end{equation} 

We show that
\[
m(\xx):=[w^\star(\xx;\nu_0^\star)]^\gamma
=\int_S(\xx^\intercal\pphi)_+^\gamma\,H_0^\star(d\pphi)
\]
is strictly convex on $\mathcal X$. Fix distinct
$\xx,\yy\in\mathcal X$. By
\eqref{eq:uniform_tail_nondegeneracy} and
\eqref{eq:angular_hyperplane_null}, the set
\[
\{\pphi:\xx^\intercal\pphi>0,\,
(\xx-\yy)^\intercal\pphi\ne0\}
\]
has positive $H_0^\star$-measure. On this set,
$(\xx^\intercal\pphi)_+\ne(\yy^\intercal\pphi)_+$.

For $\theta\in(0,1)$, convexity of the positive part
and strict convexity of $u\mapsto u^\gamma$ on
$[0,\infty)$ give
\[
\begin{aligned}
\bigl((\theta\xx+(1-\theta)\yy)^\intercal\pphi\bigr)_+^\gamma
&\leq
\bigl(\theta(\xx^\intercal\pphi)_+
 +(1-\theta)(\yy^\intercal\pphi)_+\bigr)^\gamma\leq 
\theta(\xx^\intercal\pphi)_+^\gamma
 +(1-\theta)(\yy^\intercal\pphi)_+^\gamma,
\end{aligned}
\]
with the second inequality strict on the set identified
above. Integrating establishes strict convexity of $m$.
Since $m$ is continuous and $\mathcal X$ is compact
and convex, $m$ admits a unique minimizer, which also
minimizes $w^\star(\cdot;\nu_0^\star)$ uniquely.
\qed 

\noindent\textbf{Proof of Proposition~\ref{prop:no_fixed_nominal}.}
For every $Q\in\HT(\gamma,c)$, applying
Theorem~\ref{thm:asymp_wc_risk}(ii) at zero radius gives
\begin{equation}\label{eq:nominal_optimal_value_limit}
\beta^{1/\gamma}\DRM(Q)
\longrightarrow I_0(\nu_Q^\star)>0.
\end{equation}

\smallskip
\noindent\textbf{(i)}
Fix $\xx_0^\star$ as in the statement and write
$S:=\sphere\cap\mathcal E$ and
$L(\pphi):=((\xx_0^\star)^\intercal\pphi)_+^\gamma$.
We exponentially tilt the nominal angular measure toward
directions along which $\xx_0^\star$ incurs smaller losses.
For $t\geq0$, define
\[
H_t^\star(d\pphi)
:=
\frac{c\,e^{-tL(\pphi)}}{Z(t)}H_0^\star(d\pphi),
\qquad
Z(t):=\int_S e^{-tL(\pphi)}H_0^\star(d\pphi).
\]
By construction, $H_t^\star(S)=c$. Let $\nu_t^\star$
denote the homogeneous measure with polar representation
\[
\nu_t^\star(du,d\pphi)
:=\gamma u^{-\gamma-1}\,du\,H_t^\star(d\pphi).
\]
Since $L$ is bounded, for each fixed $t\geq0$ there
exists $a_t>0$ such that
$dH_t^\star/dH_0^\star\geq a_t$. Consequently,
\[
\begin{aligned}
\inf_{\xx\in\mathcal X}\nu_t^\star(A_{\xx})
=\inf_{\xx\in\mathcal X}
\int_S(\xx^\intercal\pphi)_+^\gamma H_t^\star(d\pphi)\geq a_t\inf_{\xx\in\mathcal X}
\nu_0^\star(A_{\xx})>0.
\end{aligned}
\]

Lemma~\ref{lem:angular_replacement} therefore yields
a law $Q_t\in\HT(\gamma,c)$ with limiting tail measure
$\nu_t^\star$ and the same radial distribution as $P_0$.  Let $\mathbb E_t$ and $\operatorname{Var}_t$ denote
expectation and variance under $H_t^\star/c$.
Differentiating under the integral, justified by
boundedness of $L$, gives
\[
\frac{d}{dt}\mathbb E_t[L(\Pphi)]
=
-\frac{d^2}{dt^2}\log Z(t)
=
-\operatorname{Var}_t(L(\Pphi)).
\]
Since $dH_t^\star/dH_0^\star$ is strictly positive,
$H_t^\star$ and $H_0^\star$ are mutually absolutely
continuous for every finite $t\geq0$. Thus, $L$ cannot
be almost surely constant under $H_t^\star/c$ unless
it is also almost surely constant under $H_0^\star/c$.
The variance condition therefore implies
$\operatorname{Var}_t(L(\Pphi))>0$ for every $t\geq0$.
Consequently, for every $t>0$, evaluating the perturbed
objective at the original optimizer $\xx_0^\star$ gives
\[
\begin{aligned}
I_0(\nu_t^\star)
&\leq K_{\gamma,b}
\left(c\,\mathbb E_t[L(\Pphi)]\right)^{1/\gamma} < K_{\gamma,b}
\left(c\,\mathbb E_0[L(\Pphi)]\right)^{1/\gamma}
=I_0(\nu_0^\star).
\end{aligned}
\]
Fix any $t>0$ and set $Q_-=Q_t$. Since every Wasserstein
ball contains its center, \eqref{eq:nominal_optimal_value_limit}
gives, for every nonnegative radius schedule,
\[
\liminf_{\beta\downarrow0}
\frac{\DRM(\mathcal P_{\delta_\beta}(P_0))}
     {\DRM(Q_-)}
\geq
\lim_{\beta\downarrow0}
\frac{\DRM(P_0)}{\DRM(Q_-)}
=
\frac{I_0(\nu_0^\star)}
     {I_0(\nu_{Q_-}^\star)}>1.
\]

\noindent\textbf{(ii)}
By hypothesis, there exists $\widetilde Q\in\HT(\gamma,c)$
such that $I_0(\nu_{\widetilde Q}^\star)>I_\Delta(\nu_0^\star)$.
Applying Lemma~\ref{lem:angular_replacement} yields a law
$Q_+\in\HT(\gamma,c)$ with the same radial distribution
as $P_0$ and $\nu_{Q_+}^\star=\nu_{\widetilde Q}^\star$.
In particular, $I_0(\nu_{Q_+}^\star)>I_\Delta(\nu_0^\star)$. 

Fix $\xx_\Delta^\star\in
\mathcal X_\Delta^\star(\nu_0^\star)$. For any radius schedule in $\mathfrak D_\gamma(\Delta)$,
\eqref{eq:uniform_wc_expansion} gives
\[
\begin{aligned}
\beta^{1/\gamma}
\DRM(\mathcal P_{\delta_\beta}(P_0))
&\leq
\beta^{1/\gamma}
\DRM(\xx_\Delta^\star,\mathcal P_{\delta_\beta}(P_0))\\
&=
K_{\gamma,b}w^\star(\xx_\Delta^\star;\nu_0^\star)
+s_\beta\|b\|_q\|\xx_\Delta^\star\|+o(1).
\end{aligned}
\]
Since $\limsup_{\beta\downarrow0}s_\beta\leq\Delta$, $\limsup_{\beta\downarrow0}
\beta^{1/\gamma}
\DRM(\mathcal P_{\delta_\beta}(P_0))
\leq I_\Delta(\nu_0^\star).$ Combining this with~\eqref{eq:nominal_optimal_value_limit}
gives
\[
\limsup_{\beta\downarrow0}
\frac{\DRM(\mathcal P_{\delta_\beta}(P_0))}
     {\DRM(Q_+)}
\leq
\frac{I_\Delta(\nu_0^\star)}
     {I_0(\nu_{Q_+}^\star)}<1.
\]
\qed

\subsection{\textbf{Proofs from Section~\ref{sec:ev_dro}}: }
The following lemmas are required for proofs from this section
\begin{lemma}[\textbf{Uniform approximation of the EVT-DRO objective}]
\label{lem:uniform_dro_objective_bdd}
Suppose Assumptions~\ref{assume:constraint_set},
\ref{assume:tail_risk_measures}, and~\ref{assume:HT} hold.
Let $Q_\beta$ be defined by~\eqref{eqn:nominal_mv_corrected}
with $\beta_0=\beta^\tau$ for some $\tau\in(0,1)$.
Then, for every positive sequence $r_\beta\to0$,
\begin{equation}\label{eq:uniform_evt_dro_objective}
\lim_{\beta\downarrow0}
\sup_{0\leq\delta\leq r_\beta\beta^{1/p-1/\gamma}}
\sup_{\xx\in\mathcal X}
\left|
\beta^{1/\gamma}\DRM(\xx,\mathcal P_\delta(Q_\beta))
-
K_{\gamma,b}w^\star(\xx;\nu^\star)
\right|
=0,
\end{equation}
where $\nu^\star$ is the limiting tail measure of $Q$.
\end{lemma}

\begin{lemma}[\textbf{Uniform Second-Order Expansions}]
\label{lem:second_order_expansions}
Under the conditions of
Theorem~\ref{thm:second_order_evt_dro}(i), as
$\beta\downarrow0$,
\begin{align}
\sup_{\xx\in\mathcal X}
\left|
\beta^{1/\gamma}\DRM(\xx,\mathcal Q_\beta)
-w_0(\xx)-t_\beta G_\lambda(\xx)
\right|
&=o(t_\beta),
\label{eq:uniform_dro_perturbation}\\
\sup_{\xx\in\mathcal X}
\left|
\beta^{1/\gamma}\DRM(\xx,Q)-w_0(\xx)
\right|
&=o(t_\beta).
\label{eq:uniform_true_perturbation}
\end{align}
\end{lemma} 

\begin{lemma}[\textbf{Lipschitz Bounds on the Remainders}]
\label{lem:Taylor_remainder}
Under the conditions of
Theorem~\ref{thm:second_order_evt_dro}(ii), define
\[
\begin{aligned}
R_{\beta,\mathrm{DRO}}(\xx)
&:=\beta^{1/\gamma}\DRM(\xx,\mathcal Q_\beta)
-w_0(\xx)-t_\beta G_\lambda(\xx),\\
R_{\beta,\mathrm{true}}(\xx)
&:=\beta^{1/\gamma}\DRM(\xx,Q)-w_0(\xx).
\end{aligned}
\]
Then, for $j\in\{\mathrm{DRO},\mathrm{true}\}$,
\begin{equation}\label{eq:remainder_lipschitz}
\operatorname{Lip}_{\mathcal X}(R_{\beta,j})
=o(t_\beta).
\end{equation}
Consequently, for every fixed $M>0$,
\begin{equation}\label{eq:local_remainder_control}
\sup_{\substack{\|\hh\|\leq M\\
                \xx^\star+t_\beta\hh\in\mathcal X}}
\left|
R_{\beta,j}(\xx^\star+t_\beta\hh)
-R_{\beta,j}(\xx^\star)
\right|
=o(t_\beta^2).
\end{equation}
\end{lemma} 

\begin{lemma}[\textbf{Rates of Portfolio Displacement}]
\label{lem:sol_disp_bdd}
Under the conditions of
Theorem~\ref{thm:second_order_evt_dro}(ii), as
$\beta\downarrow0$,
\begin{equation}\label{eq:portfolio_displacement_rates}
\sup_{\xx\in\Solset^\star(Q)}
\|\xx-\xx^\star\|=o(t_\beta),
\qquad
\sup_{\xx\in\Solset^\star(\mathcal Q_\beta)}
\|\xx-\xx^\star\|=O(t_\beta).
\end{equation}
\end{lemma} 

\noindent\textbf{Proof of Theorem~\ref{thm:HT_vanishing_error}.}
Fix $Q\in\HT(\gamma,c)$ and a positive sequence $r_\beta\to0$.
Let $\beta_n\downarrow0$ and
$\delta_n\in[0,\bar\delta_{\beta_n}]$ be arbitrary.
On $\mathcal X$, define
\[
f_n(\xx):=\beta_n^{1/\gamma}\rho_{1-\beta_n}(\xx,Q),
\qquad
g_n(\xx):=\beta_n^{1/\gamma}\rho_{1-\beta_n}
\bigl(\xx,\mathcal P_{\delta_n}(Q_{\beta_n})\bigr).
\]
By Proposition~\ref{prop:tails_of_rho} and
Lemma~\ref{lem:uniform_dro_objective_bdd}, both objectives
converge uniformly on $\mathcal X$ to
$f(\xx):=K_{\gamma,b}w^\star(\xx;\nu_Q^\star)$.
In particular, the perturbation
$\varepsilon_n:=\sup_{\xx\in\mathcal X}|g_n(\xx)-f_n(\xx)|$
tends to zero.

Since $Q,Q_{\beta_n}\in\mathcal M_p(\mathcal E)$,
the argument in the proof of Theorem~\ref{thm:asymp_wc_risk}
shows that, upon extension by $+\infty$ outside $\mathcal X$,
both sequences consist of proper lower semicontinuous
functions and epi-converge to the extended $f$.
Compactness of $\mathcal X$ ensures eventual level-boundedness.
Hence, by \citet[Theorem~7.33]{RockafellarWets1998},
\[
\min_{\mathcal X} f_n\longrightarrow I_0(\nu_Q^\star)>0,
\qquad
\min_{\mathcal X} g_n\longrightarrow I_0(\nu_Q^\star),
\]
and every cluster point of minimizers of either sequence
belongs to $\mathcal X_0^\star(\nu_Q^\star)$.

In particular, taking $\delta_n=0$ and
$\delta_n=\bar\delta_{\beta_n}$ in turn and using the
arbitrariness of $\beta_n\downarrow0$, we obtain
$\beta^{1/\gamma}\DRM(Q_\beta)\to I_0(\nu_Q^\star)$
and $\beta^{1/\gamma}
\DRM(\mathcal P_{\bar\delta_\beta}(Q_\beta))
\to I_0(\nu_Q^\star)$.
By nesting of the Wasserstein balls, for every
$0\leq\delta\leq\bar\delta_\beta$ and all sufficiently
small $\beta$,
\[
\frac{\DRM(Q_\beta)}{\DRM(Q)}
\leq
\frac{\DRM(\mathcal P_\delta(Q_\beta))}{\DRM(Q)}
\leq
\frac{\DRM(\mathcal P_{\bar\delta_\beta}(Q_\beta))}
     {\DRM(Q)}.
\]
Since $\beta^{1/\gamma}\DRM(Q)\to I_0(\nu_Q^\star)>0$,
both bounds converge to one independently of $\delta$,
establishing~\eqref{eqn:vanishing_error}.

We next establish~\eqref{eqn:uniform_radius}.
Suppose, to the contrary, that there exist $\eta>0$,
sequences $\beta_n\downarrow0$ and
$\delta_n\in[0,\bar\delta_{\beta_n}]$, and portfolios
$\zz_n\in\arg\min_{\mathcal X}f_n
\cup\arg\min_{\mathcal X}g_n$ such that
\begin{equation}\label{eq:portfolio_distance_contradiction}
\operatorname{dist}
\bigl(\zz_n,\mathcal X_0^\star(\nu_Q^\star)\bigr)
\geq\eta.
\end{equation}
By compactness of $\mathcal X$, there exists a subsequence
$\zz_{n_k}\to\bar{\zz}\in\mathcal X$.
Passing to a further subsequence if necessary, we may
assume that either $\zz_{n_k}$ minimizes $f_{n_k}$ for
every $k$ or $\zz_{n_k}$ minimizes $g_{n_k}$ for every $k$.
In either case, the preceding cluster point characterization
gives $\bar{\zz}\in\mathcal X_0^\star(\nu_Q^\star)$.
Consequently, by~\eqref{eq:portfolio_distance_contradiction},
\[
0<\eta
\leq
\operatorname{dist}
\bigl(\zz_{n_k},\mathcal X_0^\star(\nu_Q^\star)\bigr)
\leq
\|\zz_{n_k}-\bar{\zz}\|
\longrightarrow0,
\]
a contradiction.

Finally, for arbitrary admissible sequences $\beta_n$
and $\delta_n$, let $\zz_n\in\arg\min_{\mathcal X}g_n$
and $\xx_n\in\arg\min_{\mathcal X}f_n$. By optimality
and the definition of $\varepsilon_n$,
\[
0\leq f_n(\zz_n)-f_n(\xx_n)
\leq g_n(\zz_n)-g_n(\xx_n)+2\varepsilon_n
\leq2\varepsilon_n.
\]
Dividing by $f_n(\xx_n)\to I_0(\nu_Q^\star)>0$ yields
vanishing relative suboptimality for every such choice of radii
and minimizers, proving~\eqref{eqn:vanishing_population_regret}.
If $\mathcal X_0^\star(\nu_Q^\star)$ is a singleton,
the last assertion follows from~\eqref{eqn:uniform_radius}
and the triangle inequality. \qed

\medskip
\noindent\textbf{Proof of Theorem~\ref{thm:second_order_evt_dro}.}

\smallskip
\noindent\textbf{(i) Optimal values.}
Consider the scalar perturbation
$f(\xx,u):=w_0(\xx)+uG_\lambda(\xx)$, with fixed
feasible set $\mathcal X$ and reference parameter $u=0$.
Both $f$ and its parameter derivative
$D_u f(\xx,u)[d]=dG_\lambda(\xx)$ are continuous.
The inf-compactness condition holds by compactness
of $\mathcal X$ and continuity of $f$.

Since the minimizer set at $u=0$ is $\mathcal X^\star$,
applying \citet[Theorem~4.13]{bonnans2013perturbation} in direction $d=1$ gives,
as $t\downarrow0$,
\[
\min_{\xx\in\mathcal X}f(\xx,t)
=
I_0(\nu_Q^\star)
+t\min_{\xx\in\mathcal X^\star}G_\lambda(\xx)
+o(t).
\]
By Lemma~\ref{lem:second_order_expansions}, since
the absolute difference between two optimal values
is bounded by the supremum norm of the difference
between their objectives,
\[
\begin{aligned}
\beta^{1/\gamma}\DRM(\mathcal Q_\beta)
&=\min_{\xx\in\mathcal X}f(\xx,t_\beta)+o(t_\beta),\\
\beta^{1/\gamma}\DRM(Q)
&=I_0(\nu_Q^\star)+o(t_\beta).
\end{aligned}
\]
Substituting the preceding expansion at $t=t_\beta$
and subtracting yields~\eqref{eq:second_order_optimal_value}.

\medskip
\noindent\textbf{(ii) Optimal portfolios.}
Choose any $\xx_{\beta,\mathrm{DRO}}^\star
\in\Solset^\star(\mathcal Q_\beta)$ and write
\[
\hh_\beta:=
\frac{\xx_{\beta,\mathrm{DRO}}^\star-\xx^\star}{t_\beta}.
\]
By Lemma~\ref{lem:sol_disp_bdd}, $\hh_\beta=O(1)$.

\smallskip
\noindent\textbf{Step 1. Local expansion of the objective.}
Recall that the normalized robust objective is
$w_0+t_\beta G_\lambda+R_{\beta,\mathrm{DRO}}$.
Since $w_0$ is twice continuously differentiable and
$G_\lambda$ is continuously differentiable near $\xx^\star$,
Taylor expansion and Lemma~\ref{lem:Taylor_remainder} give
\begin{equation}\label{eq:local_dro_expansion}
\begin{aligned}
&\beta^{1/\gamma}
\bigl[\DRM(\xx^\star+t_\beta\hh,\mathcal Q_\beta)
-\DRM(\xx^\star,\mathcal Q_\beta)\bigr]=
t_\beta\nabla w_0(\xx^\star)^\intercal\hh
+t_\beta^2q_\lambda(\hh)+o(t_\beta^2),
\end{aligned}
\end{equation}
uniformly over bounded $\hh$ satisfying
$\xx^\star+t_\beta\hh\in\mathcal X$, where
\[
q_\lambda(\hh):=
\frac12\hh^\intercal\nabla^2w_0(\xx^\star)\hh
+\nabla G_\lambda(\xx^\star)^\intercal\hh.
\]

Fix $\hh\in C^\star$. Since $\mathcal X$ is polyhedral,
write
$\mathcal X=\{\xx:\mv a_i^\intercal\xx\leq c_i,\,
i=1,\ldots,m\}$, and let
$\mathcal I^\star:=\{i:\mv a_i^\intercal\xx^\star=c_i\}$
denote the active constraint set.
Since $\hh\in T_{\mathcal X}(\xx^\star)$, there exist
$\xx_n\in\mathcal X$ and $\eta_n\downarrow0$ such that
$(\xx_n-\xx^\star)/\eta_n\to\hh$. Hence, for every
$i\in\mathcal I^\star$,
\[
\mv a_i^\intercal\hh
=\lim_{n\to\infty}
\frac{\mv a_i^\intercal\xx_n-c_i}{\eta_n}
\leq0.
\]
Thus, all active constraints remain satisfied at
$\xx^\star+t\hh$ for every $t\geq0$. For each
$i\notin\mathcal I^\star$, strict feasibility at
$\xx^\star$ and continuity imply that
$\mv a_i^\intercal(\xx^\star+t\hh)<c_i$ for all
sufficiently small $t>0$. Since there are finitely
many constraints and $t_\beta\to0$ with $t_\beta$
eventually positive, it follows that
$\xx^\star+t_\beta\hh\in\mathcal X$ for all
sufficiently small $\beta$. 
Moreover, $\nabla w_0(\xx^\star)^\intercal\hh=0 $
by the definition of $C^\star$. 

Applying~\eqref{eq:local_dro_expansion} at $\hh_\beta$
and $\hh$, using optimality of
$\xx^\star+t_\beta\hh_\beta$, and dividing by $t_\beta^2$
gives
\begin{equation}\label{eqn:first_order_comparison}
0\leq
\frac{\nabla w_0(\xx^\star)^\intercal\hh_\beta}{t_\beta}
\leq q_\lambda(\hh)-q_\lambda(\hh_\beta)+o(1).
\end{equation}
To see the first inequality, note that convexity of
$\mathcal X$ and feasibility of
$\xx^\star+t_\beta\hh_\beta$ imply that
$\xx^\star+t\hh_\beta\in\mathcal X$ for every
$t\in[0,t_\beta]$. Since $\xx^\star$ minimizes $w_0$
over $\mathcal X$,
\[
\nabla w_0(\xx^\star)^\intercal\hh_\beta
=
\lim_{t\downarrow0}
\frac{w_0(\xx^\star+t\hh_\beta)-w_0(\xx^\star)}{t}
\geq0.
\]
The same feasibility argument gives
$\hh_\beta\in T_{\mathcal X}(\xx^\star)$.
Indeed, for fixed $\beta$, taking
$\eta_n=t_\beta/n$ and
$\xx_n=\xx^\star+\eta_n\hh_\beta\in\mathcal X$
gives $(\xx_n-\xx^\star)/\eta_n=\hh_\beta$
for every $n$, with $\eta_n\downarrow0$.

\smallskip
\noindent\textbf{Step 2. Limiting portfolio displacement.}
Taking $\hh=\vv_\lambda$ in
\eqref{eqn:first_order_comparison}, boundedness of
$\hh_\beta$ and continuity of $q_\lambda$ imply
$\nabla w_0(\xx^\star)^\intercal\hh_\beta
=O(t_\beta)\to0$.
Since $\hh_\beta\in T_{\mathcal X}(\xx^\star)$
by the preceding feasibility argument and the tangent
cone is closed, every accumulation point $\bar{\hh}$
of $\hh_\beta$ belongs to $C^\star$. Along any subsequence for which $\hh_\beta\to\bar{\hh}$,
\eqref{eqn:first_order_comparison} with $\hh=\vv_\lambda$
gives $q_\lambda(\bar{\hh})\leq q_\lambda(\vv_\lambda)$.
Since $\vv_\lambda$ uniquely minimizes $q_\lambda$
over $C^\star$, we have $\bar{\hh}=\vv_\lambda$.
Boundedness of $\hh_\beta$ therefore implies
$\hh_\beta\to\vv_\lambda$.  By Lemma~\ref{lem:sol_disp_bdd}, $\xx_\beta^\star-\xx^\star=o(t_\beta)$
for any choice of $\xx_\beta^\star\in
\mathcal X_{1-\beta}^\star(Q)$. Hence,
\[
    \xx_{\beta,\mathrm{DRO}}^\star-\xx_\beta^\star
    = t_\beta\boldsymbol{h}_\beta
      -(\xx_\beta^\star-\xx^\star)
    = t_\beta\boldsymbol{v}_\lambda+o(t_\beta),
\]
which proves \eqref{eq:second_order_optimal_portfolio}.\qed

\noindent\textbf{Proof of
Corollary~\ref{cor:true_risk_evt_dro_portfolio}.}
Write $\hh_\beta:=
(\xx_{\beta,\mathrm{DRO}}^\star-\xx^\star)/t_\beta$.
By Step~2 of the proof of
Theorem~\ref{thm:second_order_evt_dro}(ii),
$\hh_\beta\to\vv_\lambda$. Taking $\hh=\vv_\lambda$
in~\eqref{eqn:first_order_comparison} gives
\[
0\leq
\frac{\nabla w_0(\xx^\star)^\intercal\hh_\beta}{t_\beta}
\leq q_\lambda(\vv_\lambda)-q_\lambda(\hh_\beta)+o(1)
\longrightarrow0.
\]
Thus, $t_\beta\nabla w_0(\xx^\star)^\intercal\hh_\beta
=o(t_\beta^2)$. Taylor expansion of $w_0$ at $\xx^\star$
and Lemma~\ref{lem:Taylor_remainder} applied to
$R_{\beta,\mathrm{true}}$ therefore yield
\[
\begin{aligned}
&\beta^{1/\gamma}
\bigl[\DRM(\xx_{\beta,\mathrm{DRO}}^\star,Q)
-\DRM(\xx^\star,Q)\bigr] = 
\frac{t_\beta^2}{2}
\vv_\lambda^\intercal\nabla^2w_0(\xx^\star)\vv_\lambda
+o(t_\beta^2).
\end{aligned}
\]

It remains to replace $\DRM(\xx^\star,Q)$ by the
true optimal value. Choose any
$\xx_\beta^\star\in\Solset^\star(Q)$.
Since $w_0(\xx^\star)\leq w_0(\xx_\beta^\star)$,
Lemmas~\ref{lem:Taylor_remainder}
and~\ref{lem:sol_disp_bdd} give
\[
\begin{aligned}
0
&\leq\beta^{1/\gamma}
\bigl[\DRM(\xx^\star,Q)-\DRM(Q)\bigr]\leq R_{\beta,\mathrm{true}}(\xx^\star)
-R_{\beta,\mathrm{true}}(\xx_\beta^\star)\leq\operatorname{Lip}_{\mathcal X}
(R_{\beta,\mathrm{true}})
\|\xx_\beta^\star-\xx^\star\|
=o(t_\beta^2).
\end{aligned}
\]
Adding the two expansions and dividing by
$\beta^{1/\gamma}\DRM(Q)\to w_0(\xx^\star)>0$
proves the claim. \qed

\noindent\textbf{Proof of Lemma~\ref{lem:density_implies_HT2}.}
Write $g_t:=[t^{d+\gamma}f(t\,\cdot)-\gamma h]/a_2(t)$,
so that $g_t\to h_2$ in $L^1(\sigma)$. Let $\nu^\star$
have angular measure
$H^\star(d\pphi)=h(\pphi)\sigma(d\pphi)$.
Fix $\varepsilon>0$. By polar integration, for
$s\geq\varepsilon$ and sufficiently large $t$,
\[
\frac{(\mu_t-\nu^\star)(ds,d\pphi)}{a_2(t)}
=s^{-\gamma-1}\frac{a_2(ts)}{a_2(t)}
g_{ts}(\pphi)\,ds\,\sigma(d\pphi).
\]
For each fixed $s>0$, regular variation of $a_2$ gives
$[a_2(ts)/a_2(t)]g_{ts}\to s^\rho h_2$ in $L^1(\sigma)$.

Since $\rho<0$, Potter's bounds imply that
$a_2(ts)/a_2(t)$ is uniformly bounded over
$s\geq\varepsilon$ for sufficiently large $t$.
The same holds for $\|g_{ts}\|_{L^1(\sigma)}$
by~\eqref{eq:second_order_density}.
Since $s^{-\gamma-1}$ is integrable on
$[\varepsilon,\infty)$, dominated convergence yields
\[
\int_\varepsilon^\infty s^{-\gamma-1}
\left\|
\frac{a_2(ts)}{a_2(t)}g_{ts}-s^\rho h_2
\right\|_{L^1(\sigma)}\,ds
\longrightarrow0.
\]
Thus, $(\mu_t-\nu^\star)/a_2(t)$ converges in total
variation to $\chi^\star$ on every region bounded
away from the origin. Since $|a^\pm-b^\pm|\leq|a-b|$,
the same convergence holds separately for the positive
and negative parts, establishing~\eqref{eq:second_order_mrv}.
Moreover, boundedness of the total variation of the
normalized difference on each such region and
$a_2(t)\to0$ give~\eqref{eq:mrv_measure}.
Finally, integrating $\chi^\star$ over $s>1$ gives
$H_2(d\pphi)=h_2(\pphi)\sigma(d\pphi)/(\gamma-\rho)$.
\qed 

\subsection{Proofs from Section~\ref{sec:robust_inference}: } We need the following lemmas for the proof in this section
\begin{lemma}[\textbf{Uniform Convergence of the Scaled
Empirical EVT-DRO Objective}]
\label{lem:uniform_empirical_dro_objective}
Under the conditions of Theorem~\ref{prop:as_consistency},
write $\theta=(r,s,\alpha)\in\Theta_{\delta_0,M}$ and define
\[
D_n(r,s):=\hat u_n(s)
\left(\frac{k_n(s)}{n\beta_n(r)}\right)^{1/\hat\gamma_n(s)},
\qquad
\hat g_{n,\theta}(\xx):=
\frac{c^{1/\gamma}}{D_n(r,s)}
\rho_{1-\beta_n(r)}
\bigl(\xx,\mathcal P_{\delta_n(r,s,\alpha)}(\hat Q_n(s))\bigr).
\]
Almost surely, these quantities are well defined with
$D_n(r,s)>0$ for all sufficiently large $n$ and all
$\theta$, and
\begin{equation}\label{eq:uniform_empirical_dro_objective}
\sup_{\theta\in\Theta_{\delta_0,M}}
\sup_{\xx\in\mathcal X}
|\hat g_{n,\theta}(\xx)-w_0(\xx)|
\longrightarrow0,
\qquad w_0:=K_{\gamma,b}w^\star.
\end{equation}
\end{lemma}
\begin{lemma}[\textbf{Normality of Hill Estimator}]
\label{lem:hill_clt}
Suppose Assumption~\ref{assume:HT2} and
\eqref{eq:undersmoothing} hold, with $k\to\infty$
and $k/n\to0$. Let $h:=1/\gamma$,
$\hat h_n:=1/\hat\gamma_n$ and $u_n:=(cn/k)^h$,
where $c=H^\star(\sphere\cap\mathcal E)$.
Then, as $n\to\infty$,
\begin{equation}\label{eq:threshold_rate}
\frac{R_{(k+1)}}{u_n}=1+O_P(k^{-1/2}),
\end{equation}
and
\begin{equation}\label{eq:hill_clt}
Z_n:=\gamma\sqrt{k}(\hat h_n-h)
\xrightarrow{d}Z\sim\mathcal N(0,1).
\end{equation}
\end{lemma}
For the next two lemmas, write $h=1/\gamma$,
$S=\sphere\cap\mathcal E$, $c=H^\star(S)$ and $H=H^\star/c$.
Set $u_n=(cn/k)^h$, $d_n=|a_2(u_n)|$ and
$\varphi_{a,\xx}(\pphi)=(\xx^\intercal\pphi)_+^a$ for $a>0$.
For a finite signed measure $M$ on $S$, write $Mg=\int_S g\,dM$.
Let $\widehat H_n=\hat Q_{\Pphi,\beta_0}^{(n)}$ and define
\[
m(\xx)=H\varphi_{\gamma,\xx},
\qquad
\hat m_n(\xx)=\widehat H_n\varphi_{\hat\gamma_n,\xx}.
\]
On samples for which the Pareto fit is invalid, set $\hat m_n=0$
for definiteness. Use any measurable rule to break ties. By the polar representation,
$c\,m(\xx)=[w^\star(\xx)]^\gamma$, so
$\inf_{\mathcal X}m>0$ by~\eqref{eq:uniform_tail_nondegeneracy}.

\begin{lemma}[\textbf{Uniform Estimation of the Angular Risk Factor}]
\label{lem:angular_moment_rate}
Under the conditions of Proposition~\ref{lem:nominal_risk_process_clt},
\[
\|\hat m_n-m\|_\infty=O_P(k^{-1/2}).
\]
\end{lemma}

\begin{lemma}[\textbf{Uniform Bounds on the Centering Errors}]
\label{lem:deterministic_centering}
Under the conditions of Proposition~\ref{lem:nominal_risk_process_clt},
with $f_n$, $f$ and $r_n$ as defined there,
\[
\|f_n-f\|_\infty=O(d_n),
\qquad
\|\beta_n^h\rho_{1-\beta_n}(\cdot,Q)-f\|_\infty=o(d_n).
\]
In particular, both errors are $o(r_n^{-1})$.
\end{lemma}

\noindent\textbf{Proof of Theorem~\ref{prop:as_consistency}.}
Fix $\omega\in\Omega_0$, where $\Omega_0$ is the
probability-one event in the proof of
Lemma~\ref{lem:uniform_empirical_dro_objective}.
Write $\theta=(r,s,\alpha)$ and let
$\varepsilon_n:=\sup_{\theta\in\Theta_{\delta_0,M}}
\|\hat g_{n,\theta}-w_0\|_\infty$.
By~\eqref{eq:uniform_empirical_dro_objective},
$\varepsilon_n\to0$. Since positive scaling preserves minimizers, for any
$\hat\xx\in\hat{\mathcal X}_n(r,s,\alpha)$
and $\xx^\star\in\mathcal X_0^\star(\nu_Q^\star)$,
\[
I_0(\nu_Q^\star)
\leq w_0(\hat\xx)
\leq \hat g_{n,\theta}(\hat\xx)+\varepsilon_n
\leq \hat g_{n,\theta}(\xx^\star)+\varepsilon_n
\leq I_0(\nu_Q^\star)+2\varepsilon_n.
\]

Suppose~\eqref{eqn:uniform_consistency_of_solutions}
fails. Then there exist $\eta>0$ and a subsequence
$\{n_j\}$ such that, for every $j$,
\[
\sup_{(r,s,\alpha)\in\Theta_{\delta_0,M}}
\sup_{\xx\in\hat{\mathcal X}_{n_j}(r,s,\alpha)}
\operatorname{dist}
\bigl(\xx,\mathcal X_0^\star(\nu_Q^\star)\bigr)
>2\eta.
\]
Consequently, for each $j$, we may choose
$(r_j,s_j,\alpha_j)\in\Theta_{\delta_0,M}$ and
$\hat\xx_j\in\hat{\mathcal X}_{n_j}(r_j,s_j,\alpha_j)$
such that
$\operatorname{dist}
(\hat\xx_j,\mathcal X_0^\star(\nu_Q^\star))\geq\eta$. By compactness of $\mathcal X$, passing to a further
subsequence if necessary, $\hat\xx_j\to\bar\xx$
for some $\bar\xx\in\mathcal X$. Since the preceding
optimality bound holds uniformly over all admissible
parameters and minimizers, we have
\[
0\leq w_0(\hat\xx_j)-I_0(\nu_Q^\star)
\leq2\varepsilon_{n_j}\longrightarrow0.
\]
Continuity of $w_0$ therefore gives
$w_0(\bar\xx)=I_0(\nu_Q^\star)$, establishing that
$\bar\xx\in\mathcal X_0^\star(\nu_Q^\star)$.
Consequently,
\[
0<\eta
\leq\operatorname{dist}
\bigl(\hat\xx_j,\mathcal X_0^\star(\nu_Q^\star)\bigr)
\leq\|\hat\xx_j-\bar\xx\|\longrightarrow0,
\]
a contradiction. This proves
\eqref{eqn:uniform_consistency_of_solutions}.

Finally, for each admissible $(r,s,\alpha)$ and
$\hat\xx\in\hat{\mathcal X}_n(r,s,\alpha)$, choose
$\xx^\star\in\mathcal X_0^\star(\nu_Q^\star)$ such that
$\|\hat\xx-\xx^\star\|
=\operatorname{dist}
(\hat\xx,\mathcal X_0^\star(\nu_Q^\star))$,
which is possible by compactness of the limiting
solution set. By~\eqref{eqn:uniform_consistency_of_solutions}
and uniform continuity of $w_0$ on $\mathcal X$,
\[
|w_0(\hat\xx)-I_0(\nu_Q^\star)|
=|w_0(\hat\xx)-w_0(\xx^\star)|
\longrightarrow0
\]
uniformly over all admissible parameters and minimizers.

Since $\sup_r\beta_n(r)=c_0/n\to0$,
Proposition~\ref{prop:tails_of_rho} gives
$\beta_n(r)^{1/\gamma}\rho_{1-\beta_n(r)}(\xx,Q)
=w_0(\xx)+o(1)$ uniformly over $r$ and $\xx\in\mathcal X$.
Evaluating this expansion at $\hat\xx$ and then
minimizing it over $\mathcal X$, respectively, gives
\[
\begin{aligned}
\beta_n(r)^{1/\gamma}\rho_{1-\beta_n(r)}(\hat\xx,Q)
&=I_0(\nu_Q^\star)+o(1),\\
\beta_n(r)^{1/\gamma}\rho_{1-\beta_n(r)}(Q)
&=I_0(\nu_Q^\star)+o(1),
\end{aligned}
\]
uniformly over all admissible parameters and minimizers.
Since $I_0(\nu_Q^\star)>0$, taking the ratio proves
\eqref{eq:uniform_consistency_of_regret}.
As $\omega\in\Omega_0$ was arbitrary, both assertions
hold almost surely.\qed

\medskip

\noindent\textbf{Proof of Proposition~\ref{lem:nominal_risk_process_clt}.}
We first show that $r_n(\psi_n-f)$ is uniformly approximated
by $Z_nf$, where $Z_n$ is the standardized error in the Hill
estimate of $1/\gamma$ from Lemma~\ref{lem:hill_clt}.
We then use Lemma~\ref{lem:deterministic_centering} to change
the centering.

Recall that $h=1/\gamma$, $\hat u_n=R_{(k+1)}$, $u_n=(cn/k)^h$ and
$\hat h_n=1/\hat\gamma_n$. By Lemma~\ref{lem:hill_clt},
\[
\frac{\hat u_n}{u_n}=1+O_P(k^{-1/2}),
\qquad
Z_n:=\gamma\sqrt{k}(\hat h_n-h)
\xrightarrow{d}Z\sim\mathcal N(0,1).
\]
In particular, $\hat h_n-h=O_P(k^{-1/2})$,
$\hat\gamma_n\xrightarrow{P}\gamma$, and the probability
of a valid Pareto fit tends to one.

\smallskip
\noindent\textbf{Step 1. Representation of the fitted risk.}
Let $\hat m_n$ and $m$ be as in Lemma~\ref{lem:angular_moment_rate}
and fix $B>\sup_{\xx\in\mathcal X}\|\xx\|$. On a valid fit,
the empirical body of~\eqref{eqn:Q_hat} contributes no mass
to $\{\xx^\intercal\xxi>y\}$ for $y\ge B\hat u_n$. For any
direction $\pphi$ with $\xx^\intercal\pphi>0$, a loss above
$y$ requires a radius exceeding
$y/(\xx^\intercal\pphi)>\hat u_n$. Integrating the Pareto
survival probability over the fitted angular distribution gives
\[
\hat Q_{\beta_n}^{(n)}(\xx^\intercal\xxi>y)
=\frac{k}{n}\left(\frac{\hat u_n}{y}\right)^{\hat\gamma_n}
\hat m_n(\xx),\qquad y\ge B\hat u_n.
\]

To invert this expression at every tail probability
$\beta_n t$, $0<t\le1$, it suffices to check that the
exceedance probability at $B\hat u_n$ exceeds $\beta_n$
uniformly over portfolios. By Lemma~\ref{lem:angular_moment_rate},
$\inf_{\mathcal X}\hat m_n\xrightarrow{P}\inf_{\mathcal X}m>0$.
Since $L_n=\log(k/(n\beta_n))\to\infty$, we have, on valid fits,
\[
\inf_{\xx\in\mathcal X}
\frac{\hat Q_{\beta_n}^{(n)}(\xx^\intercal\xxi>B\hat u_n)}
     {\beta_n}
=e^{L_n}B^{-\hat\gamma_n}\inf_{\mathcal X}\hat m_n
\xrightarrow{P}\infty.
\]
Thus, with probability tending to one, inversion followed by
integration in~\eqref{eqn:drm_tails} gives, simultaneously for
all $\xx\in\mathcal X$ and $0<t\le1$,
\[
\begin{aligned}
\operatorname{VaR}_{1-\beta_n t}(\xx,\hat Q_{\beta_n}^{(n)})
&=\hat u_n\left(\frac{k\,\hat m_n(\xx)}{n\beta_n t}\right)^{\hat h_n},\\
\psi_n(\xx)
&=\beta_n^h\hat u_n e^{L_n\hat h_n}
K_{\hat\gamma_n,b}\hat m_n(\xx)^{\hat h_n}.
\end{aligned}
\]
To separate the effect of extrapolation, write
$e^{L_n\hat h_n}=e^{L_nh}e^{L_n(\hat h_n-h)}$. Since
$\beta_n^h u_n e^{L_nh}=c^h$ and
$L_n(\hat h_n-h)=Z_n/r_n$, we obtain
\[
\psi_n=e^{Z_n/r_n}G_n,\qquad
G_n:=c^h\frac{\hat u_n}{u_n}K_{\hat\gamma_n,b}\hat m_n^{\hat h_n}.
\]
The multiplier $e^{Z_n/r_n}$ is common to all portfolios.
By the polar representation, $f=c^hK_{\gamma,b}m^h$.
We next show that $\|G_n-f\|_\infty=O_P(k^{-1/2})$,
which suffices because $r_n/\sqrt{k}=\gamma/L_n\to0$.

\smallskip
\noindent\textbf{Step 2. Uniform approximation of the estimation error.}
We first quantify the effect of replacing $\hat m_n^{\hat h_n}$
by $m^h$. By Lemmas~\ref{lem:hill_clt} and~\ref{lem:angular_moment_rate},
$\hat h_n-h=O_P(k^{-1/2})$ and
$\|\hat m_n-m\|_\infty=O_P(k^{-1/2})$.
Since $m$ is bounded and bounded away from zero, with probability
tending to one both $(\hat m_n(\xx),\hat h_n)$ and $(m(\xx),h)$
lie in a fixed compact rectangle in $(0,\infty)^2$ for every
$\xx\in\mathcal X$. Taylor expansion of $(v,a)\mapsto v^a$
about $(m(\xx),h)$ gives, uniformly over $\xx\in\mathcal X$,
\[
\begin{aligned}
\hat m_n(\xx)^{\hat h_n}-m(\xx)^h
&=h\,m(\xx)^{h-1}\bigl[\hat m_n(\xx)-m(\xx)\bigr]\\
&\quad +m(\xx)^h\log m(\xx)\,(\hat h_n-h)+O_P(k^{-1}).
\end{aligned}
\]
Indeed, the second derivatives are bounded on this rectangle,
so the supremum norm of the remainder is at most
$C(\|\hat m_n-m\|_\infty+|\hat h_n-h|)^2$ on the preceding event.
Both linear terms are $O_P(k^{-1/2})$ uniformly. Hence
\[
r_n\|\hat m_n^{\hat h_n}-m^h\|_\infty
=O_P(r_n/\sqrt{k})=O_P(L_n^{-1})=o_P(1).
\]
The error $\hat h_n-h$ thus has a negligible effect on the
angular factor at scale $r_n$, whereas in the extrapolation
factor it is multiplied by $L_n$, giving
$r_n L_n(\hat h_n-h)=Z_n$.

For the spectral factor, fix $h<h_+<1/p$. On the event
$\hat h_n\le h_+$, whose probability tends to one,
\[
|K_{\hat\gamma_n,b}-K_{\gamma,b}|
\le |\hat h_n-h|\int_0^1 t^{-h_+}|\log t|b(t)\,dt.
\]
The integral is finite by H\"older's inequality since
$p h_+<1$ and $b\in L^q(0,1)$. Thus the spectral factor
also has error $O_P(k^{-1/2})$. Together with the bound on
$\hat u_n/u_n$ in Lemma~\ref{lem:hill_clt}, the product
formula in Step~1 gives
$\|G_n-f\|_\infty=O_P(k^{-1/2})$.

On the event where the representation in Step~1 holds,
\[
r_n(\psi_n-f)-Z_nf
=\bigl[r_n(e^{Z_n/r_n}-1)-Z_n\bigr]f
+r_ne^{Z_n/r_n}(G_n-f).
\]
Since $Z_n=O_P(1)$ and $r_n\to\infty$, Taylor's theorem
gives $r_n(e^{Z_n/r_n}-1)-Z_n=O_P(r_n^{-1})$.
As this quantity is common to all portfolios and
$\|f\|_\infty<\infty$, the first term has supremum
norm $O_P(r_n^{-1})$. 
The second term has supremum norm $O_P(r_n/\sqrt{k})=
O_P(L_n^{-1})$, since $r_n/\sqrt{k}=\gamma/L_n$.
As the event has probability tending to one, we conclude that
\begin{equation}\label{eq:nominal_process_linearization}
\|r_n(\psi_n-f)-Z_nf\|_\infty
=O_P(r_n^{-1}+L_n^{-1})=o_P(1).
\end{equation}

\smallskip
\noindent\textbf{Step 3. Convergence in $C(\mathcal X)$.}
The fitted law has finite $p$th moment on every sample,
including those for which the empirical fallback is used.
For any such law $P$, coherence and H\"older's inequality give
\[
|\rho_{1-\beta_n}(\xx,P)-\rho_{1-\beta_n}(\mathbf y,P)|
\le\beta_n^{-1/p}\|b\|_q
\bigl(\mathbb E_P\|\xxi\|^p\bigr)^{1/p}\|\xx-\mathbf y\|.
\]
Thus the risk profiles are continuous, as is $f$ by its
angular representation. For each fixed portfolio the fitted
quantile is measurable in the data and $t$, since the infimum
in~\eqref{eqn:VaR} can be taken over the rationals.
Hence~\eqref{eqn:drm_tails} gives
measurable point evaluations of $\psi_n$. Those on a countable
dense subset of $\mathcal X$ generate the Borel $\sigma$-algebra
of $C(\mathcal X)$, so $\psi_n$ is a random element of this space.

Since $z\mapsto zf$ is continuous from $\mathbb R$ to
$C(\mathcal X)$, Lemma~\ref{lem:hill_clt} gives
$Z_nf\xrightarrow{d}Zf$. By~\eqref{eq:nominal_process_linearization}
and Slutsky's theorem, $r_n(\psi_n-f)\xrightarrow{d}Zf$.
Finally, Lemma~\ref{lem:deterministic_centering} gives
\[
r_n\|f_n-f\|_\infty\to0,\qquad
r_n\|\beta_n^h\rho_{1-\beta_n}(\cdot,Q)-f\|_\infty\to0.
\]
In particular, $r_n(\psi_n-f_n)=r_n(\psi_n-f)+r_n(f-f_n)
\xrightarrow{d}Zf$ in $C(\mathcal X)$. The second bound gives
the same conclusion with $f_n$ replaced by the normalized
population risk.\qed 

\noindent\textbf{Proof of Theorem~\ref{thm:clt}.}
Write $h:=1/\gamma$ and define the scaled robust
objective $\widehat\psi_n(\xx):=\beta_n^h
\rho_{1-\beta_n}(\xx,\mathcal P_{\delta_{\beta_n}}
(\hat Q_{\beta_n}^{(n)}))$.
By~\eqref{eqn:wc_risk_under_wass},
$\widehat\psi_n(\xx)=\psi_n(\xx)+
\delta_{\beta_n}\beta_n^{h-1/p}\|b\|_q\|\xx\|$.
Compactness of $\mathcal X$ and the assumed radius
scaling give
$r_n(\widehat\psi_n-\psi_n)
\xrightarrow{P}\varrho\|b\|_q\|\cdot\|$
in $C(\mathcal X)$. Thus,
Proposition~\ref{lem:nominal_risk_process_clt}
and Slutsky's theorem yield
\begin{equation}\label{eq:robust_process_clt}
r_n(\widehat\psi_n-f)\xrightarrow{d}\xi
\quad\text{in }C(\mathcal X),
\qquad
\xi(\xx):=Zf(\xx)+\varrho\|b\|_q\|\xx\|.
\end{equation}

Since $\mathcal X$ is compact,
\citet[Theorem~3.1]{shapiro1991asymptotic}
implies that the optimal-value functional
$T(g):=\min_{\xx\in\mathcal X}g(\xx)$ on
$C(\mathcal X)$ is Hadamard directionally
differentiable at $f$, with derivative
$T_f'(g)=\min_{\xx\in\mathcal X^\star}g(\xx)$.
Moreover, $T$ is $1$-Lipschitz in the supremum norm
and $C(\mathcal X)$ is separable. Applying the
directional delta method
\citep[Theorem~2.1]{shapiro1991asymptotic}
to~\eqref{eq:robust_process_clt} gives
\begin{equation}\label{eq:robust_optimal_value_clt}
r_n(T(\widehat\psi_n)-f_\star)
\xrightarrow{d}
\min_{\xx\in\mathcal X^\star}\xi(\xx)
=Zf_\star+\varrho\|b\|_q
\min_{\xx\in\mathcal X^\star}\|\xx\|,
\end{equation}
since $f(\xx)=f_\star$ on $\mathcal X^\star$
and $\varrho\geq0$.

Finally, by the Lipschitz continuity of $T$ and
Proposition~\ref{lem:nominal_risk_process_clt},
$r_n|\beta_n^h\rho_{1-\beta_n}(Q)-f_\star|
\leq r_n\|\beta_n^h\rho_{1-\beta_n}(\cdot,Q)
-f\|_\infty\to0$.
Thus, replacing $f_\star$ on the left of
\eqref{eq:robust_optimal_value_clt} by
$\beta_n^h\rho_{1-\beta_n}(Q)$ and dividing by
$\beta_n^h\rho_{1-\beta_n}(Q)\to f_\star>0$
gives~\eqref{eqn:CLT_for_DRO} by Slutsky's theorem.
\qed

\noindent\textbf{Proof of Proposition~\ref{prop:explicit_radius_calibration}.}
Recall that $A=f_\star/\min_{\xx\in\mathcal X^\star}\|\xx\|$
and $B=\sup_{\xx\in\mathcal X}f(\xx)/\|\xx\|$.

\smallskip
\noindent\textbf{Step 1. Limiting coverage probabilities.}
Consider any possibly data-dependent radius satisfying
$r_n\beta_n^{1/\gamma-1/p}\delta_{\beta_n}
\xrightarrow{P}\varrho\in[0,\infty)$.
By Theorem~\ref{thm:clt}, the scaled relative error
in the optimal value converges in distribution to
$Z+\varrho\|b\|_q/A$, where $Z\sim\mathcal N(0,1)$.
Consequently,
\begin{equation}\label{eq:general_value_coverage}
\mathbb P\left\{
\rho_{1-\beta_n}(Q)\leq
\rho_{1-\beta_n}\!\left(\mathcal P_{\delta_{\beta_n}}
(\hat Q_{\beta_n}^{(n)})\right)
\right\}
\longrightarrow
\Phi\left(\frac{\varrho\|b\|_q}{A}\right).
\end{equation}

For simultaneous coverage, Proposition~\ref{lem:nominal_risk_process_clt},
\eqref{eqn:wc_risk_under_wass} and Slutsky's theorem give
\[
r_n\left[
\frac{\rho_{1-\beta_n}(\cdot,\mathcal P_{\delta_{\beta_n}}
(\hat Q_{\beta_n}^{(n)}))}
{\rho_{1-\beta_n}(\cdot,Q)}-1
\right]
\xrightarrow{d}
Z\mathbf 1+\varrho\|b\|_q\frac{\|\cdot\|}{f(\cdot)}
\quad\text{in }C(\mathcal X),
\]
since $\inf_{\mathcal X}f>0$. As the minimum functional
is continuous under the supremum norm, the minimum of
the process on the left converges in distribution to
$Z+\varrho\|b\|_q/B$. Continuity of the limiting
distribution at zero therefore gives
\begin{equation}\label{eq:general_simultaneous_coverage}
\mathbb P\left\{
\rho_{1-\beta_n}(\xx,Q)\leq
\rho_{1-\beta_n}\!\left(\xx,\mathcal P_{\delta_{\beta_n}}
(\hat Q_{\beta_n}^{(n)})\right)
\text{ for all }\xx\in\mathcal X
\right\}
\longrightarrow
\Phi\left(\frac{\varrho\|b\|_q}{B}\right).
\end{equation}

\smallskip
\noindent\textbf{Step 2. Calibration of the radii.}
By Proposition~\ref{lem:nominal_risk_process_clt}, since $r_n\to\infty$,
\begin{equation}\label{eq:uniform_nominal_consistency}
\|\psi_n-f\|_\infty=O_P(r_n^{-1})=o_P(1).
\end{equation}
Moreover, Lemma~\ref{lem:hill_clt} gives $r_n/\widehat r_n=\gamma/\hat\gamma_n\xrightarrow{P}1$. Let $\xx^\dagger$ denote the minimum-norm element of $\mathcal X^\star$. Both $\xx^\dagger$ and the minimizer $\widehat{\xx}_n^0$ in~\eqref{eq:approximate_nominal_optimizer} exist and are unique by compactness and convexity of their respective feasible sets and strict convexity of the squared Euclidean norm.

We first show that $\widehat{\xx}_n^0\xrightarrow{P}\xx^\dagger$. By~\eqref{eq:nominal_process_linearization}, $\|\psi_n-(1+Z_n/r_n)f\|_\infty=o_P(r_n^{-1})$. Since $1+Z_n/r_n\xrightarrow{P}1$ and $f=f_\star$ on $\mathcal X^\star$, the common sampling fluctuation cancels, giving
\[
r_n\left[
\sup_{\xx\in\mathcal X^\star}\psi_n(\xx)
-\min_{\xx\in\mathcal X}\psi_n(\xx)
\right]\xrightarrow{P}0.
\]
On the other hand, by~\eqref{eq:uniform_nominal_consistency}, the scaled tolerance in~\eqref{eq:approximate_nominal_optimizer} satisfies
\[
\frac{r_n}{\widehat r_n}
[\min_{\mathcal X}\psi_n]_+
\xrightarrow{P}f_\star>0.
\]
Consequently, with probability tending to one, every $\xx\in\mathcal X^\star$, including $\xx^\dagger$, is feasible for~\eqref{eq:approximate_nominal_optimizer}. On this event, optimality of $\widehat{\xx}_n^0$ gives $\|\widehat{\xx}_n^0\|\leq\|\xx^\dagger\|$. Hence, $\mathbb P\{\|\widehat{\xx}_n^0\|\leq\|\xx^\dagger\|\}\to1$. Moreover, feasibility of $\widehat{\xx}_n^0$ and~\eqref{eq:uniform_nominal_consistency} give
\[
f_\star\leq f(\widehat{\xx}_n^0)
\leq\min_{\mathcal X}\psi_n
+\frac{[\min_{\mathcal X}\psi_n]_+}{\widehat r_n}
+\|\psi_n-f\|_\infty
\xrightarrow{P}f_\star.
\]

Consider an arbitrary subsequence. By the preceding two conclusions, there exists a further subsequence along which, almost surely, $f(\widehat{\xx}_n^0)\to f_\star$ and $\|\widehat{\xx}_n^0\|\leq\|\xx^\dagger\|$ eventually. Fix any such sample path. By compactness of $\mathcal X$ and continuity of $f$ and the norm, every accumulation point $\bar\xx$ satisfies
\[
\bar\xx\in\mathcal X^\star,
\qquad
\|\bar\xx\|\leq\|\xx^\dagger\|.
\]
By uniqueness of the minimum-norm element of $\mathcal X^\star$, $\bar\xx=\xx^\dagger$. Thus, every subsequence admits a further subsequence converging almost surely to $\xx^\dagger$, establishing $\widehat{\xx}_n^0\xrightarrow{P}\xx^\dagger$.

Since $\min_{\mathcal X}\psi_n\xrightarrow{P}f_\star$ and $A=f_\star/\|\xx^\dagger\|$, \eqref{eq:optimal_value_radius} yields
\begin{equation}\label{eq:normalized_value_radius}
r_n\beta_n^{1/\gamma-1/p}
\widehat\delta_{\beta_n}^{\,\mathrm{val}}
=
\frac{z_{1-\alpha}}{\|b\|_q}
\frac{r_n}{\widehat r_n}
\frac{[\min_{\mathcal X}\psi_n]_+}
{\|\widehat{\xx}_n^0\|}
\xrightarrow{P}
\frac{z_{1-\alpha}A}{\|b\|_q}.
\end{equation}
Substitution into~\eqref{eq:general_value_coverage} proves part~(i).

For part~(ii), since $\inf_{\xx\in\mathcal X}\|\xx\|>0$, \eqref{eq:uniform_nominal_consistency} implies that $\psi_n(\xx)/\|\xx\|$ converges uniformly in probability to $f(\xx)/\|\xx\|$. Thus, \eqref{eq:simultaneous_gaussian_radius} gives
\begin{equation}\label{eq:normalized_simultaneous_radius}
r_n\beta_n^{1/\gamma-1/p}
\widehat\delta_{\beta_n}^{\,\mathrm{sim}}
=
\frac{z_{1-\alpha}}{\|b\|_q}
\frac{r_n}{\widehat r_n}
\left[\sup_{\xx\in\mathcal X}
\frac{\psi_n(\xx)}{\|\xx\|}\right]_+
\xrightarrow{P}
\frac{z_{1-\alpha}B}{\|b\|_q}.
\end{equation}
Substitution into~\eqref{eq:general_simultaneous_coverage} proves part~(ii).
\qed

\noindent\textbf{Proof of Corollary~\ref{cor:cost_simultaneous_coverage}.}
Taking the ratio of~\eqref{eq:normalized_simultaneous_radius}
and~\eqref{eq:normalized_value_radius} gives the first
assertion, since $B\geq A>0$ and the normalized
denominator converges in probability to a positive
constant. Define the ratio arbitrarily whenever the
denominator vanishes. Substituting
$\varrho=z_{1-\alpha}A/\|b\|_q$ into
\eqref{eq:general_simultaneous_coverage} gives
$\Phi(z_{1-\alpha}A/B)$, while substituting
$\varrho=z_{1-\alpha}B/\|b\|_q$ into
\eqref{eq:general_value_coverage} gives
$\Phi(z_{1-\alpha}B/A)$. \qed 

\noindent\textbf{Proof of Lemma~\ref{lem:cvar_closed_form}.}
The variational representation of CVaR follows from
\citet{rockafellar2002conditional}. By~\eqref{eqn:Q_hat},
the retained observations contribute
$n^{-1}\sum_{j=k+1}^n(\xx^\intercal\xxi_{(j)}-u)_+$
to the expected excess loss. Each of the $k$ Pareto
components has mass $1/n$ and, conditional on direction
$\Pphi_{(j)}$, the portfolio loss is distributed as
$a_jT$, where $\mathbb P(T>t)=t^{-\eta}$ for $t\geq1$.
Consequently, \eqref{eqn:cvar_expansion} holds with
\[
\psi_\eta(a,u)
:=\mathbb E[(aT-u)_+]
=\eta\int_1^\infty(at-u)_+t^{-\eta-1}\,dt.
\]

Suppose first that $a\geq0$. If $u\leq a$, then
$aT\geq u$ almost surely, so
$\psi_\eta(a,u)=a\mathbb E[T]-u=\eta a/(\eta-1)-u$.
If $u>a$ and $a>0$, direct integration gives
\[
\psi_\eta(a,u)
=\eta\int_{u/a}^\infty(at-u)t^{-\eta-1}\,dt
=\frac{a^\eta u^{1-\eta}}{\eta-1}.
\]
The same expression holds for $a=0$ and $u>0$.

Finally, suppose $a<0$. Since $aT\leq a$ almost surely,
$\psi_\eta(a,u)=0$ whenever $u\geq a$. For $u<a$,
using $z_+=z+(-z)_+$ and the preceding formula for
positive coefficients gives
\[
\begin{aligned}
\psi_\eta(a,u)
&=a\mathbb E[T]-u+\psi_\eta(-a,-u)\\
&=\frac{\eta a}{\eta-1}-u
+\frac{(-a)^\eta(-u)^{1-\eta}}{\eta-1},
\end{aligned}
\]
which completes the proof.  \qed 

\section{\textbf{Proofs of Technical Lemmas}}\label{sec:technical_lemmas}
\noindent\textbf{Proof of Lemma~\ref{lem:uniform_measure_portfolio_sets}.} By the polar representation,
$\nu^\star(A_{\xx})=\int_S(\xx^\intercal\pphi)_+^\gamma
\,H^\star(d\pphi)$ is continuous in $\xx$ by dominated
convergence, since the integrand is continuous and uniformly
bounded on $\mathcal X\times S$ and $H^\star$ is finite.
By compactness of $\mathcal X$ and
\citet[Theorem~7.14]{RockafellarWets1998}, it therefore
suffices to establish continuous convergence, i.e.,
\[
\mu_{r_n}(A_{\xx_n})\longrightarrow\nu^\star(A_{\xx})
\]
whenever $r_n\to\infty$ and $\xx_n\to\xx$ in $\mathcal X$. 

Fix $\delta\in(0,1)$ and define
\[
L_\delta:=\{\zz\in\mathcal E:
\xx^\intercal\zz-\delta\|\zz\|>1\},
\qquad
U_\delta:=\{\zz\in\mathcal E:
\xx^\intercal\zz+\delta\|\zz\|\geq1\}.
\]
Both sets are bounded away from the origin. Since
$\|\xx_n-\xx\|<\delta$ eventually, Cauchy-Schwarz gives $L_\delta\subseteq A_{\xx_n}\subseteq U_\delta$.
As $L_\delta$ is open and $U_\delta$ is closed relative
to $\mathcal E$, the Portmanteau theorem
\citep[Theorem~2.4]{hult2006regular} yields
\[
\nu^\star(L_\delta)
\leq\liminf_{n\to\infty}\mu_{r_n}(A_{\xx_n})
\leq\limsup_{n\to\infty}\mu_{r_n}(A_{\xx_n})
\leq\nu^\star(U_\delta).
\]
As $\delta\downarrow0$, $L_\delta\uparrow A_{\xx}$ and
$U_\delta\downarrow\{\zz:\xx^\intercal\zz\geq1\}$.
The polar representation gives
$\nu^\star\{\zz:\xx^\intercal\zz=1\}=0$, since each
direction admits at most one radius satisfying the
equality and the radial measure is atomless.
Since $\nu^\star(U_\delta)<\infty$ for every
$\delta\in(0,1)$, continuity from below and above gives
\[
\lim_{\delta\downarrow0}\nu^\star(L_\delta)
=
\lim_{\delta\downarrow0}\nu^\star(U_\delta)
=
\nu^\star(A_{\xx}),
\]
proving the claim. \qed 

\noindent\textbf{Proof of Lemma~\ref{lem:VaR_asymptotic}.}
By Lemma~\ref{lem:uniform_measure_portfolio_sets} and
\eqref{eq:uniform_tail_nondegeneracy},
\[
\lim_{u\to\infty}
\sup_{\xx\in\mathcal X}
\left|
\frac{u^\gamma Q(\xx^\intercal\xxi>u)}
     {[w^\star(\xx)]^\gamma}-1
\right|=0.
\]
Fix $\varepsilon\in(0,1)$. For all sufficiently large $u$
and every $\xx\in\mathcal X$,
\[
(1-\varepsilon)^\gamma
<
\frac{u^\gamma Q(\xx^\intercal\xxi>u)}
     {[w^\star(\xx)]^\gamma}
<
(1+\varepsilon)^\gamma.
\]
Set $u_\pm(\xx):=(1\pm\varepsilon)
s^{-1/\gamma}w^\star(\xx)$. Since
$\inf_{\xx\in\mathcal X}w^\star(\xx)>0$,
both thresholds diverge uniformly as $s\downarrow0$.
Substituting $u_-(\xx)$ and $u_+(\xx)$ into the lower
and upper bounds, respectively, gives
\[
Q(\xx^\intercal\xxi>u_-(\xx))
>s>
Q(\xx^\intercal\xxi>u_+(\xx)).
\]
Hence, by \eqref{eqn:VaR}, $u_-(\xx)\leq
\operatorname{VaR}_{1-s}(\xx,Q) \leq u_+(\xx).$ Consequently,
\[
\sup_{\xx\in\mathcal X}
\left|s^{1/\gamma}\operatorname{VaR}_{1-s}(\xx,Q)
-w^\star(\xx)\right|
\leq
\varepsilon\sup_{\xx\in\mathcal X}w^\star(\xx).
\]
The supremum on the right is finite by continuity and
compactness. Letting $\varepsilon\downarrow0$ proves
the claim. \qed

\noindent\textbf{Proof of Lemma~\ref{lem:angular_replacement}.}
Since $\|R_0\Pphi_H\|=R_0$ almost surely, $Q_H$ has
the same radial distribution as $P_0$ and belongs to
$\mathcal M_p(\mathcal E)$. Write $S:=\sphere\cap\mathcal E$ and let $g$ be any
bounded continuous function on $\mathcal E$ vanishing
in a neighborhood of the origin. Define
\[
g_H(\zz):=\frac1c\int_S g(\|\zz\|\pphi)\,H(d\pphi).
\]
By dominated convergence, $g_H$ is continuous. It is
also bounded and vanishes in a neighborhood of the origin.
Writing $\mu_r(\cdot):=r^\gamma P_0(r\,\cdot)$ and
conditioning on $R_0$, independence gives
\[
\begin{aligned}
r^\gamma\mathbb E\left[
g\left(\frac{R_0\Pphi_H}{r}\right)\right]
&=r^\gamma\mathbb E\left[
\frac1c\int_S
g\left(\frac{R_0}{r}\pphi\right)H(d\pphi)
\right]=r^\gamma\mathbb E\left[
g_H\left(\frac{\xxi_0}{r}\right)\right]\\
&=\int_{\mathcal E_0}g_H(\zz)\,\mu_r(d\zz) \to
\int_{\mathcal E_0}g_H(\zz)\,\nu_0^\star(d\zz),
\end{aligned}
\]
where the convergence follows from
Assumption~\ref{assume:HT} and
\cite{hult2006regular}, Theorem~2.1. Since $g_H$ depends on its argument only through its
norm, the polar representation of $\nu_0^\star$ gives
\[
\begin{aligned}
\int_{\mathcal E_0}g_H(\zz)\,\nu_0^\star(d\zz)
&=\int_S\int_0^\infty
g_H(u\boldsymbol\theta)
\gamma u^{-\gamma-1}\,du\,
H_0^\star(d\boldsymbol\theta)=\frac{H_0^\star(S)}{c}
\int_0^\infty\int_S
g(u\pphi)\,H(d\pphi)
\gamma u^{-\gamma-1}\,du\\
&=\int_S\int_0^\infty
g(u\pphi)\gamma u^{-\gamma-1}\,du\,H(d\pphi),
\end{aligned}
\]
where the last equality follows from $H_0^\star(S)=c$
and Fubini's theorem. Hence, by the same test-function
characterization,
\[
r^\gamma Q_H(r\,\cdot)\xrightarrow{\mv M_0}\nu_H,
\qquad
\nu_H(du,d\pphi)
=\gamma u^{-\gamma-1}\,du\,H(d\pphi).
\]
Finally,
\[
\inf_{\xx\in\mathcal X}\nu_H(A_{\xx})
=
\inf_{\xx\in\mathcal X}
\int_S(\xx^\intercal\pphi)_+^\gamma H(d\pphi)>0
\]
by hypothesis, establishing $Q_H\in\HT(\gamma,c)$.
\qed 

\noindent\textbf{Proof of Lemma~\ref{lem:uniform_dro_objective_bdd}.}
Fix $Q\in\HT(\gamma,c)$ and a positive sequence
$r_\beta\to0$. Write $S:=\sphere\cap\mathcal E$ and let $u_0:=\inf\{u\geq0:Q(R>u)\leq\beta_0\}$.

\smallskip
\noindent\textbf{(i) Convergence of the angular measure.}
Define $H_{\beta_0}(d\pphi)
:=u_0^\gamma Q(R>u_0)Q_{\Pphi,\beta_0}(d\pphi)$.
For any $H^\star$-continuity set $D\subseteq S$,
Assumption~\ref{assume:HT} gives
$H_{\beta_0}(D)
=u_0^\gamma Q(R>u_0,\Pphi\in D)
\longrightarrow
\nu^\star\{\zz:\|\zz\|>1,\,
\zz/\|\zz\|\in D\}
=H^\star(D)$,
since $u_0\to\infty$ and the limiting radial measure
is atomless. Thus,
$H_{\beta_0}\xrightarrow{\mathrm w}H^\star$. Define
\begin{equation}\label{eq:intermediate_angular_function}
w_\beta(\xx)
:=
\left(
\int_S(\xx^\intercal\pphi)_+^\gamma
H_{\beta_0}(d\pphi)
\right)^{1/\gamma}.
\end{equation}
For any sequences $\beta_n\downarrow0$ and
$\xx_n\to\xx$ in $\mathcal X$, continuity of
$(\xx,\pphi)\mapsto(\xx^\intercal\pphi)_+^\gamma$
on the compact set $\mathcal X\times S$ gives
$\sup_{\pphi\in S}
|(\xx_n^\intercal\pphi)_+^\gamma
-(\xx^\intercal\pphi)_+^\gamma|\longrightarrow0$.
Together with weak convergence of the angular measures
and $H_{\beta_0}(S)\to c$, this yields
$w_{\beta_n}(\xx_n)\to w^\star(\xx)$.
By compactness of $\mathcal X$ and
\citet[Theorem~7.14]{RockafellarWets1998},
\begin{equation}\label{eq:uniform_angular_convergence}
\sup_{\xx\in\mathcal X}
|w_\beta(\xx)-w^\star(\xx)|
\longrightarrow0.
\end{equation}

\smallskip
\noindent\textbf{(ii) Tail risk under the spliced law.}
Let $M:=\sup_{\xx\in\mathcal X}\|\xx\|$.
For $z>Mu_0$, the body of $Q_\beta$ contributes
no mass to $\{\xx^\intercal\xxi>z\}$. Moreover,
whenever $\xx^\intercal\pphi>0$,
$z/(\xx^\intercal\pphi)\geq z/M>u_0$.
Thus, by~\eqref{eqn:nominal_mv_corrected},
\[
\begin{aligned}
Q_\beta(\xx^\intercal\xxi>z)
&=Q(R>u_0)
\int_S\int_{u_0}^\infty
\mv{1}\{\rho\xx^\intercal\pphi>z\}
\gamma u_0^\gamma\rho^{-\gamma-1}\,d\rho\,
Q_{\Pphi,\beta_0}(d\pphi)\\
&=Q(R>u_0)
\int_{\{\pphi\in S:\xx^\intercal\pphi>0\}}
\int_{z/(\xx^\intercal\pphi)}^\infty
\gamma u_0^\gamma\rho^{-\gamma-1}\,d\rho\,
Q_{\Pphi,\beta_0}(d\pphi)\\
&=Q(R>u_0)
\int_S
\left(\frac{u_0(\xx^\intercal\pphi)_+}{z}\right)^\gamma
Q_{\Pphi,\beta_0}(d\pphi)\\
&=z^{-\gamma}w_\beta(\xx)^\gamma,
\end{aligned}
\]
where the last equality follows from
\eqref{eq:intermediate_angular_function}. 
Since $Q(R>r)\sim cr^{-\gamma}$, inversion of the
radial tail gives $\beta_0u_0^\gamma\to c$.
Indeed, for every $\varepsilon\in(0,1)$, the definition
of $u_0$ gives
$Q(R>u_0)\leq\beta_0
<Q(R>(1-\varepsilon)u_0)$.
Multiplying by $u_0^\gamma$ and letting first
$\beta\downarrow0$ and then $\varepsilon\downarrow0$
establishes the claim. Hence, by
\eqref{eq:intermediate_tail_level},
$\beta u_0^\gamma
=(\beta/\beta_0)\beta_0u_0^\gamma
\longrightarrow0$.
Moreover, \eqref{eq:uniform_angular_convergence} and
\eqref{eq:uniform_tail_nondegeneracy} imply
$\inf_{\xx\in\mathcal X}w_\beta(\xx)
\longrightarrow
\inf_{\xx\in\mathcal X}w^\star(\xx)>0$.
Consequently, for all sufficiently small $\beta$,
$(\beta t)^{-1/\gamma}w_\beta(\xx)>Mu_0$ for all
$\xx\in\mathcal X, t\in(0,1]$. Inverting the Pareto
tail on this range gives
$\operatorname{VaR}_{1-\beta t}(\xx,Q_\beta)
=(\beta t)^{-1/\gamma}w_\beta(\xx)$.
Integrating against $b(t)$ in~\eqref{eqn:drm_tails}
therefore yields
\begin{equation}\label{eq:exact_spliced_risk}
\beta^{1/\gamma}\DRM(\xx,Q_\beta)
=K_{\gamma,b}w_\beta(\xx),
\qquad \xx\in\mathcal X.
\end{equation}

\smallskip
\noindent\textbf{(iii) Uniform convergence of the robust objective.}
By Lemma~\ref{lem:wc_risk_under_wass} and
\eqref{eq:exact_spliced_risk},
\[
\begin{aligned}
&\sup_{0\leq\delta\leq r_\beta\beta^{1/p-1/\gamma}}
\sup_{\xx\in\mathcal X}
\left|
\beta^{1/\gamma}
\DRM(\xx,\mathcal P_\delta(Q_\beta))
-K_{\gamma,b}w^\star(\xx)
\right|\leq
K_{\gamma,b}\sup_{\xx\in\mathcal X}
|w_\beta(\xx)-w^\star(\xx)|
+r_\beta\|b\|_q M
\longrightarrow0,
\end{aligned}
\]
where the convergence follows from
\eqref{eq:uniform_angular_convergence} and $r_\beta\to0$.
\qed 

\noindent\textbf{Proof of Lemma~\ref{lem:second_order_expansions}.}
Write $S:=\sphere\cap\mathcal E$ and define
$\widetilde H_r(D):=r^\gamma Q(R>r,\Pphi\in D)$ and
$\Delta_r:=(\mu_r-\nu^\star)/a_2(r)$
for Borel $D\subseteq S$ and sufficiently large $r$.

\smallskip
\noindent\textbf{(i) Expansion under the EVT-DRO formulation.}
For every fixed $a>0$, the scaling of $\mu_r$ and
homogeneity of $\nu^\star$ give
$\Delta_r^\pm(a\,\cdot)
=a^{-\gamma}[a_2(ar)/a_2(r)]\Delta_{ar}^\pm(\cdot)$,
since dilation is a Borel isomorphism and the multiplier
is eventually positive. For every bounded continuous
function $f$ vanishing on a neighborhood of the origin,
$f(\cdot/a)$ is also such a function. Passing to the
limit against these test functions and using
\eqref{eq:second_order_mrv} and regular variation of
$a_2$ therefore gives
$(\chi^\star)^\pm(a\,\cdot)
=a^{\rho-\gamma}(\chi^\star)^\pm(\cdot)$.
Thus, $|\chi^\star|$ has the same homogeneity and
assigns zero mass to every sphere centered at the
origin. Otherwise, a fixed annulus would contain
infinitely many disjoint spheres with masses bounded
away from zero.

For Borel $D\subseteq S$, let
$V_D:=\{\zz\in\mathcal E_0:\|\zz\|>1,\,
\zz/\|\zz\|\in D\}$ and define the finite positive
angular measures $J_r^\pm(D):=\Delta_r^\pm(V_D)$
and $J^\pm(D):=(\chi^\star)^\pm(V_D)$.
For each sign and every $J^\pm$-continuity set $D$,
the inclusion
$\partial V_D\subseteq\{\zz:\|\zz\|=1\}\cup V_{\partial D}$
gives $(\chi^\star)^\pm(\partial V_D)=0$.
Hence, by~\eqref{eq:second_order_mrv},
$J_r^\pm\xrightarrow{\mathrm w}J^\pm$.
Since $\nu^\star(V_D)=H^\star(D)$, subtracting
the two limits gives
\begin{equation}\label{eq:second_order_angular_convergence}
\frac{\widetilde H_r-H^\star}{a_2(r)}
=J_r^+-J_r^-
\xrightarrow{\mathrm w}J^+-J^-=H_2.
\end{equation}
Moreover, since $J_r^\pm(S)\to J^\pm(S)<\infty$,
\begin{equation}\label{eq:angular_tv_bound}
\|\widetilde H_r-H^\star\|_{\mathrm{TV}}
\leq a_2(r)\bigl[J_r^+(S)+J_r^-(S)\bigr]
=O(a_2(r)).
\end{equation}

Write $k_{\xx}(\pphi):=(\xx^\intercal\pphi)_+^\gamma$
and $L_r:=(\widetilde H_r-H^\star)/a_2(r)$.
For any sequences $r_n\to\infty$ and $\xx_n\to\xx$
in $\mathcal X$,
\[
\left|\int_S k_{\xx_n}\,dL_{r_n}
-\int_S k_{\xx}\,dH_2\right|
\leq
\|k_{\xx_n}-k_{\xx}\|_\infty
\|L_{r_n}\|_{\mathrm{TV}}
+\left|\int_S k_{\xx}\,d(L_{r_n}-H_2)\right|
\longrightarrow0,
\]
where the first term vanishes by joint continuity
of $(\xx,\pphi)\mapsto k_{\xx}(\pphi)$ on the compact
set $\mathcal X\times S$ and~\eqref{eq:angular_tv_bound},
and the second by~\eqref{eq:second_order_angular_convergence}.
By compactness of $\mathcal X$ and
\citet[Theorem~7.14]{RockafellarWets1998},
the convergence is uniform over $\mathcal X$.
Taking $r=u_\beta$ therefore yields
\begin{equation}\label{eq:evt_nominal_tail_expansion}
m_\beta(\xx):=\int_S k_{\xx}\,d\widetilde H_{u_\beta}
=[w^\star(\xx)]^\gamma
+t_\beta\int_S k_{\xx}\,dH_2+o(t_\beta),
\end{equation}
uniformly over $\mathcal X$.

Since $\widetilde H_{u_\beta}$ coincides with
$H_{\beta_0}$ in the proof of
Lemma~\ref{lem:uniform_dro_objective_bdd},
\eqref{eq:exact_spliced_risk} gives
$\beta^{1/\gamma}\DRM(\xx,Q_\beta)
=K_{\gamma,b}m_\beta(\xx)^{1/\gamma}$
for all sufficiently small $\beta$.
As $w^\star$ is bounded above and away from zero
on $\mathcal X$, Taylor expansion of
$z\mapsto z^{1/\gamma}$ at $[w^\star(\xx)]^\gamma$
in~\eqref{eq:evt_nominal_tail_expansion} gives
$\beta^{1/\gamma}\DRM(\xx,Q_\beta)
=w_0(\xx)+t_\beta B(\xx)+o(t_\beta)$
uniformly over $\mathcal X$, with $B$ as defined
in~\eqref{eq:angular_risk_direction}.
By~\eqref{eqn:wc_risk_under_wass}, the normalized
Wasserstein premium is
$s_\beta\|b\|_q\|\xx\|
=t_\beta\lambda\|b\|_q\|\xx\|+o(t_\beta)$
uniformly over $\mathcal X$, since
$s_\beta/t_\beta\to\lambda$ and $\mathcal X$ is compact.
Adding the two expansions
proves~\eqref{eq:uniform_dro_perturbation}.

\smallskip
\noindent\textbf{(ii) Expansion under the true law.}
Write $m(\xx):=[w^\star(\xx)]^\gamma$,
$T_\beta:=\beta^{-1/\gamma}$ and
$d_0:=(\sup_{\xx\in\mathcal X}\|\xx\|)^{-1}>0$.
By Cauchy--Schwarz,
$A_{\xx}\subseteq\{\zz:\|\zz\|>d_0\}$
for every $\xx\in\mathcal X$.
Since $|\chi^\star|$ assigns zero mass to the sphere
of radius $d_0$, summing the two convergences
in~\eqref{eq:second_order_mrv} gives
$|\Delta_r|(\{\zz:\|\zz\|>d_0\})
\to|\chi^\star|(\{\zz:\|\zz\|>d_0\})<\infty$.
Consequently,
\begin{equation}\label{eq:uniform_second_order_tail_bound}
\begin{aligned}
\sup_{\xx\in\mathcal X}
\left|r^\gamma Q(\xx^\intercal\xxi>r)-m(\xx)\right|
&=a_2(r)\sup_{\xx\in\mathcal X}|\Delta_r(A_{\xx})|\\
&\leq a_2(r)|\Delta_r|(\{\zz:\|\zz\|>d_0\})
=O(a_2(r)).
\end{aligned}
\end{equation}

Let $m_*:=\inf_{\xx\in\mathcal X}m(\xx)>0$ and
$a:=(m_*/2)^{1/\gamma}$. Since $\rho<0$, Potter's
bounds give
$\sup_{r\geq aT_\beta}a_2(r)=O(a_2(T_\beta))$.
Thus, by~\eqref{eq:uniform_second_order_tail_bound},
there exists $C_0>0$ such that
$|r^\gamma Q(\xx^\intercal\xxi>r)-m(\xx)|
\leq C_0a_2(T_\beta)$ uniformly over
$r\geq aT_\beta$ and $\xx\in\mathcal X$ for all
sufficiently small $\beta$.

Fix $C>C_0$ and take $\beta$ sufficiently small that
$Ca_2(T_\beta)\leq m_*/2$.
For every $\xx\in\mathcal X$ and $t\in(0,1]$,
both thresholds
$y_\pm:=(\beta t)^{-1/\gamma}
[m(\xx)\pm Ca_2(T_\beta)]^{1/\gamma}$
are at least $aT_\beta$. Hence,
\[
\begin{aligned}
y_-^\gamma Q(\xx^\intercal\xxi>y_-)
&\geq m(\xx)-C_0a_2(T_\beta)
>\beta t\,y_-^\gamma,\\
y_+^\gamma Q(\xx^\intercal\xxi>y_+)
&\leq m(\xx)+C_0a_2(T_\beta)
<\beta t\,y_+^\gamma.
\end{aligned}
\]
By~\eqref{eqn:VaR},
$y_-\leq\operatorname{VaR}_{1-\beta t}(\xx,Q)
\leq y_+$.
The mean value theorem applied to
$z\mapsto z^{1/\gamma}$ on $[m_*/2,\infty)$
therefore yields
$(\beta t)^{1/\gamma}
\operatorname{VaR}_{1-\beta t}(\xx,Q)
=w^\star(\xx)+O(a_2(T_\beta))$
uniformly over $\xx\in\mathcal X$ and $t\in(0,1]$.
Integrating against $t^{-1/\gamma}b(t)$ and using
$K_{\gamma,b}<\infty$ gives
\begin{equation}\label{eq:population_risk_rate}
\sup_{\xx\in\mathcal X}
\left|\beta^{1/\gamma}\DRM(\xx,Q)-w_0(\xx)\right|
=O(a_2(T_\beta)).
\end{equation}
Finally, $u_\beta\sim c^{1/\gamma}\beta^{-\tau/\gamma}$
with $\tau<1$, so $T_\beta/u_\beta\to\infty$.
For any $\varepsilon\in(0,-\rho)$, Potter's bounds give
$a_2(T_\beta)/a_2(u_\beta)
=O((T_\beta/u_\beta)^{\rho+\varepsilon})\to0$.
Since $t_\beta=a_2(u_\beta)$, this
proves~\eqref{eq:uniform_true_perturbation}.
\qed

\noindent\textbf{Proof of Lemma~\ref{lem:Taylor_remainder}.}
Write $r:=\beta^{-1/\gamma}$ and
$w(\xx):=w^\star(\xx;\nu_Q^\star)$.
By compactness of $\mathcal X$ and
\eqref{eq:uniform_tail_nondegeneracy}, choose a bounded
convex neighborhood $U$ of $\mathcal X$ on whose closure
$w$ is bounded away from zero. We show that both remainders
have Lipschitz constants $o(t_\beta)$ on $\mathcal X$.

\medskip
\noindent\textbf{EVT-DRO remainder.}
Since $\gamma>1$, the angular integrand
$(\xx^\intercal\pphi)_+^\gamma$ and its gradient
$\gamma(\xx^\intercal\pphi)_+^{\gamma-1}\pphi$
are jointly continuous on $\overline U\times S$.
The uniform convergence argument in the proof of
Lemma~\ref{lem:second_order_expansions} therefore applies
to both the integrand and its gradient, componentwise.
Since $m_\beta$ and $w^\gamma$ are uniformly bounded
away from zero on $\overline U$ for sufficiently small
$\beta$, applying Taylor's theorem to
$z\mapsto z^{1/\gamma}$ and its derivative gives
\[
\sup_{\xx\in\overline U}
\left\|
\nabla\left(K_{\gamma,b}m_\beta^{1/\gamma}
-w_0-t_\beta B\right)(\xx)
\right\|=o(t_\beta).
\]
By the mean value theorem and convexity of $U$,
the function inside the gradient therefore has
Lipschitz constant $o(t_\beta)$ on $\mathcal X$. Moreover, by~\eqref{eq:exact_spliced_risk} and
\eqref{eqn:wc_risk_under_wass},
\[
R_{\beta,\mathrm{DRO}}
=K_{\gamma,b}m_\beta^{1/\gamma}-w_0-t_\beta B
+(s_\beta-t_\beta\lambda)\|b\|_q\|\cdot\|.
\]
Since the Euclidean norm is $1$-Lipschitz and
$s_\beta-t_\beta\lambda=o(t_\beta)$, it follows that
$\operatorname{Lip}_{\mathcal X}(R_{\beta,\mathrm{DRO}})
=o(t_\beta)$. 

\medskip
\noindent\textbf{True-risk remainder.}
Recall that $\Delta_r=(\mu_r-\nu_Q^\star)/a_2(r)$.
For every fixed $d_0>0$, the proof of
Lemma~\ref{lem:second_order_expansions} establishes that
$|\Delta_u|(\{\|\zz\|>d_0\})=O(1)$ as $u\to\infty$.
Consequently, by scaling and Potter's bounds, since
$\rho<0$, for all sufficiently large $r$,
\[
|\Delta_r|(\{\|\zz\|>d_0s\})
=s^{-\gamma}\frac{a_2(rs)}{a_2(r)}
|\Delta_{rs}|(\{\|\zz\|>d_0\})
\leq Cs^{-\gamma},
\qquad s\geq1/2.
\]
Since $\gamma>p$ implies $1+\gamma/q<\gamma$,
tail integration gives
\begin{equation}\label{eq:second_order_moment_bound}
\int_{\{\|\zz\|>d_0\}}
\|\zz\|^{1+\gamma/q}\,|\Delta_r|(d\zz)=O(1).
\end{equation}

Write $\bar{\xx}:=\xx/w(\xx)$ and
$P_{\beta,\xx}(s):=\mu_r\{\zz:\bar{\xx}^\intercal\zz>s\}$.
Since $w$ is continuously differentiable and bounded
away from zero on $\overline U$, the map
$\xx\mapsto\bar{\xx}$ is bounded and Lipschitz on
$\mathcal X$. Let $L:=\sup_{\xx\in\mathcal X}\|\bar{\xx}\|$.
By homogeneity of $\nu_Q^\star$,
\[
P_{\beta,\xx}(s)
=s^{-\gamma}
+a_2(r)\Delta_r\{\zz:\bar{\xx}^\intercal\zz>s\}.
\]
Since $\{\zz:\bar{\xx}^\intercal\zz>s\}
\subseteq\{\zz:\|\zz\|>s/L\}$, the preceding radial
bound gives $P_{\beta,\xx}(s)=s^{-\gamma}(1+O(a_2(r)))$
uniformly over $\xx\in\mathcal X$ and $s\geq1/2$.

By the definition of Value-at-Risk, right-continuity
of the survival function and $r^\gamma=\beta^{-1}$,
\begin{equation}\label{eqn:VaR_equiv}
    \frac{\operatorname{VaR}_{1-\beta t}(\xx,Q)}
     {r\,w(\xx)}>s
\quad\Longleftrightarrow\quad
Q(\xx^\intercal\xxi>r\,w(\xx)s)>\beta t
\quad\Longleftrightarrow\quad
P_{\beta,\xx}(s)>t.
\end{equation}
Since $P_{\beta,\xx}(1/2)\to2^\gamma>1$ uniformly over
$\mathcal X$, the normalized quantile on the left
exceeds $1/2$ for every $t\in(0,1]$ and all sufficiently
small $\beta$. Recall that for any $a>1/2$, one has $a = 1/2+ \int_{1/2}^\infty \mv{1}\{a>s\} ds$. Setting $a=\frac{\operatorname{VaR}_{1-\beta t}(\xx,Q)}{r w(\xx)}$ and using the equivalence in \eqref{eqn:VaR_equiv} yields
\[
\frac{\operatorname{VaR}_{1-\beta t}(\xx,Q)}
     {r\,w(\xx)}
=\frac12+\int_{1/2}^\infty
\mv 1\{t<P_{\beta,\xx}(s)\}\,ds,
\]
integrating against $b(t)$ and applying Tonelli's
theorem gives 
\[
\frac{\beta^{1/\gamma}\DRM(\xx,Q)}{w(\xx)}
=\frac12+\int_{1/2}^\infty\int_0^1
b(t)\mv 1\{t<P_{\beta,\xx}(s)\}\,dt\,ds.
\]

Since $w_0(\xx)/w(\xx)=K_{\gamma,b}$, subtracting the
corresponding expressions for $\xx$ and $\yy$ leaves
only the difference of the two integrals. For fixed $s$,
the indicators differ only for $t\in(0,1)$ lying between
$P_{\beta,\xx}(s)$ and $P_{\beta,\yy}(s)$. Since both
are bounded below by $s^{-\gamma}/2$ for sufficiently
small $\beta$, monotonicity of $b$ gives
$b(t)\leq\|b\|_qt^{-1/q}\leq Cs^{\gamma/q}$
on this interval. Bounding its length by
$|P_{\beta,\xx}(s)-P_{\beta,\yy}(s)|$ therefore yields
\[
\left|
\frac{R_{\beta,\mathrm{true}}(\xx)}{w(\xx)}
-\frac{R_{\beta,\mathrm{true}}(\yy)}{w(\yy)}
\right|
\leq C\int_{1/2}^\infty s^{\gamma/q}
|P_{\beta,\xx}(s)-P_{\beta,\yy}(s)|\,ds.
\]

The common limiting tail $s^{-\gamma}$ cancels in the
difference above. Consequently, by the definition of
the total variation measure,
\[
\begin{aligned}
|P_{\beta,\xx}(s)-P_{\beta,\yy}(s)|&=a_2(r)\left|
\int_{\mathcal E_0}
\left[
\mv 1\{\bar{\xx}^\intercal\zz>s\}
-\mv 1\{\bar{\yy}^\intercal\zz>s\}
\right]\Delta_r(d\zz)
\right|\\
&\leq a_2(r)\int_{\mathcal E_0}
\left|
\mv 1\{\bar{\xx}^\intercal\zz>s\}
-\mv 1\{\bar{\yy}^\intercal\zz>s\}
\right|\,|\Delta_r|(d\zz).
\end{aligned}
\] 
For fixed $\zz$, the indicators differ over an interval
of length at most
$\|\bar{\xx}-\bar{\yy}\|\|\zz\|
\leq C\|\xx-\yy\|\|\zz\|$,
with upper endpoint at most $L\|\zz\|$.
Since $s\geq1/2$, this interval contributes only when
$\|\zz\|>d_0:=1/(2L)$. Applying Tonelli's theorem,
integrating over $s$ first and using
\eqref{eq:second_order_moment_bound} gives
\[
\begin{aligned}
\left|
\frac{R_{\beta,\mathrm{true}}(\xx)}{w(\xx)}
-\frac{R_{\beta,\mathrm{true}}(\yy)}{w(\yy)}
\right|
&\leq Ca_2(r)\|\xx-\yy\|
\int_{\{\|\zz\|>d_0\}}
\|\zz\|^{1+\gamma/q}\,|\Delta_r|(d\zz)\\
&\leq Ca_2(r)\|\xx-\yy\|.
\end{aligned}
\]
Moreover, by~\eqref{eq:population_risk_rate},
$\sup_{\xx\in\mathcal X}
|R_{\beta,\mathrm{true}}(\xx)/w(\xx)|=O(a_2(r))$.
Since $w$ is bounded and Lipschitz on $\mathcal X$,
the product rule for Lipschitz constants gives
$\operatorname{Lip}_{\mathcal X}(R_{\beta,\mathrm{true}})
=O(a_2(r))=o(t_\beta)$.

Finally, for either remainder, the supremum in
\eqref{eq:local_remainder_control} is bounded by
$Mt_\beta\operatorname{Lip}_{\mathcal X}(R_{\beta,j})
=o(t_\beta^2)$.
\qed

\noindent\textbf{Proof of Lemma~\ref{lem:sol_disp_bdd}.}
Since $\xx^\star$ minimizes $w_0$ over the convex set
$\mathcal X$, first-order optimality gives
$\nabla w_0(\xx^\star)^\intercal(\xx-\xx^\star)\geq0$
for every $\xx\in\mathcal X$.
Moreover, by positive definiteness of
$\nabla^2w_0(\xx^\star)$ on
$\operatorname{span}(\mathcal X-\mathcal X)$,
there exists $c_0>0$ such that
$\hh^\intercal\nabla^2w_0(\xx^\star)\hh
\geq4c_0\|\hh\|^2$
for every $\hh$ in this subspace.
Since $\xx-\xx^\star$ belongs to this subspace for
every $\xx\in\mathcal X$, Taylor expansion of $w_0$
at $\xx^\star$ gives a neighborhood $U$ of $\xx^\star$
such that
\begin{equation}\label{eq:local_quadratic_growth}
w_0(\xx)-w_0(\xx^\star)
\geq c_0\|\xx-\xx^\star\|^2,
\qquad \xx\in U\cap\mathcal X.
\end{equation}

Since $s_\beta/t_\beta\to\lambda<\infty$ and
$t_\beta\to0$, we have $s_\beta\to0$.
Together with $\mathcal X^\star=\{\xx^\star\}$,
\eqref{eqn:uniform_radius} in
Theorem~\ref{thm:HT_vanishing_error} therefore ensures
that all population and EVT-DRO minimizers lie in $U$
for sufficiently small $\beta$. Write either normalized objective as $w_0+e_\beta$
and let $\xx_\beta$ be any of its minimizers.
By~\eqref{eq:local_quadratic_growth} and optimality
of $\xx_\beta$,
\[
\begin{aligned}
c_0\|\xx_\beta-\xx^\star\|^2&\leq w_0(\xx_\beta)-w_0(\xx^\star)\leq e_\beta(\xx^\star)-e_\beta(\xx_\beta)\leq\operatorname{Lip}_{\mathcal X}(e_\beta)
\|\xx_\beta-\xx^\star\|.
\end{aligned}
\]
Consequently,
$\|\xx_\beta-\xx^\star\|
\leq c_0^{-1}\operatorname{Lip}_{\mathcal X}(e_\beta)$,
with the inequality holding trivially when
$\xx_\beta=\xx^\star$.

For the population objective,
$e_\beta=R_{\beta,\mathrm{true}}$, so
Lemma~\ref{lem:Taylor_remainder} gives
$\operatorname{Lip}_{\mathcal X}(e_\beta)=o(t_\beta)$.
For the EVT-DRO objective,
$e_\beta=t_\beta G_\lambda+R_{\beta,\mathrm{DRO}}$.
Since $G_\lambda$ is continuously differentiable on
a neighborhood of the compact convex set $\mathcal X$,
it is Lipschitz on $\mathcal X$. Hence, by
Lemma~\ref{lem:Taylor_remainder},
\[
\operatorname{Lip}_{\mathcal X}(e_\beta)
\leq t_\beta\operatorname{Lip}_{\mathcal X}(G_\lambda)
+o(t_\beta)
=O(t_\beta).
\]
Both bounds are independent of the choice of minimizer,
proving the assertion. \qed

\noindent\textbf{Proof of
Lemma~\ref{lem:uniform_empirical_dro_objective}.}
Write $S:=\sphere\cap\mathcal E$, $k:=k_n(s)$ and
$\mathcal K_n:=\{k_n(s):s\in[\delta_0,1-\delta_0]\}$.
All parameter suprema are over $\Theta_{\delta_0,M}$
or its corresponding projections.

\smallskip
\noindent\textbf{Step 1. Uniform convergence of fitted
tail quantities.}
Since $Q(R>v)\sim cv^{-\gamma}$,
\citet[Lemma~5.3]{deo2025design} gives
$\sup_s|\hat\gamma_n(s)-\gamma|\to0$ almost surely.
By the strong law, the fraction of radii exceeding each
positive integer $j$ converges almost surely to $Q(R>j)>0$.
Since $\max\mathcal K_n=o(n)$, it follows that
$\inf_s\hat u_n(s)\to\infty$ almost surely.

Let $\mathcal D$ be a countable dense subset of
$\mathcal X$ and write
$\psi_{\xx,a}(\pphi):=(\xx^\intercal\pphi)_+^a$.
For $\psi\in\{1\}\cup\{\psi_{\yy,\gamma}:\yy\in\mathcal D\}$
and $k\in\mathcal K_n$, set
$v_{n,k}:=(cn/k)^{1/\gamma}$ and
$T_{n,k}(\psi):=k^{-1}\sum_{i:R_i>v_{n,k}}\psi(\Pphi_i)$,
where $\Pphi_i:=\xxi_i/R_i$ for $R_i>0$.
By Assumption~\ref{assume:HT} and the polar representation,
$v^\gamma\mathbb E_Q[\psi(\Pphi)\mathbf1_{\{R>v\}}]
\to\int_S\psi\,dH^\star$.
Since $n/k=v_{n,k}^\gamma/c$ and
$\min_{k\in\mathcal K_n}v_{n,k}\to\infty$, we obtain
$\mathbb E T_{n,k}(\psi)\to c^{-1}\int_S\psi\,dH^\star$
uniformly in $k$.

The summands in $kT_{n,k}(\psi)$ are bounded and their
variances sum to $O(k)$ uniformly in $k$, since
$Q(R>v_{n,k})=O(k/n)$. As
$\min\mathcal K_n\geq n^{\delta_0}/2$ for large $n$,
Bernstein's inequality and a union bound give,
for every $\eta>0$ and some $C_{\eta,\psi}>0$,
\[
\mathbb P\left(\max_{k\in\mathcal K_n}
|T_{n,k}(\psi)-\mathbb E T_{n,k}(\psi)|>\eta\right)
\leq 2n\exp(-C_{\eta,\psi}n^{\delta_0}).
\]
By summability, Borel--Cantelli and countability of
$\mathcal D$, there exists an event $\Omega_0$ of
probability one on which
$T_{n,k}(\psi)\to c^{-1}\int_S\psi\,dH^\star$
uniformly in $k$ for every such $\psi$, and on which
$\sup_s|\hat\gamma_n(s)-\gamma|\to0$ and
$\inf_s\hat u_n(s)\to\infty$.
Fix $\omega\in\Omega_0$ for the remainder of the proof. The strict exceedances of $v_{n,k}$ occupy the first
$kT_{n,k}(1)$ ranks, even in the presence of ties.
Hence,
\[
\left|\frac1k\sum_{i=1}^k\psi(\Pphi_{(i)})
-T_{n,k}(\psi)\right|
\leq\|\psi\|_\infty|T_{n,k}(1)-1|
\longrightarrow0
\]
uniformly in $k$, since $H^\star(S)=c$.

Fix $p<\gamma_-<\gamma<\gamma_+$. By uniform consistency
of the Hill estimator, almost surely, for all sufficiently
large $n$, $\hat\gamma_n(s)\in[\gamma_-,\gamma_+]$
for every $s$. Hence, the fallback convention following
\eqref{eqn:Q_hat} is eventually inactive uniformly over $s$.
Define
$\hat m_{n,s}(\xx):=k^{-1}\sum_{i=1}^k
\psi_{\xx,\hat\gamma_n(s)}(\Pphi_{(i)})$
and $m(\xx):=c^{-1}\int_S\psi_{\xx,\gamma}\,dH^\star$.
By joint uniform continuity of
$(\xx,\phi,a)\mapsto\psi_{\xx,a}(\phi)$ on
$\mathcal X\times S\times[\gamma_-,\gamma_+]$,
replacing $\hat\gamma_n(s)$ by $\gamma$ in the empirical
average changes it by $o(1)$ uniformly over $s$ and $\xx$.
Consequently, $\sup_s|\hat m_{n,s}(\yy)-m(\yy)|\to0$
for every $\yy\in\mathcal D$.

The same uniform continuity and compactness of
$\mathcal X$ give, for each $\eta>0$, a finite set
$F_\eta\subset\mathcal D$ such that every
$\xx\in\mathcal X$ admits $\yy\in F_\eta$ with
$\sup_{a\in[\gamma_-,\gamma_+]}
\|\psi_{\xx,a}-\psi_{\yy,a}\|_\infty\leq\eta$.
Consequently, for all sufficiently large $n$,
\[
\sup_s\sup_{\xx\in\mathcal X}
|\hat m_{n,s}(\xx)-m(\xx)|
\leq 2\eta+\max_{\yy\in F_\eta}
\sup_s|\hat m_{n,s}(\yy)-m(\yy)|.
\]
Taking the limsup and then letting $\eta\downarrow0$
yields
\begin{equation}\label{eq:uniform_empirical_angular_moment}
\sup_s\sup_{\xx\in\mathcal X}
|\hat m_{n,s}(\xx)-m(\xx)|\longrightarrow0.
\end{equation}
Since $cm(\xx)=\nu_Q^\star(A_{\xx})$,
\eqref{eq:uniform_tail_nondegeneracy} ensures that
$\hat m_{n,s}(\xx)$ is uniformly bounded away from zero
for all sufficiently large $n$.

\smallskip
\noindent\textbf{Step 2. Uniform convergence of the
scaled objective.}
Write $\beta=\beta_n(r)$, $\hat u=\hat u_n(s)$,
$\hat\gamma=\hat\gamma_n(s)$ and $D_n=D_n(r,s)$.
For $y>\hat u\|\xx\|$, integrating~\eqref{eqn:Q_hat} gives
\[
\hat Q_n(s)(\xx^\intercal\xxi>y)
=\frac{k}{n}\left(\frac{\hat u}{y}\right)^{\hat\gamma}
\hat m_{n,s}(\xx).
\]
Since $k/(n\beta)\geq n^{\delta_0}/(2c_0)$, Step~1 and
compactness of $\mathcal X$ imply
$D_n\hat m_{n,s}(\xx)^{1/\hat\gamma}>\hat u\|\xx\|$
uniformly for large $n$. Inverting this tail and
integrating against $b$ as in~\eqref{eq:exact_spliced_risk}
gives $\DRM(\xx,\hat Q_n(s))
=D_nK_{\hat\gamma,b}\hat m_{n,s}(\xx)^{1/\hat\gamma}$.
By Lemma~\ref{lem:wc_risk_under_wass} and
\eqref{eq:consistency_parameters},
\[
\hat g_{n,\theta}(\xx)
=c^{1/\gamma}K_{\hat\gamma,b}
\hat m_{n,s}(\xx)^{1/\hat\gamma}
+\frac{c^{1/\gamma}\|b\|_q\|\xx\|}{\hat u}
\left(\frac{\beta^{1-\alpha}}{k/n}\right)^{1/\hat\gamma}.
\]
Since $\gamma_->p$, H\"older's inequality gives
$t^{-1/\gamma_-}b(t)\in L^1(0,1)$.
Dominated convergence therefore gives continuity of
$a\mapsto K_{a,b}$ on $[\gamma_-,\gamma_+]$.
By uniform Hill consistency and
\eqref{eq:uniform_empirical_angular_moment}, the first
term converges uniformly to
$K_{\gamma,b}(cm(\xx))^{1/\gamma}=w_0(\xx)$.

Finally, $r(1-\alpha)\geq1-\delta_0\geq s$ implies
$\beta^{1-\alpha}/(k/n)\leq
2c_0^{1-\alpha}n^{s-r(1-\alpha)}=O(1)$ uniformly.
The second term thus vanishes uniformly by compactness
of $\mathcal X$ and $\inf_s\hat u_n(s)\to\infty$.
This proves~\eqref{eq:uniform_empirical_dro_objective}
on $\Omega_0$. \qed

\noindent\textbf{Proof of Lemma~\ref{lem:hill_clt}.}
Set $d_n:=|a_2(u_n)|$. Since $k/n\sim\beta_0(n)$,
regular variation and~\eqref{eq:undersmoothing}
give $\sqrt{k}d_n\to0$. Recall from the proof of
Lemma~\ref{lem:second_order_expansions} that
$\|\widetilde H_u-H^\star\|_{\mathrm{TV}}=O(|a_2(u)|)$.
Since $\widetilde H_u(S)=u^\gamma Q(R>u)$,
Potter's bounds and $\rho<0$ give, for every
fixed $a>0$,
\[
\sup_{u\geq au_n}|u^\gamma Q(R>u)-c|=O(d_n).
\]
Let $U(t):=\inf\{y:Q(R>y)\leq1/t\}$.
For $t\geq n/(2k)$, both thresholds
$[t(c\pm Cd_n)]^h$ exceed $2^{-h-1}u_n$
for large $n$. Choosing $C$ sufficiently large,
the preceding bound gives
\[
[t(c-Cd_n)]^h\leq U(t)\leq[t(c+Cd_n)]^h,
\]
and hence
\begin{equation}\label{eq:uniform_radial_quantile}
\sup_{t\geq n/(2k)}
|\log U(t)-h\log(ct)|=O(d_n).
\end{equation}

Let $V_{1:n}\leq\cdots\leq V_{n:n}$ denote the
order statistics of $n$ independent standard uniforms.
By the quantile representation,
$(R_{(j)})_{j=1}^n\overset{d}{=}
(U(1/V_{j:n}))_{j=1}^n$.
The beta order-statistic moments give
$V_{k+1:n}/(k/n)=1+O_P(k^{-1/2})$.
Thus, with probability tending to one,
$1/V_{j:n}\geq n/(2k)$ for every $j\leq k+1$.
Applying~\eqref{eq:uniform_radial_quantile} gives
\[
\log\frac{R_{(k+1)}}{u_n}
=h\log\frac{k/n}{V_{k+1:n}}+O_P(d_n)
=O_P(k^{-1/2}),
\]
which proves~\eqref{eq:threshold_rate}.

Similarly, substituting~\eqref{eq:uniform_radial_quantile}
into~\eqref{eqn:hat_gamma} gives, for the raw
reciprocal Hill estimator,
\[
\hat h_n^{\rm raw}
=\frac{h}{k}\sum_{j=1}^k
\log\frac{V_{k+1:n}}{V_{j:n}}
+O_P(d_n).
\]
Conditional on $V_{k+1:n}$, the ratios
$V_{j:n}/V_{k+1:n}$, $j\leq k$, have the joint
law of the order statistics of $k$ independent
standard uniforms. The sum of their negative
logarithms therefore has the law of a sum of
$k$ independent standard exponentials.
Since $\sqrt{k}d_n\to0$, the classical CLT gives
\[
\gamma\sqrt{k}(\hat h_n^{\rm raw}-h)
\xrightarrow{d}\mathcal N(0,1).
\]
In particular, $\hat h_n^{\rm raw}\to h\in(0,1/p)$
in probability. Hence, with probability tending to one,
neither the lower bound $p+\varepsilon_n$ nor the fallback
is used. This establishes
\eqref{eq:hill_clt}.\qed

\noindent\textbf{Proof of Lemma~\ref{lem:angular_moment_rate}.}
We first estimate the angular moment at the true exponent
$\gamma$ using all observations above the deterministic
threshold $u_n$. This gives a sum of independent terms.
We then replace these observations by the $k$ largest in norm
and $\gamma$ by $\hat\gamma_n$.

\smallskip
\noindent\textbf{Step 1: Bias at the deterministic threshold.}
For Borel $D\subseteq S$, let
$\widetilde H_u(D)=u^\gamma Q(R>u,\Pphi\in D)$.
Recall from the proof of Lemma~\ref{lem:second_order_expansions}
that $\|\widetilde H_u-H^\star\|_{\mathrm{TV}}=O(|a_2(u)|)$.
Indeed, restricting $(\mu_u-\nu^\star)/a_2(u)$ to
$\{\|\zz\|>1\}$ and mapping $\zz$ to $\zz/\|\zz\|$ gives
$(\widetilde H_u-H^\star)/a_2(u)$. The masses of both Jordan
components on this region are bounded by~\eqref{eq:second_order_mrv},
as seen by integrating a continuous cutoff equal to one there
and zero on $\{\|\zz\|\le1/2\}$. Neither operation increases
total variation.

Let $\mathcal F=\{1\}\cup\{\varphi_{\gamma,\xx}:\xx\in\mathcal X\}$
and, for $g\in\mathcal F$, set
\[
T_n(g)=\frac1k\sum_{i=1}^n g(\Pphi_i)\mathbf 1_{\{R_i>u_n\}}.
\]
Here $\Pphi_i=\xxi_i/R_i$ for $R_i>0$, with an arbitrary fixed
value in $S$ otherwise. Since $u_n^\gamma=cn/k$,
\[
\begin{aligned}
\mathbb E T_n(g)
&=\frac{n}{k u_n^\gamma}\widetilde H_{u_n}g
=\frac1c\widetilde H_{u_n}g,\\
\sup_{g\in\mathcal F}|\mathbb E T_n(g)-Hg|
&\le\frac{\sup_{g\in\mathcal F}\|g\|_\infty}{c}
\|\widetilde H_{u_n}-H^\star\|_{\mathrm{TV}}=O(d_n).
\end{aligned}
\]
Here $\sup_{g\in\mathcal F}\|g\|_\infty<\infty$ by compactness of $\mathcal X$.
Since $u_n/\beta_0(n)^{-h}\to c^h$, regular variation
and~\eqref{eq:undersmoothing} give $\sqrt{k}d_n\to0$.
Taking $g=1$ also gives $Q(R>u_n)\sim k/n$.

\smallskip
\noindent\textbf{Step 2: Sampling error at the deterministic threshold.}
Set $B>\sup_{\xx\in\mathcal X}\|\xx\|$ and let
$\mathcal F_n=\{g(\Pphi)\mathbf 1_{\{R>u_n\}}:g\in\mathcal F\}$.
Since $\gamma>1$, the derivative of $v\mapsto(v_+)^\gamma$
is bounded on $[-B,B]$. Thus, for a sufficiently large constant
$C$ independent of $n$, $F_n=C\mathbf 1_{\{R>u_n\}}$ is an
envelope for $\mathcal F_n$ and
\[
|\varphi_{\gamma,\xx}(\Pphi)-\varphi_{\gamma,\mathbf y}(\Pphi)|
\mathbf 1_{\{R>u_n\}}\le\|\xx-\mathbf y\|F_n.
\]
For any probability measure $P$, an $\varepsilon$-net of
$\mathcal X$ therefore induces an $L^2(P)$-cover of the
portfolio-indexed functions at radius
$\varepsilon\|F_n\|_{L^2(P)}$. Adding the exceedance indicator
covers $\mathcal F_n$. Since $\mathcal X$ is bounded in
$\mathbb R^d$, at most $C_1\varepsilon^{-d}$ functions suffice
for $0<\varepsilon\le1$, uniformly in $P$ and $n$. Hence the
uniform entropy integral is bounded by
$\int_0^1\sqrt{1+\log(C_1\varepsilon^{-d})}\,d\varepsilon<\infty$.
Continuity in $\xx$ permits restriction to a countable dense
subset of $\mathcal X$. The maximal inequality
\citep[Theorem~2.14.1]{van1996weak} now yields
\[
\mathbb E\sup_{g\in\mathcal F}|T_n(g)-\mathbb E T_n(g)|
\le C_2\frac{\sqrt n}{k}\|F_n\|_{L^2(Q)}
=C_2 C\frac{\sqrt{nQ(R>u_n)}}{k}=O(k^{-1/2}).
\]
By Markov's inequality and Step~1,
$\sup_{g\in\mathcal F}|T_n(g)-Hg|=O_P(k^{-1/2})$.

\smallskip
\noindent\textbf{Step 3: Replacing the exceedances by the largest $k$ observations.}
Taking $g=1$ in the preceding bound gives
$|N_n-k|=O_P(\sqrt k)$, where $N_n=kT_n(1)$ counts the
exceedances of $u_n$. These occupy precisely the first $N_n$
positions in decreasing radial order, even if ties occur.
Thus the two sums differ in only $|N_n-k|$ indices, giving
\[
|\widehat H_n g-T_n(g)|
=\frac1k\left|\sum_{i=1}^k g(\Pphi_{(i)})
-\sum_{i=1}^{N_n}g(\Pphi_{(i)})\right|
\le \|g\|_\infty\frac{|N_n-k|}{k}.
\]
It follows that
$\sup_{g\in\mathcal F}|\widehat H_n g-Hg|=O_P(k^{-1/2})$.

\smallskip
\noindent\textbf{Step 4: Estimating the exponent.}
On a valid fit,
\[
\hat m_n(\xx)-m(\xx)
=(\widehat H_n-H)\varphi_{\gamma,\xx}
+\widehat H_n(\varphi_{\hat\gamma_n,\xx}-\varphi_{\gamma,\xx}).
\]
Step~3 bounds the first term uniformly. For the second,
Lemma~\ref{lem:hill_clt} gives $\hat h_n-h=O_P(k^{-1/2})$
for $\hat h_n=1/\hat\gamma_n$. Since $h>0$, inversion yields
$\hat\gamma_n-\gamma=O_P(k^{-1/2})$. For $a$ in a compact
neighborhood of $\gamma$ in $(0,\infty)$, the derivative
$v^a\log v$, extended by zero at $v=0$, is uniformly bounded
over $v\in[0,B]$. The mean value theorem therefore bounds the
second term by $C|\hat\gamma_n-\gamma|$ uniformly over
$\mathcal X$ with probability tending to one. Since the
probability of a valid fit tends to one by Lemma~\ref{lem:hill_clt},
the asserted rate follows.\qed

\medskip
\noindent\textbf{Proof of Lemma~\ref{lem:deterministic_centering}.}
The two errors depend on the second-order tail approximation
at different radial levels. For the nominal law this level is
the intermediate threshold, whereas for $Q$ it is of order
$\beta_n^{-h}$.

\smallskip
\noindent\textbf{Step 1: Centering at the population nominal risk.}
Let $v_n=\inf\{v\ge0:Q(R>v)\le\beta_0(n)\}$. Since
$Q(R>v)\sim cv^{-\gamma}$ and $k/n\sim\beta_0(n)$,
\[
v_n\sim(c/\beta_0(n))^h\sim u_n,
\qquad
\beta_n^h v_n\sim c^h e^{-hL_n}\longrightarrow0.
\]
Fix $B>\sup_{\xx\in\mathcal X}\|\xx\|$. For $y\ge Bv_n$,
only the Pareto component of~\eqref{eqn:nominal_mv_corrected}
can produce a loss exceeding $y$. Integrating over directions,
\[
\begin{aligned}
Q_{\beta_n}(\xx^\intercal\xxi>y)
&=Q(R>v_n)\left(\frac{v_n}{y}\right)^\gamma
\mathbb E_Q[\varphi_{\gamma,\xx}(\Pphi)\mid R>v_n]\\
&=y^{-\gamma}\widetilde H_{v_n}\varphi_{\gamma,\xx},
\end{aligned}
\]
where $\widetilde H_v(D)=v^\gamma Q(R>v,\Pphi\in D)$.
Using the actual tail mass $Q(R>v_n)$ makes this identity
valid even when $Q(R=v_n)>0$.

By the total variation bound in the proof of
Lemma~\ref{lem:second_order_expansions} and regular variation,
$\|\widetilde H_{v_n}-H^\star\|_{\mathrm{TV}}
=O(|a_2(v_n)|)=O(d_n)$. Since $\varphi_{\gamma,\xx}\le B^\gamma$,
\[
\widetilde H_{v_n}\varphi_{\gamma,\xx}
=[w^\star(\xx)]^\gamma+O(d_n)
\quad\text{uniformly over }\xx\in\mathcal X.
\]
By~\eqref{eq:uniform_tail_nondegeneracy}, the left-hand side
is uniformly bounded away from zero for large $n$. As
$\beta_n(Bv_n)^\gamma\to0$, the exceedance probability at
$Bv_n$ exceeds $\beta_n$ for every portfolio. Inverting the
tail formula at $\beta_n t$ for $0<t\le1$ and integrating
against $b$ gives
\[
f_n(\xx)=K_{\gamma,b}
\bigl(\widetilde H_{v_n}\varphi_{\gamma,\xx}\bigr)^h.
\]
The mean value theorem applied to $v\mapsto v^h$ on an
interval bounded away from zero gives $\|f_n-f\|_\infty=O(d_n)$.

\smallskip
\noindent\textbf{Step 2: Centering at the population risk.}
The uniform quantile estimate in the proof of
Lemma~\ref{lem:second_order_expansions} gives
\[
\sup_{\xx\in\mathcal X,\,0<t\le1}
\left|(\beta_n t)^h\operatorname{VaR}_{1-\beta_n t}(\xx,Q)
-w^\star(\xx)\right|
\le C |a_2(\beta_n^{-h})|.
\]
Multiplying by $t^{-h}b(t)$ and integrating over $(0,1)$
in~\eqref{eqn:drm_tails} yields
\[
\|\beta_n^h\rho_{1-\beta_n}(\cdot,Q)-f\|_\infty
\le C K_{\gamma,b}|a_2(\beta_n^{-h})|.
\]
Now $\beta_n^{-h}/u_n=c^{-h}e^{hL_n}\to\infty$.
For $0<\varepsilon<-\rho$, Potter's bound gives
\[
\frac{|a_2(\beta_n^{-h})|}{d_n}
\le C\left(\frac{\beta_n^{-h}}{u_n}\right)^{\rho+\varepsilon}
\longrightarrow0.
\]
Finally, $u_n/\beta_0(n)^{-h}\to c^h$, so regular variation
and~\eqref{eq:undersmoothing} imply $\sqrt{k}d_n\to0$.
Thus $r_nd_n=\gamma\sqrt{k}d_n/L_n\to0$, as required.\qed

\section{\textbf{Data-Driven choice of Intermediate Threshold}}\label{sec:second_order_dd_choice}
We use a pilot estimate of the second-order index $\rho$ to
choose the intermediate threshold for extrapolation. Let
$S:=\sphere\cap\mathcal E$. Draw $v$ once, independently of
the data, from the uniform distribution on the unit ball, and
use the weight $g_v(\pphi):=\exp(v^\intercal\pphi)$ at all
thresholds.

Recall that $\widetilde H_t(D)=t^\gamma Q(R>t,\Pphi\in D)$ and define
$M_v(t):=\int_S g_v\,dH_t$. The second-order expansion gives
\[
M_v(t)
=
\int_S g_v\,dH^\star+a_2(t)c_2(v)+o(a_2(t)),
\qquad
c_2(v):=\int_S g_v\,dH_2.
\]
Consecutive differences cancel the limiting moment. When
$c_2(v)\ne0$, regular variation gives
\[
\frac{M_v(4t)-M_v(2t)}{M_v(2t)-M_v(t)}
\longrightarrow 2^\rho.
\]
We estimate this ratio from weighted exceedance counts at
$t_m$, $2t_m$, and $4t_m$, where $t_m:=\log m$.

On a pilot sample of size $m$, let $\widetilde\gamma_m$ be the Hill estimate based on the largest
$k_m=\lfloor\sqrt m\rfloor$ radii and define
\[
\widehat M_v(s)
:=
\frac{s^{\widetilde\gamma_m}}{m}
\sum_{i=1}^m g_v(\Pphi_i)\mathbf 1_{\{R_i>s\}},
\qquad s\in\{t_m,2t_m,4t_m\}.
\]
The pilot estimator is
\begin{equation}\label{eq:rho_pilot}
\widehat\rho_m
:=
\log_2\left|
\frac{\widehat M_v(4t_m)-\widehat M_v(2t_m)}
     {\widehat M_v(2t_m)-\widehat M_v(t_m)}
\right|,
\end{equation}
with $\widehat\rho_m=0$ if either difference vanishes.

\begin{lemma}[\textbf{Consistency of the pilot estimate}]
\label{lem:pilot_rho_consistency}
Under Assumption~\ref{assume:HT2}, for Lebesgue-almost every
$v\in\mathbb R^d$, the estimator in \eqref{eq:rho_pilot}
satisfies $\widehat\rho_m\xrightarrow{P}\rho$.
\end{lemma} 
\noindent\textbf{Proof of Lemma~\ref{lem:pilot_rho_consistency}.}
Fix $v$ with $c_2(v)\ne0$. Let $\overline M_v(s)$ denote
$\widehat M_v(s)$ with $\gamma$ in place of
$\widetilde\gamma_m$. It is unbiased for $M_v(s)$ and has
variance at most
$s^{2\gamma}\|g_v\|_\infty^2Q(R>s)/m=O(s^\gamma/m)$.
Chebyshev's inequality therefore gives
\[
\max_{j\in\{1,2,4\}}
|\overline M_v(jt_m)-M_v(jt_m)|
=
O_P\!\left(m^{-1/2}t_m^{\gamma/2}\right)
=o_P(a_2(t_m)),
\]
since $t_m=\log m$ and $a_2(t_m)=(\log m)^{\rho+o(1)}$.

The radial log-quantile comparison in~\eqref{eq:uniform_radial_quantile}, which does not need~\eqref{eq:undersmoothing}, gives
\[
e_m:=\widetilde\gamma_m-\gamma
=
O_P\!\left(m^{-1/4}
+a_2\bigl(m^{1/(2\gamma)}\bigr)\right)
=o_P(a_2(t_m)),
\]
where the last step follows from $\rho<0$. At each threshold,
$\widehat M_v(jt_m)=t_m^{e_m}j^{e_m}\overline M_v(jt_m)$.
The common factor $t_m^{e_m}$ cancels in \eqref{eq:rho_pilot}.
Since $j^{e_m}=1+o_P(a_2(t_m))$ for $j\in\{1,2,4\}$
and $\overline M_v(jt_m)=O_P(1)$, each remaining
term equals $M_v(jt_m)+o_P(a_2(t_m))$.

After division by $a_2(t_m)$, the resulting denominator and
numerator converge in probability to $(2^\rho-1)c_2(v)$ and
$2^\rho(2^\rho-1)c_2(v)$, respectively. Both limits are nonzero,
so the continuous mapping theorem gives
$\widehat\rho_m\xrightarrow{P}\rho$.

Finally, $H_2\ne0$ because the radial-angular rectangles
determine $\chi^\star$ and have masses
$s^{\rho-\gamma}H_2(D)$. Compactness of $S$ makes $c_2$ real
analytic. If it vanished identically, differentiation at zero
would give zero for every polynomial moment of $H_2$, forcing
$H_2=0$ by Stone--Weierstrass. Thus, the zero set of $c_2$ has Lebesgue measure zero
by \citet[Theorem~6.3.3]{krantz2002primer}.
This proves consistency for Lebesgue-almost every fixed $v$.
For the independent draw of $v$, unconditional consistency
follows by bounded convergence. \qed

\paragraph{Choice of the intermediate threshold.}
Estimate $\rho$ and $\gamma$ on a pilot sample of size $m$,
and use an independent sample of size $n$ for inference, with
$m,n\to\infty$. Fix $\theta\in(0,1)$. If
$\widehat\rho_m<0<\widetilde\gamma_m$, set
\begin{equation}\label{eq:adaptive_k}
\widehat\eta_m
=
\theta\frac{2|\widehat\rho_m|}
{\widetilde\gamma_m+2|\widehat\rho_m|},
\qquad
k=\lfloor n^{\widehat\eta_m}\rfloor.
\end{equation}
Otherwise, set $k=\lfloor(\log n)^3\rfloor$. In either case,
truncate $k$ to lie between $1$ and $n-1$.

For $k=n^{\eta+o(1)}$ with $\eta\in(0,1)$, regular variation gives
\begin{equation}\label{eq:polynomial_undersmoothing}
    \sqrt{k}\,a_2\!\left((n/k)^{1/\gamma}\right)
=
n^{\eta/2+(1-\eta)\rho/\gamma+o(1)}.
\end{equation}
By Lemma~\ref{lem:pilot_rho_consistency} and consistency of $\widetilde\gamma_m$,
\[
    \widehat\eta_m\xrightarrow{P}
    \eta^\star:=
    \theta\frac{2|\rho|}{\gamma+2|\rho|}.
\]
Choose a compact interval $I$ contained in
$(0,2|\rho|/(\gamma+2|\rho|))$ with $\eta^\star$
in its interior. With probability tending to one,
$\widehat\eta_m\in I$. Under Assumption~\ref{assume:asymp_regime}, the rate
conditions of Section~\ref{subsec:clt}, including~\eqref{eq:undersmoothing}, hold for
every deterministic sequence $\eta_n\in I$ with
$k=\lfloor n^{\eta_n}\rfloor$, by \eqref{eq:polynomial_undersmoothing}.
Consequently, the convergence in Proposition~\ref{lem:nominal_risk_process_clt} and
the coverage limits in Proposition~\ref{prop:explicit_radius_calibration} hold uniformly
over $\eta\in I$, by a subsequence argument.
Conditioning on the independent pilot sample and
then averaging establishes the same conclusions
for the data-driven choice in \eqref{eq:adaptive_k}, under the
respective assumptions of these propositions.
\end{document}